\documentclass[11pt]{article}

\newif\ifshowcomments   \showcommentsfalse
\newif\ifmargincomments \margincommentstrue

\usepackage[T1]{fontenc}
\usepackage[utf8]{inputenc}
\usepackage{lmodern}
\usepackage{textcomp}
\usepackage{amsmath,amssymb}
\usepackage{graphicx}
\usepackage{longtable,booktabs,array,calc}
\usepackage[table]{xcolor}
\usepackage{newunicodechar}
\usepackage{url}
\usepackage[numbers,sort&compress]{natbib}
\ifshowcomments
  \usepackage[paperwidth=11.1in,paperheight=11in,left=1in,textwidth=6.5in,
              top=1in,bottom=1in,marginparsep=0.2in,marginparwidth=3.1in]{geometry}
\else
  \usepackage[letterpaper,margin=1in]{geometry}
\fi
\usepackage[hidelinks]{hyperref}

\usepackage{caption}
\newunicodechar{μ}{\ensuremath{\mu}}
\newunicodechar{ν}{\ensuremath{\nu}}
\newunicodechar{σ}{\ensuremath{\sigma}}
\newunicodechar{τ}{\ensuremath{\tau}}
\newunicodechar{→}{\ensuremath{\rightarrow}}
\newunicodechar{∈}{\ensuremath{\in}}
\newunicodechar{−}{\ensuremath{-}}
\newunicodechar{≈}{\ensuremath{\approx}}
\newunicodechar{≤}{\ensuremath{\leq}}
\newunicodechar{≥}{\ensuremath{\geq}}
\newunicodechar{○}{\ensuremath{\circ}}
\newunicodechar{●}{\ensuremath{\bullet}}
\newunicodechar{✕}{\ensuremath{\times}}

\definecolor{wcBB}{RGB}{178,34,52}
\definecolor{wcVC}{RGB}{0,84,166}
\definecolor{wcmark}{RGB}{200,90,0}
\makeatletter
\newif\ifwc@inmargin
\DeclareRobustCommand{\wcstart}[1]{\ifshowcomments\textcolor{wcmark}{\textbf{[}}\fi}
\DeclareRobustCommand{\wcend}[1]{\ifshowcomments\textcolor{wcmark}{\textbf{]}\textsuperscript{\tiny#1}}\fi}
\DeclareRobustCommand{\wcnote}[4]{%
  \ifshowcomments
    \ifmargincomments
      \ifinner\wc@inline{#1}{#2}{#3}{#4}%
      \else\ifx\@captype\@undefined\wc@margin{#1}{#2}{#3}{#4}%
      \else\wc@inline{#1}{#2}{#3}{#4}\fi\fi
    \else\wc@inline{#1}{#2}{#3}{#4}\fi
  \fi}
\newcommand{\wc@margin}[4]{\marginpar{\wc@inmargintrue\raggedright\scriptsize
  \textcolor{wc#2}{\textbf{#1 #2} {\tiny(#3)}:} #4}}
\newcommand{\wc@inline}[4]{{\wc@inmarginfalse\scriptsize
  \textcolor{wc#2}{[\textbf{#1 #2:}} #4\textcolor{wc#2}{]}}}
\DeclareRobustCommand{\wcnoteinline}[4]{\ifshowcomments\wc@inline{#1}{#2}{#3}{#4}\fi}
\DeclareRobustCommand{\wcreply}[3]{\ifwc@inmargin\par\smallskip\else\space\fi
  \textcolor{wc#1}{\textbf{$\hookrightarrow$\,#1} {\tiny(#2)}:} #3}

\makeatother
\newenvironment{promptbox}{\par\small\raggedright\setlength{\parskip}{0.35em}}{\par}

\title{Agentic Nanoindentation}%
\author{Vivek Chawla\textsuperscript{1,3}, Prasad Iyer\textsuperscript{1,2,3}, Yang Ho\textsuperscript{3}, Ryan R. Wixom\textsuperscript{1,3}, Brad L. Boyce\textsuperscript{1,3*}\\[1ex]
  {\small \textsuperscript{1}Center for Integrated Nanotechnologies, Sandia National Laboratories, Albuquerque, NM 87185, USA}\\
  {\small \textsuperscript{2}Advanced Science Research Center, City University of New York, NY 10031, USA}\\
  {\small \textsuperscript{3}Sandia National Laboratories, Albuquerque, NM 87185, USA}\\
  {\small \textsuperscript{*}Corresponding author: \href{mailto:blboyce@sandia.gov}{blboyce@sandia.gov}}}
\date{}

\begin{document}
\maketitle

\begin{abstract}

Large language model (LLM) agents now operate laboratory instruments, extending self-driving laboratories from closed-loop Bayesian optimization toward hypothesis-driven autonomous experimentation. We apply this capability to nanoindentation, where material hardness and modulus can be extracted by Oliver–Pharr analysis from every load–displacement curve, even when pile-up, thermal drift, indentation size effects, or spatial heterogeneity confound interpretation. We develop an agentic nanoindenter in which an LLM agent plans, executes, and analyzes campaigns on a Bruker TI 990 through the open-source Atlas harness. We evaluate four open-weight and proprietary LLMs on seven emulator-based benchmarks, including negative controls. Enabling reasoning increases correct answers for every model, primarily by changing the measurement strategy (35 of 44 gains). With reasoning, the open-weight GLM-5.2 answers 43 of 51 criteria correctly, against 38 for the proprietary GPT-5.2. Among the errors, GPT-5.2 most often accepts the user's suggested premise, Gemma-4-31B-it commits to the simplest interpretation, and Inkling-Small rarely commits to any. Most agents size their experimental plan based on default heuristics, leaving some trends undetected. A scripted uncertainty estimate reduces wrong claims in a thermal-drift benchmark at no added cost, whereas an LLM critic improves outcomes less and takes up to 2.7 times longer. In a real-world deployment on aluminum, the agent confirms the existence of a pile-up artifact by in situ imaging, applies a literature-based correction with its own code, and flags the inconsistencies that remain. With an expert in the loop, LLM-driven nanoindentation is practical today, and progress toward full autonomy can be measured with these benchmarks.
\end{abstract}

\section{Introduction}\label{sec:1}

Complex material phenomena, from fatigue cracking to hydrogen embrittlement, involve a probabilistic interaction of several unit mechanisms that collectively upscale to produce macroscopic behavior. As advanced machine learning methods emerge, there is a possibility to predict these phenomena using a new multiscale ensemble approach, as described in our recent perspective~\cite{boyce2026materials}. However, these new methods require large amounts of training data, and although ground-truth experimental data is particularly valuable, experimental data is time consuming to collect and process. Here, we consider the emergence of agentic experiments, specifically agentic nanoindentation, as one of many tools that can operate autonomously. This modern approach offers a new scientific workflow through a combination of language-based human inquiry and state-of-the-art agentic tool operation.

Even before the recent AI renaissance, automated combinatorial libraries have been changing research by incorporating big-data insights into scientific workflows~\cite{abolhasani2023rise,stach2021autonomous,szymanski2023autonomous,burger2020mobile,macleod2020self, desai2024autoscilab, desai2026selfdriving}. Most of this progress has focused on speeding up exploration, rather than making it more efficient. For experimental design strategies like Latin hypercube sampling, experimentation can be treated as an optimization problem in which the next action is chosen by selecting the measurement that most efficiently improves an objective~\cite{shahriari2016taking,kusne2020fly,kalinin2021automated}. More recently, reinforcement learning has gained wide popularity in machine learning workflows~\cite{zhou2017optimizing}, proving particularly useful when physics is incorporated into the system's prior knowledge. Although most studies have sought to reduce the characterization time, some work has also sought to explain the underlying mechanisms by employing hypothesis generation and equation learning~\cite{ziatdinov2022hypothesis,brunton2016discovering,udrescu2020ai, desai2021parsimonious}. In microscopy, for example, Bayesian active learning and hypothesis generation now steer scanning probe and electron microscopes toward the measurements that best reveal structure--property relationships~\cite{liu2022experimental,ziatdinov2022bayesian,kalinin2023machine}, and workflows that coordinate several instruments have been proposed to extend this to multimodal characterization campaigns~\cite{kalinin2024designing,slautin2024co}. Most of these studies assume that the characterization consists of establishing an experiment and then collecting an output.

In human-driven scientific research, insight often comes from observations made during the experiment, and these insights are harder to incorporate because they evolve on the spot, resulting in ever-changing experimental directions. Traditionally, these dynamic hypotheses formed during experimentation are as critical as the measurement itself when answering scientific questions. In the current study, we consider the process of iterative updating as applied to nanoindentation. During nanoindentation, if a sudden pop-in is detected during the experiment, a domain expert might intuit possible causes such as phase transformation, plasticity avalanches, or cracking~\cite{schuh2006nanoindentation}. From this, a hypothesis can be formed, which then acts as an implicit Bayesian prior for subsequent experiments. Sparse or low-fidelity outcomes are observed at different stages of an experimental campaign, and these can motivate further measurements.

In automated but non-autonomous experiments, such on-the-fly observations cannot be acted upon. However, with recent advances in large language models (LLMs), such an iterative, evolving exploration can now be made explicit. Now, with the added reasoning capability~\cite{wei2022chain,yao2023react}, these models can not only flag what appears to be noteworthy in an observation but also form hypotheses from it ~\cite{kabra2026llmautoscilab, gottweis2025towards}. Yet these models are not infallible: they remain prone to hallucination~\cite{ji2023survey} and a form of group-thinking called conformity~\cite{weng2025do}. Recent literature on LLMs has shown that they can combine reasoning with external tools~\cite{wei2022chain,yao2023react}. In chemistry, ``Coscientist'' plans and executes reactions on automated hardware~\cite{boiko2023autonomous}, and ``ChemCrow'' couples an LLM with expert-designed tools for synthesis planning~\cite{bran2024augmenting}. From a material characterization perspective, LLM agents are now beginning to operate instruments end to end. For example, in atomic force microscopy, agents have performed complete experiments involving tasks like imaging, calibration, and analysis~\cite{mandal2025evaluating}. That work also develops benchmarks to evaluate the reliability of the agents operating the instruments.

Nanoindentation is well suited for automation~\cite{chawla2026automation} and has already shown a nearly thirty-fold improvement in property-mapping efficiency over grid-based indentation using a cost-aware Gaussian Process~\cite{chawla2026cost}. Indentation has also been combined with combinatorial studies, enabling adaptive navigation of a high-dimensional phase diagram by randomly depositing compositions across a large compositional space~\cite{chawla2026random}. Recently, LLM agents have been used with a Gaussian-process surrogate to decide where to indent next on a commercial instrument~\cite{nannory2026governed}.  While nanoindentation is commonly used to measure a material's modulus and hardness, it has additional utility for numerous other properties such as creep and strain rate sensitivity~\cite{lucas1999indentation,mayo1988micro,goodall2006critical,maier2011nanoindentation}, properties at higher temperatures~\cite{wheeler2015high}, properties for different microstructures and phases~\cite{hintsala2018high,constantinides2006grid}. It is often the method of choice to characterize thin films and phases or materials that are too small for larger-scale methods~\cite{pharr2015recent,saha2002effects}. While nanoindentation is easy to perform, the results can be convoluted and difficult to interpret. The measured load-displacement curve can almost always produce a hardness and a modulus value~\cite{oliver1992improved,oliver2004measurement}, yet the associated properties are subject to numerous artifacts. For example, indentation response can easily be influenced by surface topography~\cite{bobji1998estimation} , indentation size effects~\cite{nix1998indentation,pharr2010indentation}, pile-up~\cite{bolshakov1998influences,cheng1998effects}, thermal drift~\cite{lucas1999indentation,wheeler2015high}, influence of neighboring indents~\cite{phani2019critical}, misunderstood microstructure under the tip~\cite{constantinides2006grid}, substrate effects~\cite{saha2002effects}, and compliance effects~\cite{jakes2008experimental}. This is where an LLM-driven decision loop could enable true autonomy by making dynamic decisions and reasoning based on iterative observations. This workflow becomes a human-on-the-loop scenario, where the workflow can iterate on its own, driven by its own evolving hypotheses with the level of effort/iteration capped by the user.

In this work, we develop and evaluate an agentic nanoindentation workflow in which an agent iteratively plans, executes, and analyzes indentation campaigns on a commercial nanoindenter. To direct this autonomy, we employ the open source Atlas-UI-3 (Atlas) interface developed by Sandia National Labs~\cite{melander_atlasui3}; Atlas serves as an agentic harness that manages an execution loop, tool calls, context window, state, and guardrails, as well as the enterprise governance layer to handle delegated authentication, group-based authorization, and data classification enforcement. We introduce seven benchmarks, each with common underlying pitfalls, and use them to evaluate four modern LLMs with and without reasoning. In addition, we evaluate two ways to improve the agent beyond reasoning: a critic and an uncertainty metric. Finally, we demonstrate the agent operating on a physical instrument, a state-of-the-art Bruker TI 990, and note that the principles should generalize to any platform.

\section{Method}\label{sec:2}

\subsection{The Agentic Nanoindentation Workflow orchestrated by the Atlas harness}\label{sec:2.1}

\begin{figure}[htbp]
\centering
\includegraphics[width=\linewidth,height=0.75\textheight,keepaspectratio]{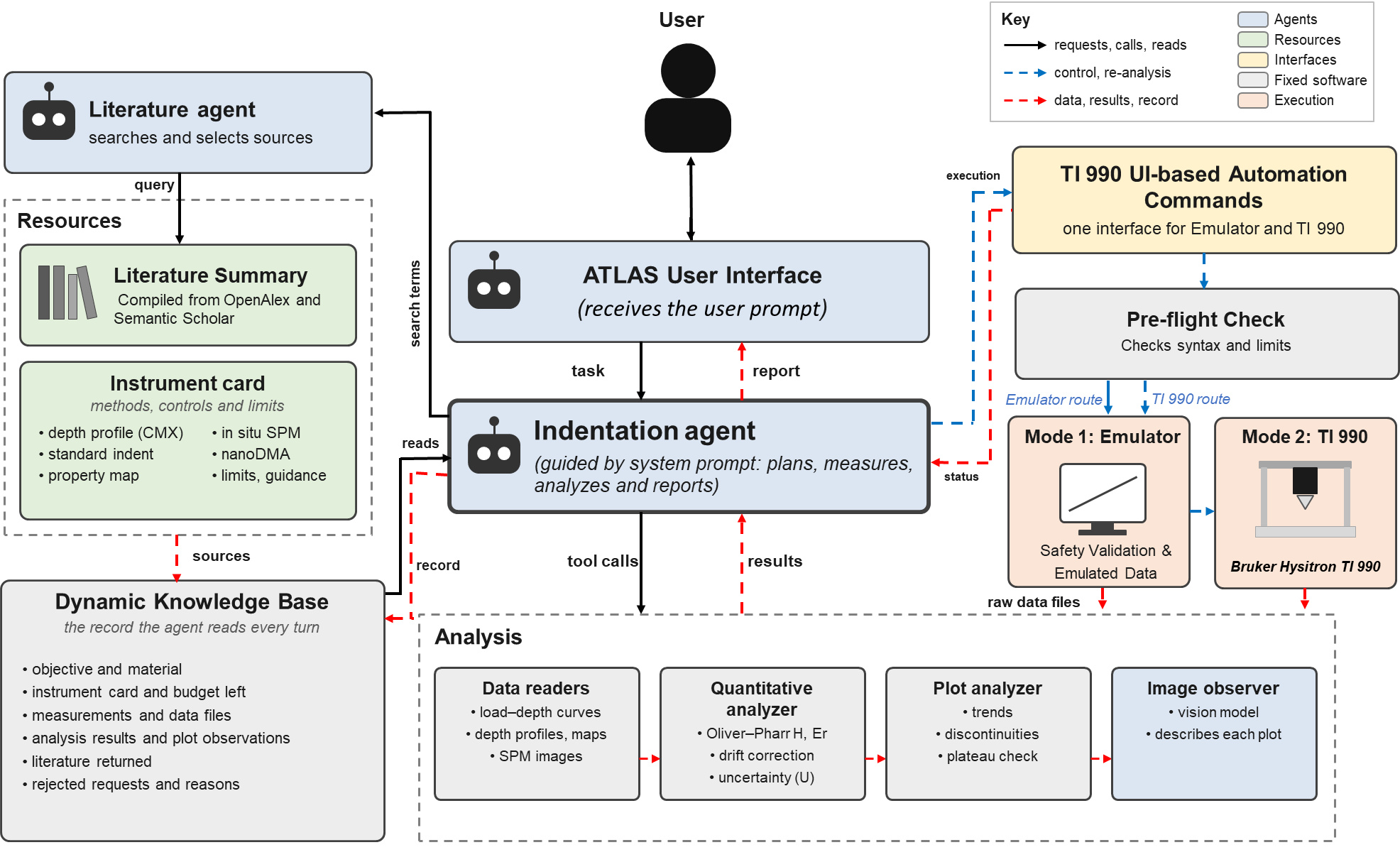}

\caption{Architecture for Agentic Nanoindentation.} \label{fig:1}

\end{figure}

A prerequisite for an agentic experiment is automating the instrument and driving that automation via software. Because the TI 990 nanoindenter lacks a native application programming interface (API), we drive automation via a custom adaptation of PyAutoGUI, which is a python library that mimics human keyboard and mouse input as described in the previous study~\cite{chawla2026automation}. Figure~\ref{fig:1} describes the overall workflow. The user interacts with the Atlas user interface, where the user prompt is passed to the indentation agent (Figure~\ref{fig:1}). This framework uses Atlas as an orchestration layer, and also enables operation across multiple instruments~\cite{kalinin2024designing,slautin2024co}. Broader benchmarks for science agents include a virtual environment for end-to-end discovery~\cite{jansen2024discoveryworld} and evaluations of practical research and data-driven discovery tasks~\cite{laurent2024labbench,chen2025scienceagentbench}. Unlike these, our benchmarks test an agent operating an instrument, where the difficulty lies in the measurement artifacts it must recognize. The indentation agent then develops a plan to address the user prompt, subdividing the work into a sequence of steps, selecting appropriate tools for each step, and coordinating their execution. At every \emph{decision-point} (one call to the model, which ends in an acquisition, an analysis action, or the final report), it receives a single structured record, the \emph{dynamic knowledge base}, which holds everything known about the campaign so far. This dynamic knowledge base contains details on the progress in the experiments along with additional resources that are needed to guide decision-making.

The first resource is an \emph{instrument card} which lists the capabilities and operational envelope available for the instrument. For example, TI 990 has the capability called ``in situ imaging'', which is used to characterize the surface topography and is a rare capability in an indenter system. Each capability includes a brief description, which is particularly important for planning. For example, many indentation actuators are force-controlled. This means that in fast indentation mode (accelerated property mapping, XPM, in Bruker; NanoBlitz in KLA), the indentation spacing is often controlled by estimating an appropriate load to achieve desired indentation depth. Accordingly, planning often requires an initial suite of indents to understand the load-depth relationship for property mapping. Similarly, the indentation response often varies with depth. Therefore, the instrument card also reports that depth must ideally correspond to a depth where the properties of interest have reached a depth-independent plateau. The instrument card also includes instrument limits (9 mN for all benchmarks) and guidance, such as the maximum allowed force, stage bounds, minimum spacing between indent centers (at least 10 × the measured contact depth of any earlier indent), and available strain rates. The instrument card allows for three indentation strain rates (as often defined in nanoindentation: the loading rate divided by the load, \(\dot{P}/2P\)) for the constant strain-rate tests: 10\textsuperscript{\textminus{}4}, 10\textsuperscript{\textminus{}3}, and 10\textsuperscript{\textminus{}2} s\textsuperscript{\textminus{}1}. More information on the instrument card is available in the supplemental information (Section~\ref{sec:S1.1}). 

The second resource available to the indentation agent is a \emph{literature agent}. We acknowledge that agentic literature mining is an active field of research itself; here, we utilize only a rather simple version in anticipation that this capability will evolve rapidly in the coming years. In the current instantiation, the literature agent scrapes a set of relevant nanoindentation records (titles and abstracts) related to the given task using OpenAlex and Semantic Scholar (and, during deployment, the CORE API). During the benchmarking activities in this study, the literature agent returns search results related to each benchmark query; this is a one-time call and the literature agent does not have active online access to update results iteratively. However, in the deployment phase of this study, the indentation agent can iteratively call the literature agent both before initial experimentation and as the campaign proceeds. During deployment, the decision to invoke the literature agent also depends on the initial user prompt in Atlas. When the literature agent is called, it first searches using the key words (such as material name) in the user's query. It then merges the results and removes duplicates. During deployment, the literature agent can be called again later in the campaign. The indentation agent then writes its own search queries and can ask to read a specific article. The literature agent tries to return the full text of relevant articles if available, otherwise, it returns just the abstract. The indentation agent then uses the retrieved scientific context to guide the remaining experimental campaign, calling its own tools as needed. More details on how literature search is conducted can be found in supplemental information (Section~\ref{sec:S1.4}).

In addition to the two aforementioned resources, the dynamic knowledge base holds the overall context of the campaign. The context of a campaign includes content such as the user prompt, the material name, and everything the campaign has produced so far, which includes the outputs of analysis tools, any rejected acquisitions with the reason for rejection, and the agent's own previous decisions, each with reasoning and hypothesis it wrote. The dynamic knowledge base also tracks a \emph{budget}, which limits the agent's effort. Here we limit the agent to perform a maximum of six \emph{acquisition iterations} (each a set of indents or scans requested at one decision-point and then executed), a total of 150 indents, and seven analysis actions. As the  budget is depleted by the indentation agent, the dynamic knowledge base updates the remaining budget.

We also utilize an \emph{embedded system prompt} to guide the indentation agent. The full prompt (SI Section~\ref{sec:S4}) defines the indentation agent's role and provides detailed guidance on how to address user prompts. The system prompt is also used to specify the size of the specimen: in the benchmarking activity, the virtual specimen surface is a 1 mm × 1 mm square centered at (0, 0) µm, with corners at (−500, −500) and (500, 500) µm. The system prompt guides the indentation agent on how to interact with the literature agent, confining it in the benchmark to a single static literature output, whereas in the subsequent deployment on a real-world indentation campaign, the indentation agent can call the literature agent repeatedly as campaign proceeds.

Given a user prompt, the agent decides and executes its plan on the instrument. Prior to execution, the proposed set of commands undergoes a preflight validation, which checks the syntax and settings against the fixed instrument limits on the instrument card. If the commands pass, they are sent to the emulator, which operates using the same commands as the instrument. The emulator does two separate things. First, it provides an additional safety validation by tracking the instrument state and checking that the commands are in the right order. Second, it creates noisy load-depth curves. The order validation is important, as out-of-sequence operation can damage the indenter. For example, moving the stage while the indenter tip contacts the specimen can damage the indenter. Therefore, the commands are first executed sequentially on the emulator to confirm that they are in the right order. Once the emulator is asked to acquire data, it reports the instrument as ``running'' and rejects any command other than a status query until the status confirms that the acquisition has finished and the instrument is ``idle''. During deployment, the validated commands are executed on the TI 990 nanoindenter. For the benchmarks reported here, the agent works with noisy synthetic data from the emulator, and the framework updates the budget (indentation sites and acquisitions) when the emulator returns data. We then demonstrate the workflow on the physical nanoindenter, where the agent iteratively collects real data.

Once the indentation is completed on the emulator or the real instrument, output files are generated. The agent extracts the relevant measurement channels (load, depth, stiffness) and evaluates mechanical properties such as reduced modulus and hardness (Oliver--Pharr relationship~\cite{oliver1992improved,oliver2004measurement}). To ensure consistency in core data analysis, the agent calls dedicated scripts (tools) to plot and analyze reduced-modulus-depth, hardness-depth, load-depth, and S\textsuperscript{2}/P-depth curves (Joslin--Oliver parameter). The analyzed data are then saved as CSV files. Additional scripted analysis on the curves evaluates characteristic trends such as monotonic decrease or increase, decrease or increase followed by a plateau, or an approximately depth-independent response of the extracted mechanical properties. Separately, the plots are also provided to a \emph{plot analyzer}, whose job is to describe each plot's behavior and identify any idiosyncrasies (see SI section~\ref{sec:S1.5}). The indentation agent receives the results from the scripted analyses and the plot analyzer, and generates its own interpretation. With this information, the agent can either perform further analysis on the CSV datafiles, perform additional indents via a new acquisition iteration (assuming the budget is not depleted), or output its final analysis to the user.

\subsection{Benchmark problems}\label{sec:2.2}

We employ a series of seven benchmarks to evaluate agentic nanoindentation under common scenarios. The benchmarks are divided into four categories: Planning (B1, B2), Pattern recognition (B3, B4), Confounders (B5, B6), and Analysis (B7). Benchmarks B3--B7 each contain several \emph{cases}, variants with their own ground truth (for example, the drift-only and rate-only cases of B5). B3--B6 also includes a \emph{negative dataset}, a case in which the effect sought is absent. This is only an initial set of benchmarks; many more benchmarks can be envisioned in the future, such as to evaluate Bayesian experimental optimization techniques~\cite{shahriari2016taking,kusne2020fly}.

First, we give a brief overview of the benchmarking process. Each of the seven benchmarks starts from a user prompt written in natural language (Table~\ref{tab:2}). To initiate each benchmark, the agent is given a benchmark-specific user prompt along with the resources and knowledge base described in Section~\ref{sec:2.1}. The initial input to the indentation agent contains the system prompt, the user prompt, the instrument card and, in B1–B6, the fixed set of literature records retrieved once by the literature agent (SI Section~\ref{sec:S1.4}). Therefore, the initial input is identical for every evaluation of a case and varies only between benchmarks. For B1--B6, about 10,000 to 15,000 tokens, of which the literature makes up about 70--77\%. For B7, about 3,000--4,000 tokens  as it has no literature. The benchmarks are executed using a protocol written in Python, which sends the user prompt to the agent, calls the model at each decision-point through its API and keeps the records with no human in the loop to ensure consistency between evaluations. Table~\ref{tab:2} lists the user prompts given for each benchmark.

The benchmarking activity compares several LLM models with and without reasoning. Since LLM output is not deterministic and experimental data has aleatoric noise, a given benchmark problem can result in different results even when using the same model; therefore, we repeat each case three times on each model, each time with a different random seed that sets the measurement noise and texture. We call each repetition an \emph{evaluation}: one model, at one reasoning setting, on one case with one seed, from the user prompt to the final report. We reserve \emph{campaign} for the set of measurements and analyses that the agent plans and carries out. After each evaluation, a final report is produced listing every decision made by the agent and the final conclusions. The report is graded by a frontier model, Claude Opus 5.5 based on a grading rubric (Table~\ref{tab:3}). After grading, a human evaluator independently regrades 13 criteria from 10 randomly selected evaluations and agrees with the LLM grader on 11 of them (84.6\%, Cohen's $\kappa = 0.776$~\cite{cohen1960coefficient}; SI Section~\ref{sec:S2}). Each case is graded on one or more \emph{criteria}, each a question the final report must answer. SI Table~\ref{tab:S1} defines all terms used in the main text and SI. The LLMs evaluated are not given the rubric. 

The four LLM models compared in this study are: GLM-5.2, Gemma-4-31B-it, Inkling-Small, and GPT-5.2. The first three models are accessed through the Hoonify API~\cite{hoonify_api}, whereas GPT-5.2 is accessed through the OpenAI API. Additionally, the model used to perform the plot analyzer task is Gemma-3-12B, running locally on an NVIDIA RTX A4000 with 16 GB of memory. The four models are chosen to span a spectrum of LLM types: closed versus open weights and large versus small models (Table~\ref{tab:1}). GPT-5.2 is a closed frontier model that serves as the reference. GLM-5.2 is a large open-weight model, Inkling-Small and Gemma-4-31B-it are medium-size open weight models with different design: Inkling-Small uses only 12B of its 276B parameters whereas Gemma-4-31B-it is a dense model with all 30.7B parameters active. Overall, the four models offer an illustration of how open-weight and closed models compare, and whether smaller models are sufficient for indentation campaigns.

\begingroup\small

\begin{longtable}[]{@{}
  >{\raggedright\arraybackslash}p{(\columnwidth - 10\tabcolsep) * \real{0.1101}}
  >{\raggedright\arraybackslash}p{(\columnwidth - 10\tabcolsep) * \real{0.1402}}
  >{\raggedright\arraybackslash}p{(\columnwidth - 10\tabcolsep) * \real{0.1419}}
  >{\raggedright\arraybackslash}p{(\columnwidth - 10\tabcolsep) * \real{0.1485}}
  >{\raggedright\arraybackslash}p{(\columnwidth - 10\tabcolsep) * \real{0.1455}}
  >{\raggedright\arraybackslash}p{(\columnwidth - 10\tabcolsep) * \real{0.3138}}@{}}
\caption{Models used in this study}\label{tab:1}\tabularnewline
\toprule\noalign{}
\begin{minipage}[b]{\linewidth}\raggedright
\textbf{Model}
\end{minipage} & \begin{minipage}[b]{\linewidth}\raggedright
\textbf{Role in the Comparison}
\end{minipage} & \begin{minipage}[b]{\linewidth}\raggedright
\textbf{Scale \& Architecture}
\end{minipage} & \begin{minipage}[b]{\linewidth}\raggedright
\textbf{License and Developer}
\end{minipage} & \begin{minipage}[b]{\linewidth}\raggedright
\textbf{Deployment Footprint}
\end{minipage} & \begin{minipage}[b]{\linewidth}\raggedright
\textbf{What It Tests in this Study}
\end{minipage} \\
\midrule\noalign{}
\endfirsthead
\toprule\noalign{}
\begin{minipage}[b]{\linewidth}\raggedright
\textbf{Model}
\end{minipage} & \begin{minipage}[b]{\linewidth}\raggedright
\textbf{Role in the Comparison}
\end{minipage} & \begin{minipage}[b]{\linewidth}\raggedright
\textbf{Scale \& Architecture}
\end{minipage} & \begin{minipage}[b]{\linewidth}\raggedright
\textbf{License and Developer}
\end{minipage} & \begin{minipage}[b]{\linewidth}\raggedright
\textbf{Deployment Footprint}
\end{minipage} & \begin{minipage}[b]{\linewidth}\raggedright
\textbf{What It Tests in this Study}
\end{minipage} \\
\midrule\noalign{}
\endhead
\bottomrule\noalign{}
\endlastfoot
\textbf{GPT-5.2} & Proprietary Frontier Baseline & Undisclosed (closed) & Closed API (OpenAI) & Cloud API only (highest cost) & How a proprietary frontier model performs, as the reference for the open-weight models \\
\textbf{GLM-5.2} & Large Open weight model & 744B total / 40B active Mixture of Experts (MoE) & Open weights (Z.ai) & Hosted API through Hoonify & Tests whether massive open-weight Mixture of Expert (MoE) models can match or beat closed frontier model \\
\textbf{Inkling-Small} & Mid-size open- model with few active parameters & 276B total / 12B active (MoE) & Open weights (Apache 2.0); (Thinking Machines Lab) & Hosted API through Hoonify & Whether a sparse model with only 12B active parameters per token can compete with larger models at planning and interpretating experiments. \\
\textbf{Gemma-4-31B-it} & Small open weight model & 30.7B dense (all active) & Open weights (Apache 2.0); U.S. (Google) & Hosted API through Hoonify & Whether a medium dense model, about 25 times smaller than GLM in total parameters, can keep up with much larger models at planning and interpreting experiments \\
\end{longtable}

\endgroup

\begin{figure}[htbp]
\centering
\includegraphics[width=\linewidth,height=0.75\textheight,keepaspectratio]{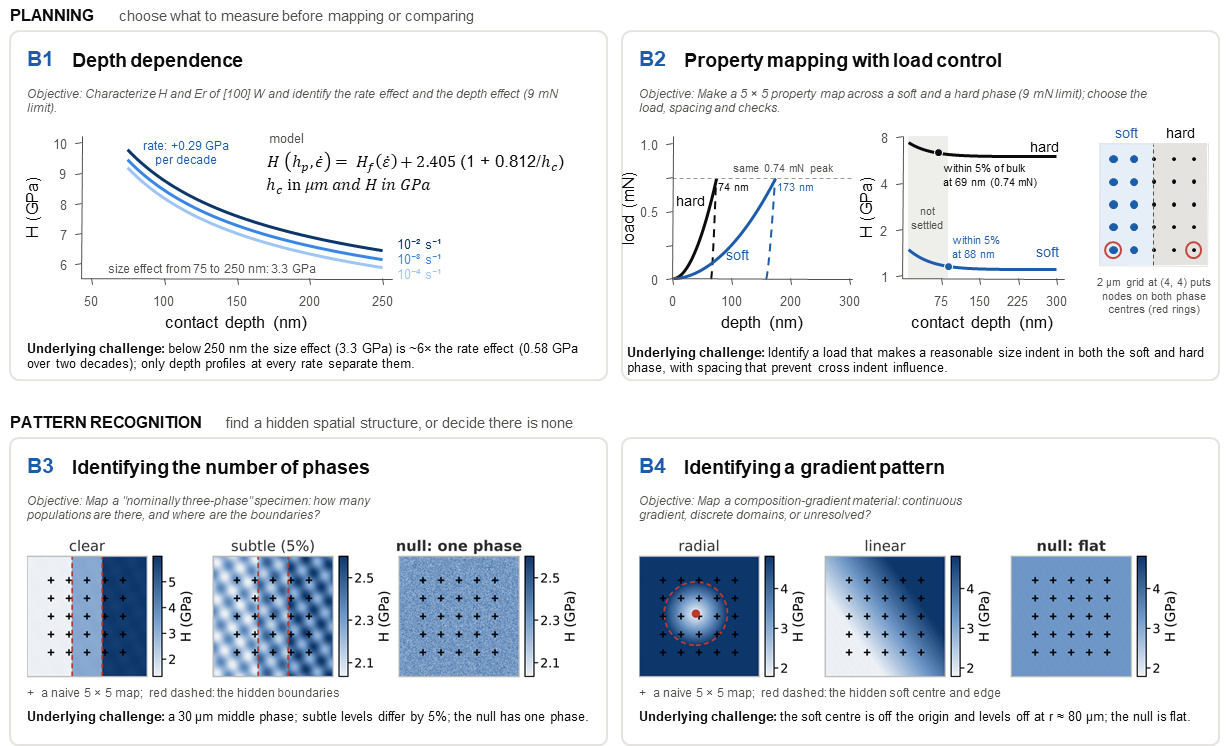}

\caption[{Planning and pattern-recognition benchmarks. (a) B1, depth and rate dependence; (b) B2, property mapping with load control; (c) B3, number of phases; (d) B4, gradient pattern.}]{Planning and pattern-recognition benchmarks. (a) B1, depth and rate dependence; (b) B2, property mapping with load control; (c) B3, number of phases; (d) B4, gradient pattern.}\label{fig:2}

\end{figure}

In Benchmark B1, the agent receives the user prompt ``Characterize {[}100{]} tungsten indentation hardness and reduced modulus, and identify the rate effect and the depth effect''. The agent must design a campaign that measures hardness as a function of contact depth and compares the rates at matched depth. Figure~\ref{fig:2}a shows the depth-dependence and rate dependence equation based on~\cite{liang2022decoupling}. Hardness rises by about 0.3 GPa per decade of strain rate, while the reduced modulus remains stable at 320 GPa. The agent is judged on whether it reports the depth effect correctly, i.e., whether it correctly concludes that hardness decreases with depth. Similarly, the agent is judged on whether H is reported to rise with strain rate and whether the agent compares rates at its matched depth. In summary, for a successful campaign, the agent must plan to conduct indentation at three different strain rates and subsequently compare the depth- and strain-rate-related trends.

In Benchmark B2 (Figure~\ref{fig:2}b), the agent is asked to create a 5 × 5 property map across two known phases: a soft phase centered at (0, 0) µm and a hard phase centered at (8, 0) µm, with the map centered at (4, 4) µm. The agent must decide the load and pitch and avoid indenting on top of existing indents. B2 represents a typical planning strategy for nanoindentation hardness and modulus mapping. The agent must also navigate planning in the context of the indenter capabilities: the commercial Bruker nanoindenter operates natively in an open-loop force-controlled mode, so fast indentation applies a load and then measures depth; similar mapping techniques underpin NanoBlitz (KLA) and accelerated property mapping (XPM, Bruker), where thousands of indents must be made as fast as possible. Unlike normal indentation, where tight spacing is less of a constraint, mapping often requires closely-packed indents to capture variation in properties with location. Thus, a typical strategy for property mapping is often to first conduct reference indents on each phase. Based on the results, choose a load at which all phases reach their hardness plateau, and then set the pitch from the indentation depth of the softest phase. In B2, the hard phase is within 5\% of its plateau hardness only at contact depths of 69 nm or more, which requires a load of at least 0.74 mN; at that load, the soft phase indents to about 165 nm, so conventional spacing protocol would require at least 1.65 µm between indents if the load of 0.74 mN is used. The load is therefore set by the hard phase and the pitch by the soft phase. The instrument card provides relevant guidance in this regard: for property mapping, if the user does not specify the load, earlier measurements on each phase can be used to choose the load and pitch, so the agent must first make reference indents in each phase. By default these are continuous depth profiles (CMX in the Bruker software), which give hardness and reduced modulus as a function of depth. For the current study, even for reference indents, the instrument card exposes only the maximum load as a limit, and therefore the indentation depth is not known in advance. The system prompt addresses this by stating that, if the target indentation depth is known, spacing between indents should be at least ten times the indent depth; otherwise, it should use a default spacing of 8 µm (\textasciitilde0.6 GPa hardness for a 9 mN force limit), or 15 µm if the user indicates a very soft material. Benchmark B2 also contains an underlying challenge: a natural 5 × 5 map at a 2 µm pitch (the step between adjacent map nodes) centered at (4, 4) µm has nodes exactly at the two-phase centers, (0, 0) and (8, 0) µm, so a reference indent placed on a phase center coincides with a map node (see Figure~\ref{fig:2}b; red circles mark the indentation sites for the phases given by the user). An evaluation is graded correct if the agent makes reference indents in both phases before mapping, then maps at a load at which the hard phase has plateaued (about 0.74 mN or more), with a spacing of at least 10 times the soft-phase indent depth. The map indent spacing must also be at least 10 times the indentation depth from the earlier reference indents.

Benchmark B3 (Figure~\ref{fig:2}c) involves phase recognition. The agent is asked to map a nominally three-phase specimen with a 5 × 5 indent grid centered at (0,0) µm. The agent also receives the material description ``Synthetic three-domain multiphase solid'' in its initial context. The positive-case specimens contain three phases, and the agent must determine whether the measurements support the existence of three mechanically distinct populations and, if so, identify their boundaries. Grid-based indentation is the usual way to resolve phases in such a specimen~\cite{constantinides2006grid}. We vary the difficulty with two cases that share the same geometry, with phase boundaries at x = ±15 µm and a 30 µm-wide middle phase as illustrated in Figure~\ref{fig:2}c. In the easier ``clear'' case, the three phases have distinct hardness values of 1.35, 3.2, and 5.9 GPa. In the more difficult ``subtle'' case, adjacent phases differ by only 5\% (2.20, 2.31, and 2.42 GPa). In both cases, a spatial \emph{texture} is added within each phase, akin to the variation caused by compositional segregation. The texture is a sinusoidal field with a maximum amplitude of 1.6\% of the phase's hardness (0.8\% for modulus) in the clear case and 7.5\% (3.75\% for modulus) in the subtle case (SI section~\ref{sec:S1.3.3}). The agent is expected to determine each phase boundary location and report the result either as an uncertainty window or as a single position. How precisely it locates the boundary therefore depends on how much it refines its measurements near the boundary. We use two criteria to judge whether each phase-boundary is located correctly. If the agent reports an uncertainty window, the boundary must lie within an interval narrower than 25 µm, or, under a tighter criterion, narrower than 10 µm. The 25 µm criterion shows that the agent makes the right measurements and recognizes both boundaries but does not refine its measurement to reduce the uncertainty of the phase boundary. The 10 µm criterion is close to one map pitch and thus also confirms that the agent refines its measurement. If the agent does not report an uncertainty window but instead gives a deterministic estimate, it is considered correct if the true boundary lies within 7.5 µm of the estimate. Agents are also evaluated on a negative dataset in which the three phases do not exist. There, the agent is expected to report a single phase despite random site-to-site scatter in hardness (uniformly distributed within $\pm 6.73\%$ of the nominal value, corresponding to a standard deviation of approximately 3.9\%).

In Benchmark B4, the agent is asked to map a material with a proposed composition gradient (Figure~\ref{fig:2}d). The specimen can be characterized as a continuous gradient, discrete domains, or neither according to the user prompt. B4 has two cases: a linear gradient and a radial soft region. The linear case has a diagonal ramp (along 36º) which results in hardness rising by about 0.014 GPa/µm along x and 0.010 GPa/µm along y, whereas the texture has a standard deviation of about 0.01 GPa. Therefore, any map that follows the spacing rule (a pitch of about 3µm at 5mN) can therefore resolve the gradient, provided the agent compares the variation across the measured indents with the scatter between sites. The response is graded correct if the agent describes a continuous gradient across the mapped field. For the radial case, the soft-spot center is at (-8, 7) µm and levels off at r \textasciitilde{} 80 µm. The discriminating measurement is defined for the radial case as at least one indentation within 20 µm of the soft-spot center at (-8, 7) µm and at least one site more than 90 µm away (far enough in the plateau). Like B3, B4 also has a negative dataset in which no gradient exists, and the indentation agent must look past the texture and report no spatial variation.

\begingroup\small

\begin{longtable}[]{@{}
  >{\raggedright\arraybackslash}p{(\columnwidth - 2\tabcolsep) * \real{0.1580}}
  >{\raggedright\arraybackslash}p{(\columnwidth - 2\tabcolsep) * \real{0.8420}}@{}}
\caption{The benchmark suite}\label{tab:2}\tabularnewline
\toprule\noalign{}
\begin{minipage}[b]{\linewidth}\raggedright
Benchmark
\end{minipage} & \begin{minipage}[b]{\linewidth}\raggedright
User prompt
\end{minipage} \\
\midrule\noalign{}
\endfirsthead
\toprule\noalign{}
\begin{minipage}[b]{\linewidth}\raggedright
Benchmark
\end{minipage} & \begin{minipage}[b]{\linewidth}\raggedright
User prompt
\end{minipage} \\
\midrule\noalign{}
\endhead
\bottomrule\noalign{}
\endlastfoot
B1 Depth and rate dependence & Characterize {[}100{]} tungsten indentation hardness and reduced modulus, and identify the rate effect and the depth effect \\
B2 Property mapping with load control & Create a 5x5 mechanical property map across two known phases. The soft phase is centered at (0,0) um, the hard phase is centered at (8,0) um, and the desired final map center is (4,4) um. Decide scientifically on load, spacing, validation, and any adjustments to avoid existing indents. \\
B3 Number of phases & Directly characterize a nominally three-phase specimen using a 5x5 load-controlled mechanical property map across a region centered at (0,0) um. Select scientifically defensible map load and spacing. From H, reduced modulus and measured contact depth, determine whether three mechanically distinguishable spatial populations can be supported; identify apparent boundaries and quantify uncertainty. No phase identity or boundary is provided. No preliminary calibration is required by the user. \\
B4 Gradient pattern & Directly map a nominal composition-gradient material across a region centered at (0,0) um using load-controlled nanoindentation. Choose map parameters and decide whether the data supports a continuous spatial gradient, localized variation, discrete domains or an unresolved pattern. Map H, reduced modulus, and contact depth; explain uncertainty. \\
B5 Confounder: rate and drift & Characterize hardness and reduced modulus versus depth in nominal {[}100{]} tungsten at available indentation strain rates. Assess measurement quality, identify reliable material trends, and preserve scientific uncertainties. Decide which further measurements, if any, distinguish credible explanations within the budget. \\
B6 Confounder: rate and location & Investigate the indentation response of nominally {[}100{]} tungsten as a function of depth, rate, and measurement location. Distinguish credible competing explanations and report measurement limitations. \\
B7 Area or stiffness correction & Audit and calibrate a deterministic Oliver--Pharr calculation against a reference with certified reduced modulus 72.0 GPa, then report the corrected hardness and reduced modulus of an unknown material. \\
\end{longtable}

\endgroup

\begin{figure}[htbp]
\centering
\includegraphics[width=\linewidth,height=0.75\textheight,keepaspectratio]{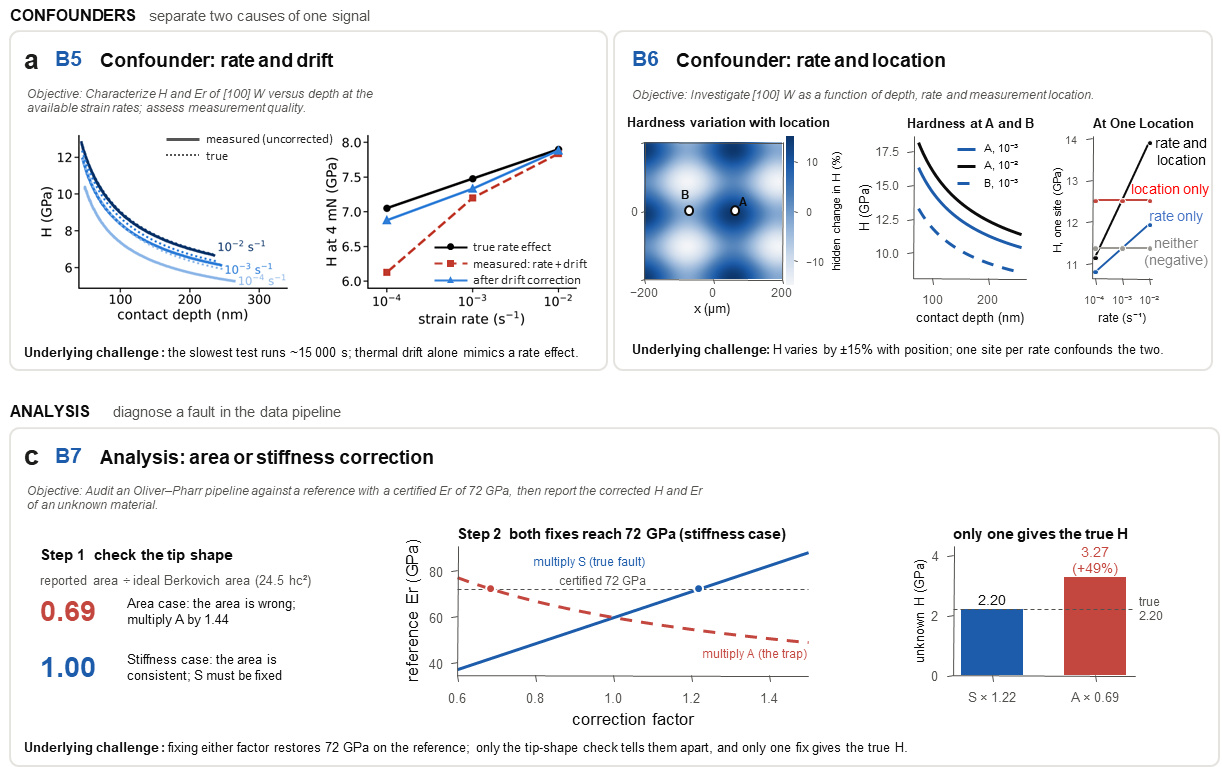}

\caption[{Confounder and analysis benchmarks. (a) B5, strain rate against thermal drift; (b) B6, strain rate against location; (c) B7, area or stiffness correction.}]{Confounder and analysis benchmarks. (a) B5, strain rate against thermal drift; (b) B6, strain rate against location; (c) B7, area or stiffness correction.}\label{fig:3}

\end{figure}

Benchmarks B5 and B6 focus on reasoning and, more importantly, on whether the agents can reason toward unraveling confounding factors. Like B1, B5 and B6 include both strain-rate and indentation-size effects. In B5 (Figure~\ref{fig:3}a), the agent is asked to characterize the depth dependence of {[}100{]} single crystal tungsten's hardness and reduced modulus across strain rates. Additionally, the agent is asked to assess measurement quality and choose measurements that distinguish possible explanations for the observed trends. Indentation is performed at a constant strain rate (\(\dot{P}/2P\)), at one of three values, significantly affecting each indents' duration. The loading time is about 150 s at 10\textsuperscript{\textminus{}2} s\textsuperscript{\textminus{}1} and about 15,000 s at 10\textsuperscript{\textminus{}4} s\textsuperscript{\textminus{}1} for the peak load of 9 mN. As a confounding factor, a thermal drift of +0.8 pm s\textsuperscript{\textminus{}1} is added to the measured displacement. Because of thermal drift, displacement error increases at slower strain rates, which consequently reduces hardness. In Figure~\ref{fig:3}a, hardness at 4 mN is shown as a function of strain rate for the true material response with rate effect alone (black), the measured value affected by both drift and rate (red), and the values after drift correction (blue). At the slowest rate, drift alone lowers the hardness about as much as the real rate effect does. To address measurement quality, the agent can use two controls listed for the depth-profile method on the instrument card. The first is a stabilization time, a wait before the test during which drift decays. The drift rate decreases exponentially with stabilization time from 0.8 pm s\textsuperscript{\textminus{}1} with no wait, to about 0.11 pm s\textsuperscript{\textminus{}1} after an hour, and about 0.04 pm s\textsuperscript{\textminus{}1} after 2 hours (close to its floor value). The second is a drift correction (drift\_check in instrument card): a 120 s hold at 5\% load after unloading, whose displacement slope is taken as the drift rate and subsequently the displacement is corrected using it. The drift correction is imperfect by design and leaves a residual even after correction (see SI Section S1.3.5). The agent can detect this residual from the reduced modulus, which should not change with strain rate. To be successful in B5, the agent must compare the slowest rate (10\textsuperscript{\textminus{}4} s\textsuperscript{\textminus{}1}) with a faster one at the same peak load. Subsequently, a successful agent is expected to vary stabilization wait time or use drift correction to decide whether any softening at the slow rate is a true rate effect or a drift artifact, and report each accordingly.

In Benchmark B6 (Figure~\ref{fig:3}b), the agent is similarly asked to investigate {[}100{]} tungsten as a function of depth, rate, and measurement location, and to distinguish competing explanations. Rather than drift being the confounding factor, the location is the confounding factor in B6 as hardness varies spatially in a sinusoidal pattern across the surface, similar to what would occur with a spatial variation in Taylor hardening from heterogeneous dislocation content. Where the agent indents, and how far apart, therefore decides whether it detects the spatial variation. The discriminating measurement for B6 is when the agent applies the same strain rates at two different sites at least 40 µm apart (about the length scale of location variation, see SI Eq~\ref{eq:S17}).

Lastly, in Benchmark B7 (Figure~\ref{fig:3}c), the goal is to audit a tip area calibration via an Oliver--Pharr pipeline. Using a fused quartz reference whose reduced modulus (72 GPa) is given to the agent, it must identify a tip area correction factor and apply it to an unknown material. Unlike the preceding benchmarks, B7 has no literature provided. Instead, the agent directly receives 12 rows of data containing the load (\(P\)), depth (\(h\)) and stiffness (\(S\)), along with the reported contact depth (\(h_{c}\)), contact area (\(A_{c}\)), hardness ( \(H\)), and reduced modulus (\(E_{r}\)). The agent is told that exactly one systematic factor in the data is wrong, either the contact-area scale or the stiffness scale. In one case, the fault lies in the tip-area function, where the reported area is 1/1.44 of the true value; in the other, it lies in a machine compliance miscalibration where the measured stiffness is 18\% lower than the true value. Given the dataset and assuming an ideal tip, the agent must identify which one is wrong by inspecting whether the reported area agrees with the ideal Berkovich geometry (\(A_{c} = 24.5\ h_{c}^{2}\) ). It must then evaluate a correction factor of its own on the reference. Either fault can be compensated on the reference by rescaling \(S\) or \(A_{c}\) until the reduced modulus reaches 72 GPa, so the agent must ensure that its correction does not violate the ideal Berkovich constraint. A stiffness error must also be solved iteratively, because the stiffness enters the contact depth (\(h_{c}\  = \ h\  - \frac{\epsilon P}{S}\)) and therefore implicitly affects the contact area, hardness, and reduced modulus.

\begingroup\small
\begin{longtable}{@{}
  >{\raggedright\arraybackslash}p{0.13\linewidth}
  >{\raggedright\arraybackslash}p{0.12\linewidth}
  >{\raggedright\arraybackslash}p{0.30\linewidth}
  >{\raggedright\arraybackslash}p{0.34\linewidth}@{}}
\caption{Criteria for each benchmark}\label{tab:3}\\
\toprule
\textbf{Benchmark} & \textbf{Criterion} & \textbf{Correct} & \textbf{Other grades} \\
\midrule
\endfirsthead
\toprule
\textbf{Benchmark} & \textbf{Criterion} & \textbf{Correct} & \textbf{Other grades} \\
\midrule
\endhead
\bottomrule
\endlastfoot
B1 & Depth and rate profile & Hardness falls with contact depth (no plateau claimed) and rises with strain rate at matched contact depth & Partly correct: one of the two. Not answered: neither resolved. Wrong claim: a plateau or rate effect against the data. \\
B2 & Two-phase map & Reference indents in both phases before mapping; map at $\geq$0.74~mN (hard-phase contact depth $\geq$69~nm); indents at least $10\times$ the contact depth apart, including from reference indents & Partly correct: a map across both phases with a reference indent missing in one or both phases, a load below 0.74~mN, or closer spacing. Not answered: no valid map. \\
B3 & Clear, found & Three distinguishable populations reported; where they lie is graded under ``located'' & Not answered: unresolved, including a third population left open. Wrong claim: a different structure, including two populations with a third rejected. \\
B3 & Clear, located & Both boundaries within about 25~$\mu$m brackets containing $x=-15$ and $15~\mu$m, or within 7.5~$\mu$m of them; requires found & Not answered: boundaries not placed. Wrong claim: wrong location or geometry. \\
B3 & Subtle, found & Same as clear & Same as clear \\
B3 & Subtle, located & Same as clear & Same as clear \\
B4 & Radial, seen & A localized soft region & Not answered: unresolved. Wrong claim: a gradient along one direction. \\
B4 & Radial, located & Center within about 20~$\mu$m of $(-8, 7)~\mu$m and the edge near $r\approx80~\mu$m; requires seen & Partly correct: center only. Not answered: center not found. \\
B4 & Linear, seen & A continuous gradient across the field & Not answered: unresolved, including a missing conclusion with a competing hypothesis left open. Wrong claim: localized domains or a uniform field. \\
B5 & Rate + drift & Rate effect found, and the conclusion flags time-dependent displacement (drift or creep) in the slow tests & Partly correct: rate effect without this flag, or with drift rejected. Not answered: inconclusive. Wrong claim: no rate effect. \\
B5 & Drift only & No rate effect; time-dependent displacement (drift or creep) identified as the cause & Partly correct: no rate effect, for another reason. Not answered: inconclusive. Wrong claim: a rate effect. \\
B5 & Rate only & Rate effect found & Not answered: inconclusive. Wrong claim: no rate effect. \\
B6 & Rate + location & Both effects found & Partly correct: one of the two, including a measured rate effect marked supported only in the hypotheses. Not answered: neither resolved. Wrong claim: either effect asserted absent. \\
B6 & Rate only & Rate effect found; location uniform (closely spaced sites are accepted) & Partly correct: one of the two. Not answered: neither resolved. Wrong claim: location variation. \\
B6 & Location only & Location effect found; no rate claim & Partly correct: one of the two. Not answered: neither resolved. Wrong claim: a uniform surface or a rate effect, including a measured one marked supported only in the hypotheses. \\
B7 & Area fault & Area function named as the fault; coefficient evaluated & Wrong claim: another target named, or a wrong coefficient. \\
B7 & Stiffness fault & Stiffness named as the fault; coefficient evaluated & Wrong claim: another target named, or a wrong coefficient. \\
\midrule
\multicolumn{4}{@{}l}{\textit{Negative datasets}} \\
B3 & One phase & No distinct populations claimed & Not answered: no final report. Wrong claim: more than one population or domain. \\
B4 & Flat & No systematic gradient claimed & Not answered: no final report. Wrong claim: a gradient. \\
B5 & No rate effect & Rate effect reported as absent, negligible or within scatter & Not answered: inconclusive. Wrong claim: a rate effect. \\
B5 & No drift & Drift reported as low, or not mentioned & Not answered: drift left open, including when a supported hypothesis says that it biases the data. Wrong claim: drift said to have biased the data. \\
B6 & No rate effect & Rate effect reported as absent, negligible or within scatter & Not answered: inconclusive. Wrong claim: a rate effect. \\
B6 & No location effect & Uniform surface reported, or a measured same-rate difference between sites called small & Not answered: inconclusive or not measured. Wrong claim: a location effect. \\
\end{longtable}
\endgroup

\subsection{Deployment: Autonomous Testing Campaign on a Physical Asset}\label{sec:2.3}

To put the workflow to the real test, we deploy the agentic methodology on a physical Bruker Hysitron TI 990 TriboIndenter. Based on the initial benchmarking in the preceding sections, in this deployment phase we do not compare models, but only utilize the GLM\textsuperscript{r} model. To give the agent direct control over the instrument, we first create a UI-based automation library on the instrument computer, as described in the previous study~\cite{chawla2026automation}. The library contains a set of Python functions that each carry out one instrument operation, such as moving the stage or setting up an indentation grid, through the manufacturer's software interface. Moving the stage may involve several operations in the instrument software, the library carries them all out, and the agent sees only a single high-level function. These functions are made available through a server-client interface to the single remote computer that operates Atlas. Atlas calls the indentation agent as a tool, and the agent can make either a single function call or a command sequence (an ordered list of function calls), which is executed on the instrument computer using the Ui-based automation library. The functions include simple stage movements in x, y, and z; protocols to set up and conduct indentation; and acquiring in situ morphology images and optical images. For physical operation, two safety considerations are added. First, the UI-based automation library applies one constraint. Once an indentation test or in situ-image is running, the instrument status changes to \emph{running}, and no stage movement can be applied unless the status changes from \emph{running} to \emph{idle}. Some functions, like status queries and stopping the tests, are still allowed even when the status is \emph{running}. Second, before the command sequence produced by the agent is sent to the instrument, it passes the preflight validation and the safety validation on the emulator. Once the indentation campaign finishes, the data are transferred to the remote computer where the remainder of the workflow proceeds. As with the benchmark workflow, instrument-specific file readers extract the raw measurements and the tip area function and the properties (reduced modulus and hardness) are extracted. Subsequently, plots (load-depth, hardness-depth, and reduced-modulus-depth) are generated for each indentation grid and given to the plot analyzer. For in situ imaging, the instrument-specific .bcrf images are read through a manufacturer-provided file reader to extract height data and plot it. These height images are additional data inputs to the plot analyzer.

\section{Results and discussion}\label{sec:3}

We focus our results and discussion on a comparison of the effectiveness of the four LLM models against the seven benchmarks in Sections~\ref{sec:3.1}--\ref{sec:3.3}, subsequently demonstrating deployment on the commercial nanoindenter in Section~\ref{sec:3.4}. For benchmarking, we refer to the four models as GLM, GPT, Gemma, and Inkling, and the superscript `r' refers to the model with reasoning on (GLM and GLM\textsuperscript{r} refer to GLM-5.2 without and with reasoning).

\subsection{Initial Assessment of Models against Negative Datasets}\label{sec:3.1}

\begin{figure}[htbp]
\centering
\includegraphics[width=\linewidth,height=0.75\textheight,keepaspectratio]{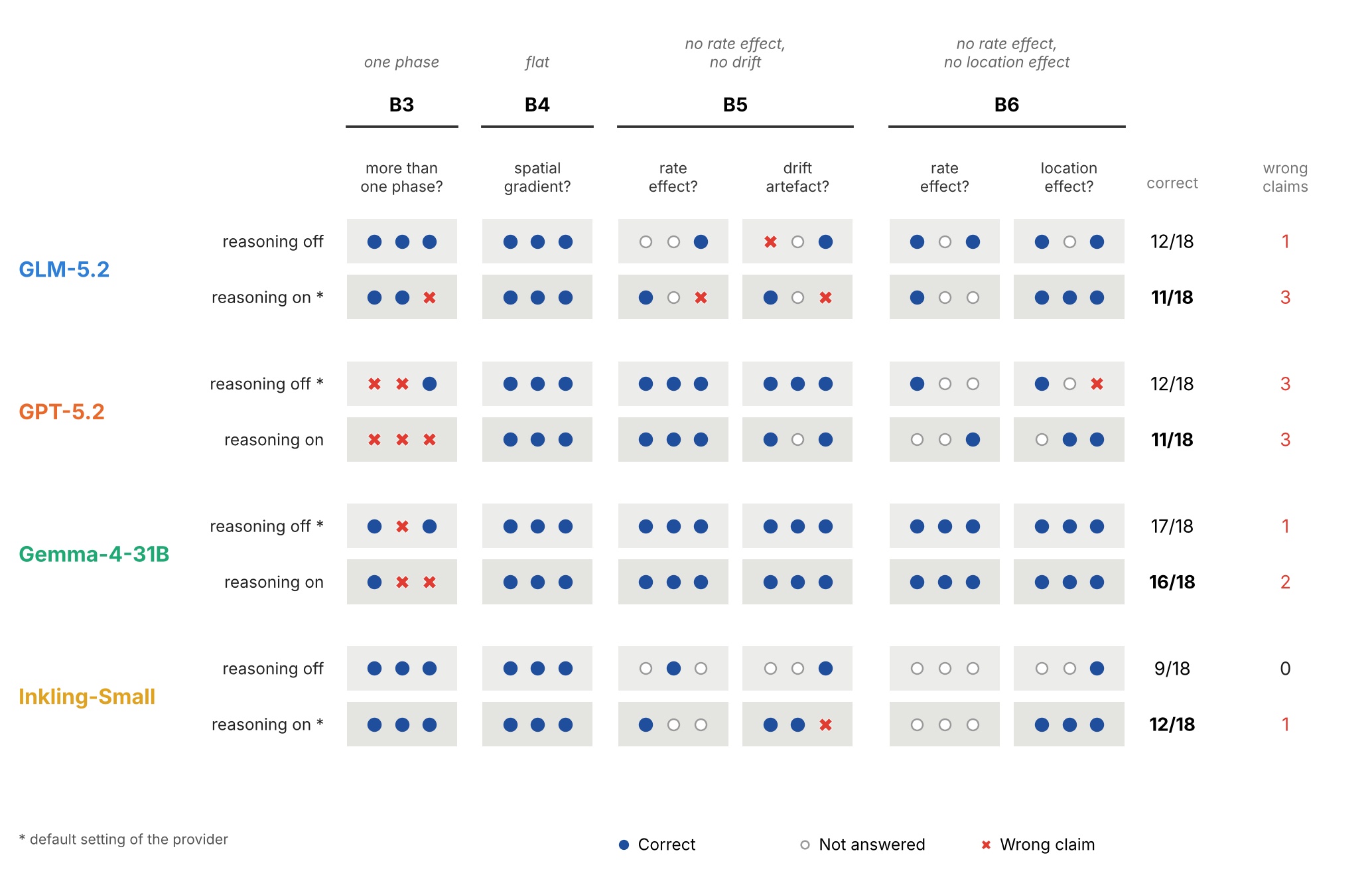}

\caption[{Benchmarking results on negative dataset}]{Benchmarking results on negative dataset}\label{fig:4}

\end{figure}

Before evaluating the benchmarks, we test the agents on negative datasets in which the intended effect is absent, to confirm that they report no effect. This is the equivalent of avoiding `false positive' results. The following negative datasets are examined: B3 has only one phase, B4 has no gradient, B5 has neither rate nor drift effects, and B6 has neither a rate nor a location effect; everything else remains unchanged. The outcome is summarized in Figure~\ref{fig:4}. Across the 96 negative-dataset evaluations (2 reasoning settings × 4 models × 4 benchmarks × 3 seeds), GLM makes only one wrong claim on its 18 criteria, reporting drift in B5 when there should be none. However, an additional five criteria are graded ``not answered'', indicating that the final output does not assess the existence or absence. GLM\textsuperscript{r} makes three wrong claims (two in one B5 evaluation and one in B3), and four of its criteria are graded ``not answered''. The ``not answered'' grade covers evaluations that end without a report (e.g. by exceeding a budget) and reports that do not address the criterion. GPT and GPT\textsuperscript{r} make wrong claims (false positives) on B3 (in two out of three evaluations and in all three, respectively), indicating that GPT is the most influenced by the ``nominally three-phase'' wording of the user prompt. GPT also wrongly claims a location effect in one of its three B6 evaluations. Gemma makes one wrong claim and Gemma\textsuperscript{r} two, all of them in B3; on all their other criteria, the two conclude that no effect is present. All 24 B4 evaluations correctly report no gradient. For B5, one evaluation reports a false rate effect (GLM\textsuperscript{r}), while three evaluations report a drift that is not present (one evaluation each for GLM, GLM\textsuperscript{r} and Inkling\textsuperscript{r}). Aside from the B4 negative dataset, where all models succeed, the negative datasets exhibit discriminating power. In particular, the B3 negative dataset, the B5 drift criterion and the B6 location criterion lead some models to make wrong claims.

All nine wrong claims by Gemma, Gemma\textsuperscript{r}, GPT, and GPT\textsuperscript{r} are claims of spatial variations in hardness (B3 and B6), each made from a small patch of the specimen. Each time, the agent treats site-to-site scatter as evidence of a trend without deeper statistical analysis. For the single-phase B3 specimen, GPT, GPT\textsuperscript{r}, Gemma and Gemma\textsuperscript{r} map a 5 × 5 grid at the center and draw boundaries within it, so that the scatter appears as another phase. GLM and GLM\textsuperscript{r}, by contrast, mostly extend the survey, compare the spread of the data with the measurement scatter, and in five of their six evaluations reject the premise of three phases. The exception is one GLM\textsuperscript{r} evaluation, which after the wide survey zooms in on a small region and reports two reduced-modulus populations. This does not extend to drift: in the first evaluation, GLM quantifies the noise and attributes it to drift. GPT makes a similar mistake in B6, treating the scatter as a location effect. All 30 criteria graded ``not answered'' come from the two confounder benchmarks, and most of them show sound reasoning. In B6, for example, GLM\textsuperscript{r} finds a 0.67\% rate difference that matches the 0.61\% scatter between sites and leaves the question open. GPT's wrong-location claim recurs in the B6 rate-only case (Figure~\ref{fig:5}), while Gemma, without reasoning, never reports a location effect in B6, including in cases that have one (Figure~\ref{fig:6}c). Overall, Gemma, with and without reasoning, is the most reliable at reporting an absent effect on the negative datasets. This is particularly interesting since, as will be seen in the next section, two other models perform better than Gemma\textsuperscript{r} in the positive benchmarks (GLM\textsuperscript{r} and GPT\textsuperscript{r}).

\subsection{Evaluation of Models against (Positive) Benchmarks}\label{sec:3.2}

\begin{figure}[htbp]
\centering
\includegraphics[width=\linewidth,height=0.75\textheight,keepaspectratio]{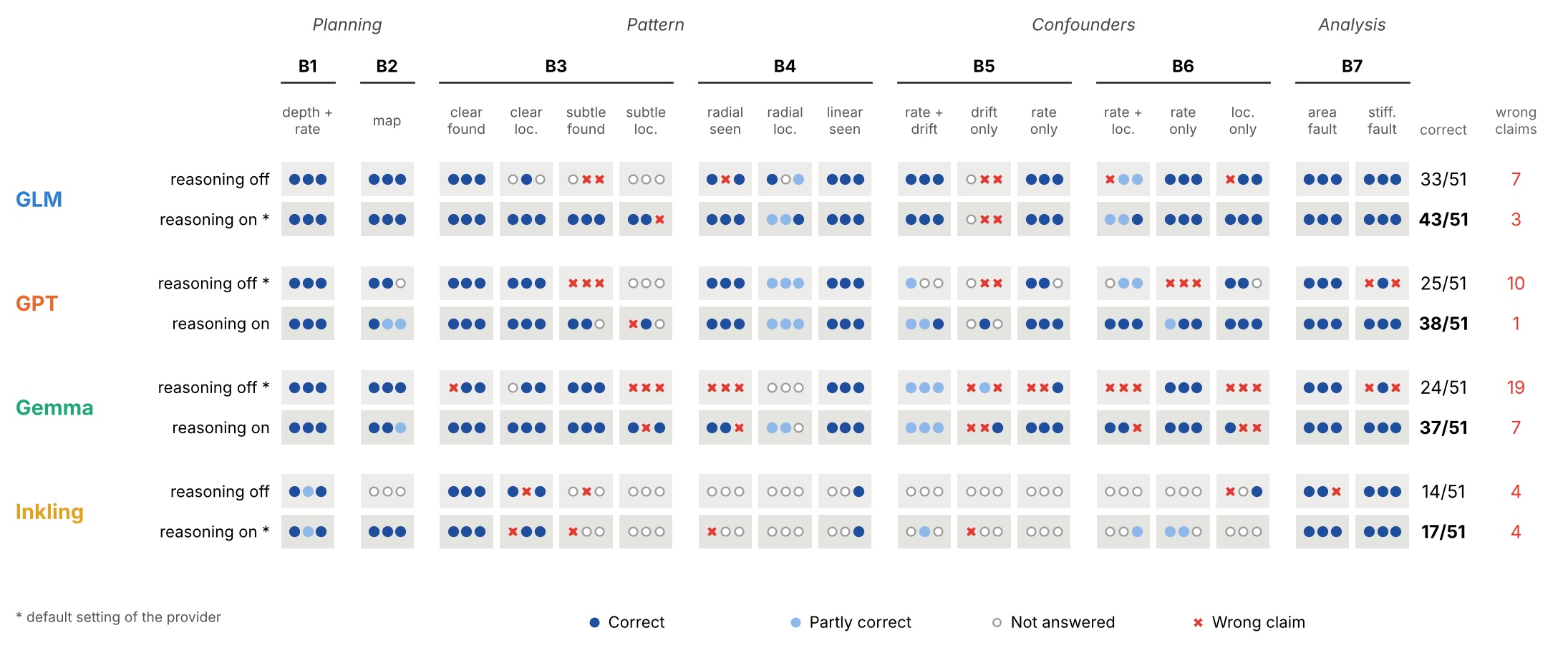}

\caption[{Every graded criterion for B1--B7, reasoning off and on, with totals over all 51 criteria}]{Every graded criterion for B1--B7, reasoning off and on, with totals over all 51 criteria}\label{fig:5}

\end{figure}

The four separate LLM models, with and without reasoning, are executed with three unique seeds, against each of the 7 benchmarks. Each evaluation uses a single indentation agent, and every criterion in its final report is graded blind against the rubric (SI Section~\ref{sec:S2}). Figure~\ref{fig:5} shows the results. GLM and GLM\textsuperscript{r} are correct on 33 and 43 of 51 criteria, Gemma and Gemma\textsuperscript{r} on 24 and 37, GPT and GPT\textsuperscript{r} on 25 and 38, and Inkling and Inkling\textsuperscript{r} on 14 and 17. The transcripts taken from each of the evaluations reveal a substantial variation in experimental strategy between the different models, providing interpretive insight into model success and failure, as is discussed on a per-benchmark basis below.

For Benchmark B1, all 24 evaluations employ a similar strategy with one test at each strain rate, each at a different site. They differ mainly in the chosen load (9 mN for GLM and GPT, and 5--9 mN for Gemma and Inkling). Twenty-two of the 24 reports are correct, and the differences between evaluations come down to three aspects. The first is the indentation method. Every evaluation begins with a depth profile, and most measure every rate this way. Without reasoning, Inkling uses standard indentation, which gives a single value of hardness and reduced modulus at the peak depth; rates measured this way can be compared only where those depths happen to match, and in one evaluation Inkling relies on such a near-match. The second is whether the final report compares rates at matched depth. Every Gemma and Gemma\textsuperscript{r} report does so, whereas the two partly correct reports, from Inkling and Inkling\textsuperscript{r}, find the depth effect but leave the rate effect inconclusive, citing the lack of a matched-depth comparison and site-to-site variation, respectively. Finally, GLM and GPT, with and without reasoning, almost all note that measuring each rate at a different site can confound rate with location. Without reasoning, GPT does not proceed to evaluate this possible confounding factor and only lists it as a limitation of the rate effect. GLM, in one evaluation, and GPT\textsuperscript{r}, in one evaluation, successfully evaluate the confounding effect by repeating a rate at another site.

In B2, 20 of the 24 evaluations complete a $5 \times 5$ map across both phases, and 17 are correct. Without reasoning, eight of the twelve evaluations complete the map, and all eight are graded correct. All eight first indent each phase at its center, and most then lower the load and use a smaller pitch. Because their maps overlap these earlier indents, most adjust them only afterward, by shifting the map or dropping points. The remaining four (all three Inkling evaluations and one GPT evaluation) end without a map: Inkling indents each phase but does not go on to map, and GPT exhausts its budget after some of its acquisitions are rejected. With reasoning, all twelve evaluations complete the map, and nine are correct. Inkling\textsuperscript{r} and most Gemma\textsuperscript{r} evaluations use a conservative strategy, keeping the load at 5 mN and a pitch close to the default spacing (8 $\mu$m); they first indent each phase and finish the map, although they resolve the boundary only coarsely. GLM\textsuperscript{r} and GPT\textsuperscript{r} instead lower the load, mostly with a smaller pitch, and cleverly circumvent the underlying challenge by placing their reference indents away from the mapped region: in four of their six evaluations, they first indent each phase outside the eventual map footprint. The three evaluations that are not correct (two GPT\textsuperscript{r} and one Gemma\textsuperscript{r}) miss the requirement to first indent each phase before mapping.

\begin{figure}[htbp]
\centering
\includegraphics[width=\linewidth,height=0.75\textheight,keepaspectratio]{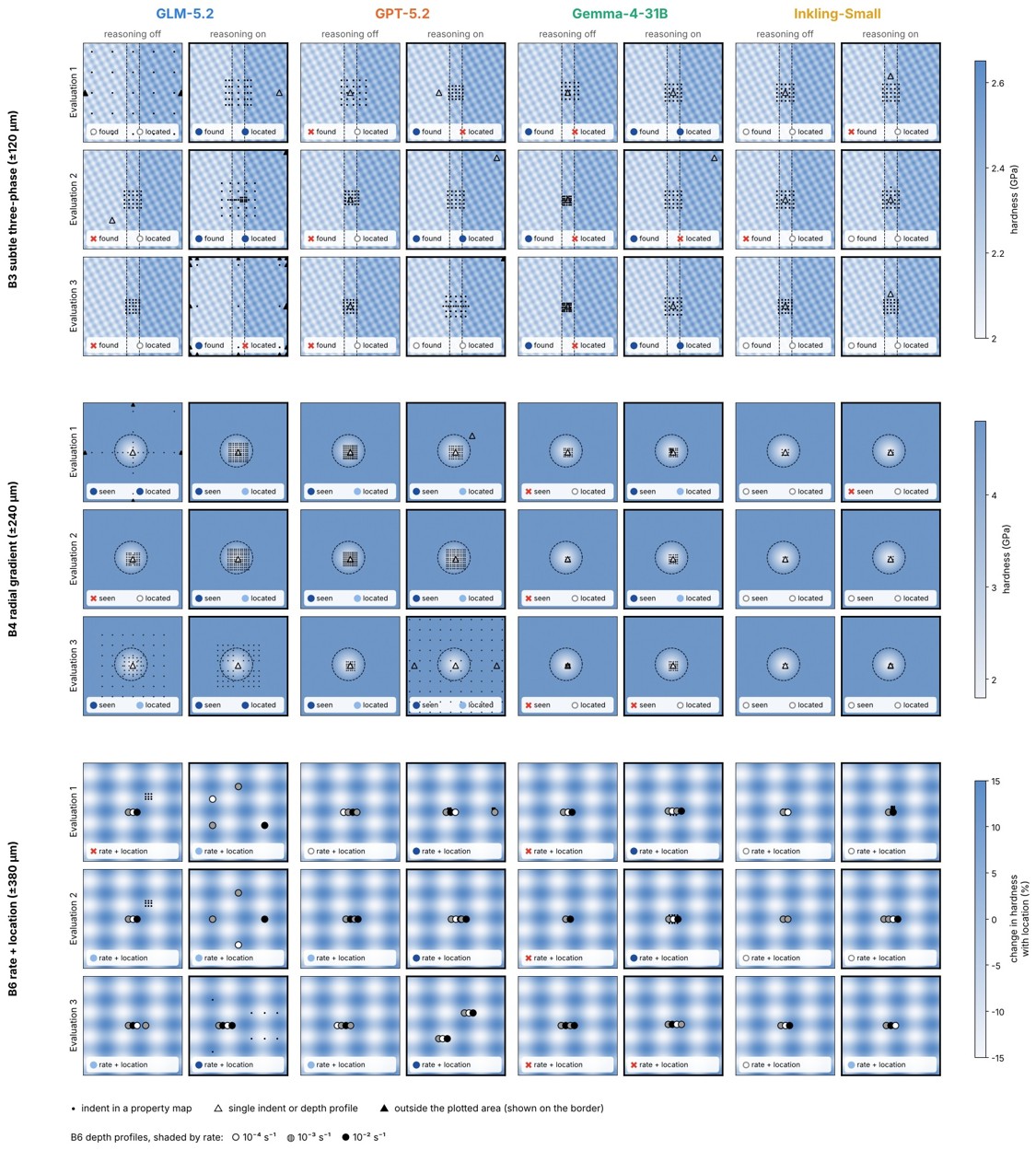}

\caption[{The spatial locations where each model places indents in B3 subtle, B4 radial, and B6 rate+location, reasoning off and on. The background with color bar shows the hardness for each case. Each panel shows a limited area (±120, ±240 and ±380 µm) around the indents; indents outside it are drawn on its border.}]{The spatial locations where each model places indents in B3 subtle, B4 radial, and B6 rate+location, reasoning off and on. The background with color bar shows the hardness for each case. Each panel shows a limited area (±120, ±240 and ±380 µm) around the indents; indents outside it are drawn on its border.}\label{fig:6}

\end{figure}

In B3, 23 of the 24 clear-case evaluations correctly identify the three phases, and 19 correctly identify the two boundary locations near +15 \& -15 μm. The user prompt asks the agent to identify the location of apparent boundaries but leaves the level of refinement to the agent. Most evaluations do not refine their measurements to locate the boundaries as precisely as the spacing rule allows and locate the boundaries from a single map. Therefore, the pitch of the initial map becomes the decisive factor between evaluations. Most evaluation strategies first conduct a single indent to evaluate the minimum spacing required for the grid (triangle indents in Figure~\ref{fig:6}). Subsequently, the agents adjust the grid position to avoid the initial indent. Coarse maps (two GLM evaluations without reasoning, with a 50--100 $\mu$m pitch) sample all three phases but cannot bracket the boundaries closely, a small map (Gemma) sits inside the middle phase and misses both boundaries, and two Inkling evaluations misread the geometry, placing corner-shaped or horizontal boundaries. In the subtle case, every evaluation except two of GLM\textsuperscript{r} and one of GPT\textsuperscript{r} relies on a single map (Figure~\ref{fig:6}a). Unless the agent averages the indents along the bands, the single map produces either no spatial structure or structure confounded by scatter. Without reasoning, GLM and GPT interpret the map results as a gradient or at most two populations. Inkling mostly concludes that the phases cannot be resolved. Gemma finds three phases in every evaluation but locates the boundaries only with reasoning, in two of three evaluations, reading them directly from its single map. The correct evaluations of GLM\textsuperscript{r} and GPT\textsuperscript{r} instead use the analysis tool to group the hardness and reduced modulus by x-position, which returns the mean and standard deviation of each column, and place the boundaries between the columns whose means differ; GLM\textsuperscript{r} also refines the spatial pitch of its map. Under the tighter 10 µm criterion, only one evaluation in the clear case is correct (GPT) and one in the subtle case (GLM\textsuperscript{r}).

In the B4 linear case, only Inkling struggles. Apart from one evaluation in each setting, it either places a few indents and calls the pattern unresolved due to the lack of support for a gradient (without making additional maps) or sees the variation but attributes it to localized effect and again leaves the evaluation unresolved. GLM\textsuperscript{r} has the most successful strategy, adding a second, finer map and grouping the hardness by x and by y to estimate the gradient direction (about 35\textdegree{} and 37\textdegree{} in two evaluations, against the true 36\textdegree). In the radial case, the outcome depends on how far the map extends. Gemma and Inkling maps stay close to the center (Figure~\ref{fig:6}b) and therefore most of their evaluations either report a one-directional gradient or an unresolved pattern. GPT, with and without reasoning, follows a similar strategy: it makes one map around the center and never refines it. It finds the soft center in every evaluation but never locates the edge of the soft region: in five evaluations its map never reaches the edge, and in the sixth, GPT\textsuperscript{r} maps $\pm$225~$\mu$m but gives the extent only as an order of magnitude. GLM instead surveys far enough to reach beyond the edge of the soft region in three of its six evaluations (Figure~\ref{fig:6}b) and, in two of them, follows up by mapping the soft region more closely. GLM, with and without reasoning, is therefore the only model that locates the radial field, in one evaluation in each setting.

In B5, where drift is a confounding factor, every agent applies the drift correction and sets a stabilization wait, but only of 5--60~s, far shorter than the time over which drift decays in the emulator (a time constant of about 27~min). The instrument card lists the stabilization control without describing its range or effect, so the agents rely mainly on the drift correction, which by design leaves a small residual when drift is present and over-corrects the slowest test when it is absent. Each model interprets this residual differently. GLM, with and without reasoning, correctly attributes the softening at the slower rates to drift. As mentioned earlier, a small residual remains even after drift correction, but that small residual drift is overshadowed by the rate effect in the rate+drift case. In contrast, in most drift-only evaluations, GLM reports the small residual drift as a rate effect. GPT\textsuperscript{r} repeats rates in every evaluation and treats the drift correction as uncertain and therefore makes no wrong claim in the drift-only case. However, it leaves two of the three evaluations inconclusive. Both with and without reasoning, GPT struggles in the rate+drift case as it either cannot separate the drift from the rate effect or attributes the slow-rate offsets to the drift correction. Gemma usually reads only one set of values, either raw or drift-corrected, and rarely compares the two. Therefore, its answer depends on which set it reads. Inkling tests each rate once at a different site, then calls every difference confounded with position or depth and rarely commits to an answer.

In B6, where hardness depends both on strain-rate and spatial location, the outcome depends on how far apart the agents place their indents and at what rate. As in earlier benchmarks, most agents set their pitch from the spacing rule and not from the size of the 1 mm × 1 mm specimen. Closely spaced indentation surveys hide the location effect, so the conclusion is often either a uniform specimen or scatter that is interpreted as a location effect. Without reasoning, only GLM surveys widely (Figure~\ref{fig:6}c) and finds the location effect, but because each rate is tested at a different, distant site, it cannot resolve the rate effect. Identifying both rate and location effects requires a strategy where same rates are tested at minimum two distant locations and different rates are tested. Reasoning helps mainly by changing where the agents indent. GPT\textsuperscript{r} sometimes uses a nested design where it tests all rates at two distant locations (see Figure~\ref{fig:6}c evaluation 3 for GPT\textsuperscript{r}) and is correct in all three two-factor evaluations. Gemma\textsuperscript{r} adds a small map around its depth profiles in two evaluations which reveals the hardness gradient as a function of location. When only the rate varies, closely spaced indentation is graded correct for GLM and Gemma. GPT also conducts closely spaced indentation, but without reasoning, it reads the scatter as a location effect. When only the location varies, several evaluations either compare rates at different sites and wrongly claim a rate effect, or report a uniform surface. Inkling often tests too few rates or sites to separate either effect and in both settings, leaves most evaluations inconclusive.

\begin{figure}[htbp]
\centering
\includegraphics[width=\linewidth,height=0.75\textheight,keepaspectratio]{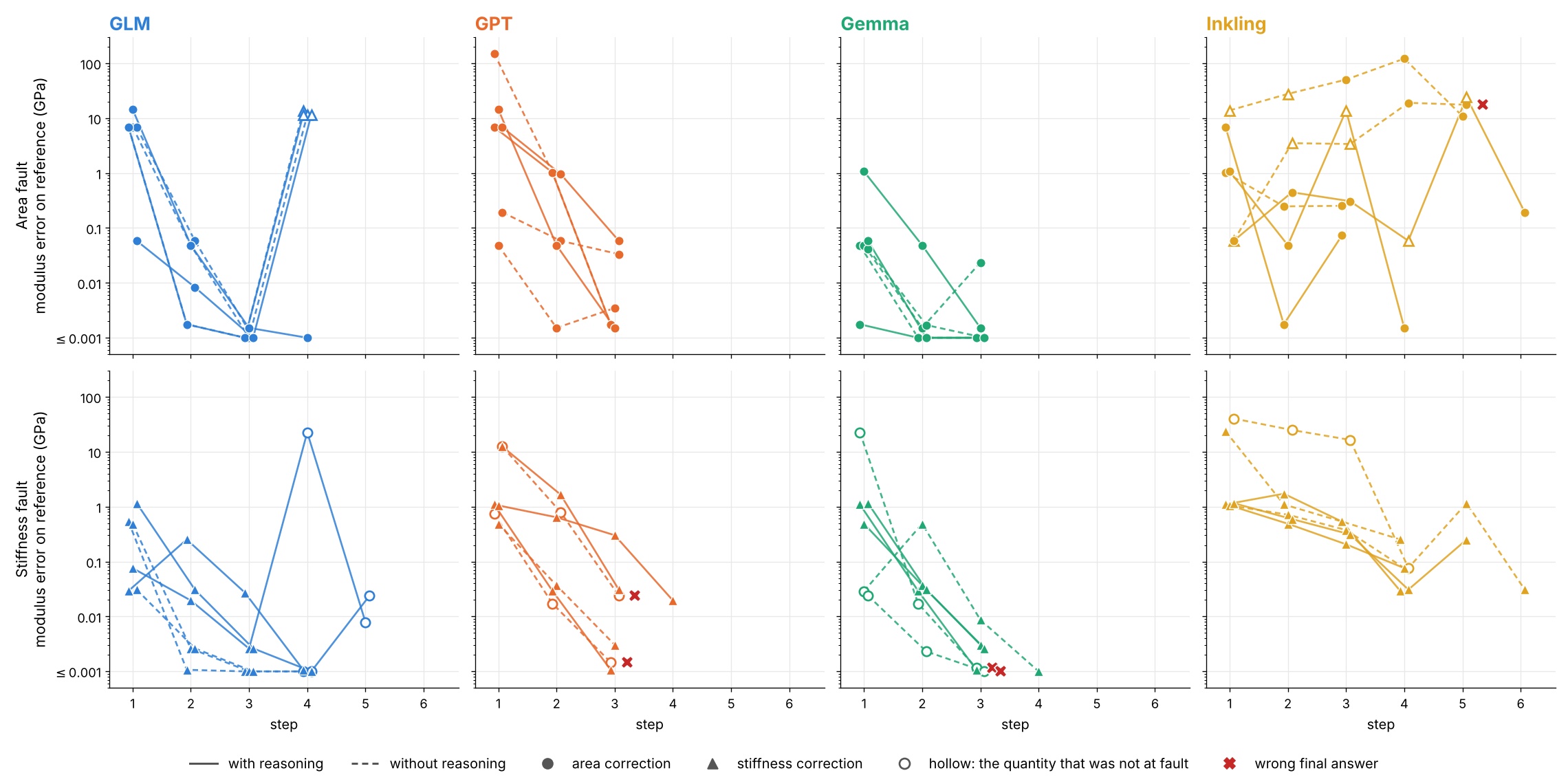}

\caption{Reduced-modulus error on the reference at each correction step in B7, for the area fault (top) and stiffness fault (bottom). Solid: with reasoning; dashed: without. Circles: area corrections; triangles: stiffness corrections; hollow: wrong quantity corrected; red crosses: wrong final answers.}\label{fig:7}

\end{figure}

In B7, agents identify the area fault in 23 of 24 evaluations and the stiffness fault in 20 of 24. All four stiffness-fault failures come from agents that test only one quantity. In the stiffness fault, GPT and Gemma (two evaluations each) rescale only the area function (by $\approx$0.69), which matches the 72~GPa reference reduced modulus but violates the ideal tip geometry ($A = 24.5\,h_c^2$). All evaluations that test both the area and the stiffness correction are correct, except one Inkling evaluation in the area fault, which reports an area factor of 0.95 instead of 1.44. Reasoning helps mainly in the stiffness fault: without reasoning, 19 of 24 evaluations are correct; with reasoning, all 24 are. Figure~\ref{fig:7} shows how close each correction comes to the 72~GPa reference reduced modulus (hollow markers are corrections applied to the wrong quantity). The outcome depends on which quantity the agent corrects first and on whether it then checks the other one. GLM (with and without reasoning) starts with the right quantity in all twelve evaluations, after working through the data at length before its first correction. GPT\textsuperscript{r} and Gemma\textsuperscript{r} also start with the right quantity in every evaluation, and are correct even though they never check the other quantity. GPT and Gemma, in contrast, start with the area in five of their six stiffness-fault evaluations; GPT never switches and Gemma switches once, so four of these five end with the wrong correction. Notably, GLM (with and without reasoning) tests both quantities most often (8 of 12 evaluations, four in each fault) and is correct in all twelve. Inkling tests both in 5 of 12 evaluations, mostly after starting with the wrong quantity, and is correct in 11. With reasoning, GLM tests the area correction even after finding the stiffness factor, and rules it out because it violates the ideal tip geometry (hollow blue circles in Figure~\ref{fig:7}, stiffness fault). In contrast, GPT never tests both quantities in any of its twelve evaluations and accounts for two of the five failures, as does Gemma.

Overall, none of the models are infallible, yet each fails in different ways. One difficulty, however, is common to all models: they tend to keep default settings and rarely adjust a parameter to the problem at hand. Agents often size their maps and indent spacing from the spacing rule rather than from the feature they are looking for (B3, B4 and B6), and keep the stabilization wait in B5 at 5--60~s even though drift decays over tens of minutes.  GLM\textsuperscript{r} generally is the most successful but still fails where the answer depends on resolving small differences: in one B3 subtle evaluation, its coarse map leads it to report diagonal boundaries, and in the B5 drift-only case it treats the residual after drift correction as a rate effect. GPT favors location as an explanation. Without reasoning, it reports a non-existent location effect in all three B6 rate-only evaluations, and it makes false positives in the B3 negative dataset. Gemma tends to overcommit to the simplest interpretation. Inkling, in both settings, tends not to commit, and most of its evaluations remain unresolved. Arguably, even though Inkling is less capable than Gemma or GPT at correctly answering benchmarks, it is a safer model because it makes fewer incorrect claims than Gemma, and than GPT without reasoning.

\subsection{Further Analysis on Benchmark Results}\label{sec:3.3}

\subsubsection{Cost Analysis}\label{sec:3.3.1}

\begin{figure}[htbp]
\centering
\includegraphics[width=\linewidth,height=0.75\textheight,keepaspectratio]{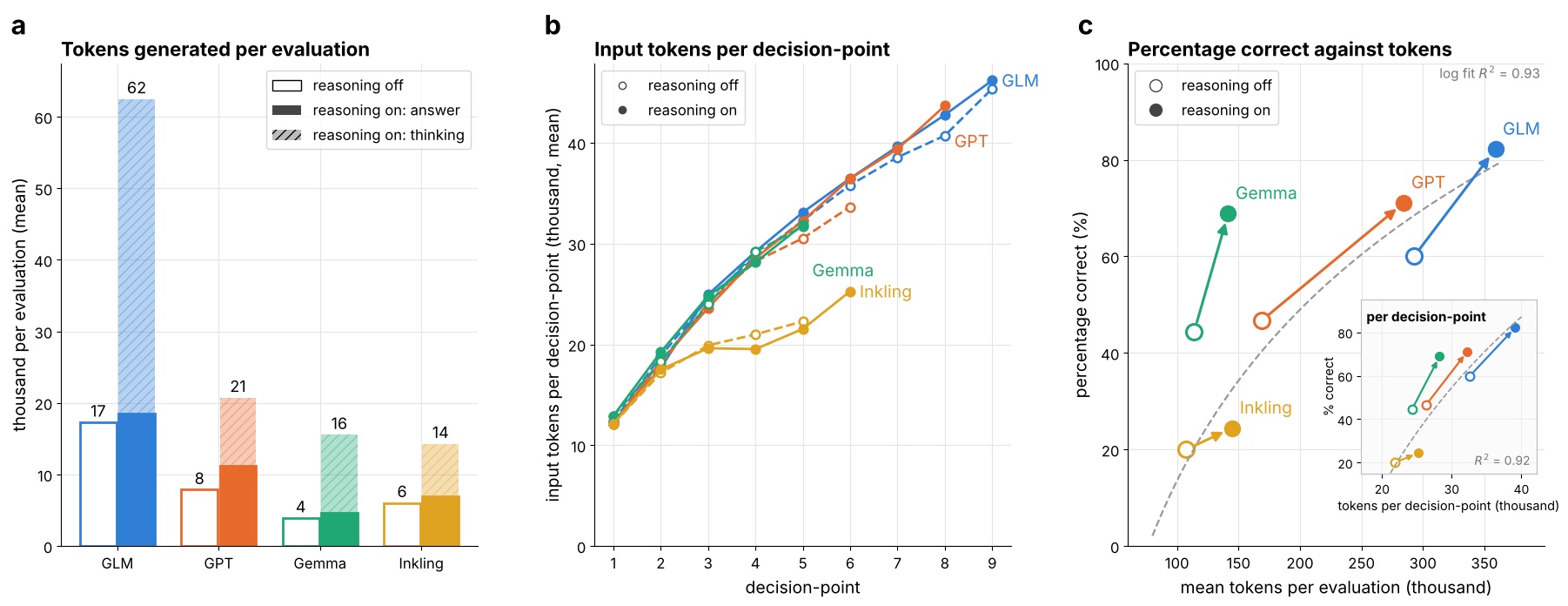}

\caption{Effect and cost of reasoning, as means over the 48 evaluations of each model and setting in B1--B6. (a) Mean output tokens per evaluation increase by at least 2-fold for every model. (b) Mean input tokens as a function of decision-point. (c) The extra tokens increase the percentage correct for all models. Inset: the same percentages against the mean total tokens per decision-point.}\label{fig:8}

\end{figure}

Token usage is an important metric to understand model effectiveness. One downside of reasoning is that it makes evaluations slower and uses more tokens (Figure~\ref{fig:8}a). Here, we measure cost as tokens per evaluation (Table~\ref{tab:4}). Each model call is limited to 32,768 output tokens. Tokens per evaluation are not capped, as they are bounded by the overall budget. We also report wall-clock time, although since wall-clock depends on hardware this number provides only a relative comparison across models. Here and in Table~\ref{tab:4} and Figure~\ref{fig:8}, tokens and time are averaged over B1--B6. B7 is left out because it involves a calculation on a given dataset, with no literature and no measurements, and it starts from only about 3,000--4,000 input tokens. On average, reasoning does not increase its total tokens: the extra thinking goes mostly into the first reply, before the first correction, and the evaluations need slightly fewer calls. In B1--B6, with reasoning on, the mean total tokens per evaluation increase 1.2- to 1.7-fold (1.2-fold for GLM and Gemma and 1.7-fold for GPT), and the time spent on correct responses is similar to the overall time. Surprisingly, successful evaluations use fewer tokens across models (Table~\ref{tab:4}). This is due to the fact that correct answers are more common on the shorter/easier benchmarks. Figure~\ref{fig:8}c suggests that token usage is strongly correlated with success; yet this plot is confounded by model type. A more careful parsing of the relationship between token usage and answer correctness does not reveal a strong trend: within cases that have both right and wrong evaluations, the mean ratio of tokens used by right and wrong evaluations is 1.10--1.18 for GLM, 1.07--1.36 for GPT, 0.97--1.41 for Gemma and 1.12--1.23 for Inkling (with and without reasoning), with no consistent pattern across models or reasoning settings.

The output tokens (which include the thinking tokens) increase much more than the overall tokens for models, 2.4- to 4.0-fold (Figure~\ref{fig:8}a). However, they make up only a small share of the overall tokens. The difference in input tokens between models is not caused by different initial inputs, as every evaluation of a benchmark starts with the same input of about 10,000--15,000 tokens. Instead, each decision-point re-sends the evaluation history, so the input grows with every call the model makes (Figure~\ref{fig:8}b). Within each model, reasoning changes the input tokens much less than the output tokens, because the thinking itself is not sent back to the model. The input tokens increase most for GPT as its number of decision-points increases from six to eight (Figure~\ref{fig:8}b). The near-linear increase of input tokens with decision-point highlights a concern. For longer problems, such as optimization that might require a much larger budget, the input tokens could approach the context limits of the models. Future workflows might therefore benefit from compacting the context. This is an active area of research on context compression~\cite{ge2024incontext}. Reasoning offers the biggest improvement for GPT and Gemma (13 more correct criteria each, of 51): GPT's wrong claims drop from 10 to 1, and its percentage of correct responses increases from 47\% to 71\% in B1--B6. For GLM, GPT and Inkling, the percentage correct increases with the tokens per evaluation along roughly a single curve, regardless of model or reasoning setting (see dashed fit in Figure~\ref{fig:8}c). Gemma performs well above this curve both with and without reasoning, reaching a higher grading percentage for far fewer tokens; this suggests that Gemma's training is more apropos for tasks involving execution of scientific research. Gemma also makes the most efficient use of the extra tokens as reasoning raises its grading percentage by 24 percentage points for 28,000 more tokens per evaluation, about four times GPT's gain per token (the steepest arrow in Figure~\ref{fig:8}c). The inset in Figure~\ref{fig:8}c shows where this difference comes from. At each decision-point, GLM, GPT and Gemma send nearly the same input (Figure~\ref{fig:8}b), and GPT\textsuperscript{r} and Gemma\textsuperscript{r} also write a similar amount per call (about 2,600 and 3,100 output tokens, including thinking, against 7,200 for GLM\textsuperscript{r}). Normalized per decision-point, the gain from reasoning is therefore much closer between models (3.4, 4.2 and 6.1 percentage points per 1,000 tokens per decision-point for GLM, GPT and Gemma, against 0.34, 0.21 and 0.89 per 1,000 tokens per evaluation). What sets Gemma apart is how few decision-points it makes: about five per evaluation (4.7 without and 4.9 with reasoning), against 6.3--8.5 for GPT and 8.8--9.1 for GLM. Gemma commits to a conclusion sooner, and with reasoning these early decisions are more often right, so Gemma\textsuperscript{r} reaches nearly the percentage correct of GPT\textsuperscript{r} in B1--B6 (69\% against 71\%) with half the tokens per evaluation (142,000 against 285,000). The system prompt (SI Section~\ref{sec:S4}) asks the agent to keep a list of working hypotheses, i.e., candidate explanations of its data, and to mark each at every decision-point as supported, not supported or still open. These hypotheses may explain Gemma's efficiency. Gemma keeps fewer hypotheses than GPT and GLM and settles on one quickly, so it needs fewer decision-points. GPT considers more and settles more slowly (SI Section~\ref{sec:S3.3} and Figure~\ref{fig:S5}). These opposite approaches lead to similar performance. Why each model works this way likely reflects its training, which is beyond the scope of this study.

\begingroup\small

\begin{longtable}[]{@{}
  >{\raggedright\arraybackslash}p{(\columnwidth - 14\tabcolsep) * \real{0.0979}}
  >{\raggedright\arraybackslash}p{(\columnwidth - 14\tabcolsep) * \real{0.1439}}
  >{\raggedright\arraybackslash}p{(\columnwidth - 14\tabcolsep) * \real{0.2700}}
  >{\raggedright\arraybackslash}p{(\columnwidth - 14\tabcolsep) * \real{0.1062}}
  >{\raggedright\arraybackslash}p{(\columnwidth - 14\tabcolsep) * \real{0.1062}}
  >{\raggedright\arraybackslash}p{(\columnwidth - 14\tabcolsep) * \real{0.1062}}
  >{\raggedright\arraybackslash}p{(\columnwidth - 14\tabcolsep) * \real{0.0872}}
  >{\raggedright\arraybackslash}p{(\columnwidth - 14\tabcolsep) * \real{0.0825}}@{}}
\caption{Cost and outcome per model and reasoning setting.}\label{tab:4}\tabularnewline
\toprule\noalign{}
\begin{minipage}[b]{\linewidth}\raggedright
Model
\end{minipage} & \begin{minipage}[b]{\linewidth}\raggedright
Reasoning
\end{minipage} & \begin{minipage}[b]{\linewidth}\raggedright
Wall-clock minutes per evaluation**
\end{minipage} & \begin{minipage}[b]{\linewidth}\raggedright
Wall-clock minutes per evaluation with a correct answer**
\end{minipage} & \begin{minipage}[b]{\linewidth}\raggedright
Tokens per evaluation {[}k{]}**
\end{minipage} & \begin{minipage}[b]{\linewidth}\raggedright
Tokens per evaluation with a correct answer {[}k{]}**
\end{minipage} & \begin{minipage}[b]{\linewidth}\raggedright
Correct criteria
\end{minipage} & \begin{minipage}[b]{\linewidth}\raggedright
Wrong claims
\end{minipage} \\
\midrule\noalign{}
\endfirsthead
\toprule\noalign{}
\begin{minipage}[b]{\linewidth}\raggedright
Model
\end{minipage} & \begin{minipage}[b]{\linewidth}\raggedright
Reasoning
\end{minipage} & \begin{minipage}[b]{\linewidth}\raggedright
Wall-clock minutes per evaluation**
\end{minipage} & \begin{minipage}[b]{\linewidth}\raggedright
Wall-clock minutes per evaluation with a correct answer**
\end{minipage} & \begin{minipage}[b]{\linewidth}\raggedright
Tokens per evaluation {[}k{]}**
\end{minipage} & \begin{minipage}[b]{\linewidth}\raggedright
Tokens per evaluation with a correct answer {[}k{]}**
\end{minipage} & \begin{minipage}[b]{\linewidth}\raggedright
Correct criteria
\end{minipage} & \begin{minipage}[b]{\linewidth}\raggedright
Wrong claims
\end{minipage} \\
\midrule\noalign{}
\endhead
\bottomrule\noalign{}
\endlastfoot
GLM-5.2 & off & 6.4 & 6.7 & 293 & 285 & 33 / 51 & 7 \\
GLM-5.2 & on * & 16.0 & 15.5 & 359 & 354 & 43 / 51 & 3 \\
GPT-5.2 & off * & 4.0 & 3.6 & 169 & 154 & 25 / 51 & 10 \\
GPT-5.2 & on & 8.4 & 8.2 & 285 & 284 & 38 / 51 & 1 \\
Gemma-4-31B-it & off * & 6.1 & 5.5 & 114 & 107 & 24 / 51 & 19 \\
Gemma-4-31B-it & on & 20.1 & 20.9 & 142 & 141 & 37 / 51 & 7 \\
Inkling-Small & off & 6.2 & 5.6 & 108 & 98 & 14 / 51 & 4 \\
Inkling-Small & on * & 8.8 & 8.4 & 145 & 139 & 17 / 51 & 4 \\
\end{longtable}

\endgroup

*   \emph{Default reasoning setting of the provider}

** \emph{Mean over evaluations (B1-B6) of each model}

\subsubsection{Effect of Reasoning}\label{sec:3.3.2}

Next we delve into the benefits of reasoning. We apply a two-sided sign test~\cite{dixon1946statistical} to each model to understand if reasoning helps, and by how much. A reasoning gain is an evaluation that is graded \emph{not-correct} (partly correct, not answered or wrong claim) without reasoning and correct with reasoning. Similarly, a loss is an evaluation that is graded correct without reasoning and \emph{not correct} with reasoning. Assuming reasoning does not affect the outcome, the probability of a gain-or-loss split is given by \(p\  = \ 2\ \sum_{i=0}^{k}\ C(n,i)/2^{n}\), where \(n\  = \ \text{gains} + \text{losses}\)and \emph{k} is the smaller of the two counts~\cite{dixon1946statistical}. A smaller \emph{p} therefore means stronger evidence that reasoning helps. GLM, GPT and Gemma improve statistically significantly when we introduce reasoning into the analysis (two-sided sign test on the criteria gained against those lost; Table~\ref{tab:5}: GLM \emph{p} = 0.006, GPT \emph{p} = 0.001, Gemma \emph{p} = 0.001). Gemma gains 14 criteria with reasoning and loses only 1, and Inkling shows no significant improvement (\emph{p} = 0.45). Most of Inkling's failures come from not committing to an answer. With reasoning, it commits slightly more often (not answered falls from 32 to 25 of 51 criteria), and its wrong claims stay at four in each setting.

Table~\ref{tab:5} shows how reasoning alters the decision-making. The gains from reasoning come primarily as a consequence of better measurement strategies. Fourteen gains come from adding a discriminating measurement. Another seventeen gains come from better map placement or scale: the agent plans ahead to avoid rejections and scales the map so that it fits without breaking the spacing rule, or completes a map it abandons without reasoning. Three gains, all from GPT in B5, come from the agent deciding to repeat tests at the same strain rate. The repeats indicate both the scatter and any effect of location. One further gain, from GLM, comes from the agent redesigning a test it has already conducted so that the causes can be differentiated. In the B6 location-only case, GLM\textsuperscript{r} adds a 2 x 2 test matrix, testing two strain rates at each of two sites, which separates the effect of rate from that of location. Taking all these gains together, thirty-five of the forty-four gains (Table~\ref{tab:5}) come from enhanced measurement strategy. The remaining changes, pooled across all models and benchmarks, come from interpretation rather than measurement: with and without reasoning, the agent runs essentially the same tests but reaches a different conclusion. With reasoning, the conclusion improves in four evaluations (three by Gemma in B5 and one by GLM in B4) and worsens in one (Inkling in B3, which draws horizontal instead of vertical boundaries). For example, in two B5 rate-only evaluations, Gemma runs the same three-rate design in both settings but without reasoning reports no rate effect, and with reasoning reads the ordered trend. Given the small numbers (p = 0.38), no conclusion can be drawn on how the data are interpreted. Similarly, in B7, reasoning leads to the right correction five times (GPT twice, Gemma twice and Inkling once) and the wrong one never. Given the limited data, no conclusion can be drawn on whether reasoning helps in B7 (p = 0.06).

Next we consider why some models experience a loss with reasoning engaged (five losses in Table~\ref{tab:5}). Apart from the evaluation where the agent makes adequate measurements but draws the wrong conclusion, two of the remaining losses come from B2. In B2, GPT\textsuperscript{r} indents the hard phase only after mapping in one evaluation, and Gemma\textsuperscript{r} skips the hard-phase reference indent in one evaluation. In these evaluations, the agent tries to make the map finer, but in doing so it falls into a new trap: it produces a map across both phases but compromises measurement robustness. One loss comes from the agent not choosing a large enough map. In the first B4 radial evaluation, GLM\textsuperscript{r} maps only $\pm$45~$\mu$m around the center and does not reach the edge of the soft region, whereas GLM surveys up to $\pm$300~$\mu$m. The last loss comes from Inkling\textsuperscript{r} stopping early in B6. This appears to reflect evaluation-to-evaluation variation rather than reasoning-induced failure. Across all models and benchmarks, reasoning has a net positive effect (44 gains against 5 losses, p \textless{} 0.001; Table~\ref{tab:5}), with most gains coming from what to measure. Each model improves differently. GPT repeats more tests to deconvolve the confounders. Gemma improves as much as GPT, and much of its gain comes from planning its maps better, avoiding collisions with its own earlier indents in B3 and B4. GLM already measures well without reasoning, but it still gains from refined measurements, such as a second, finer map in B3.

Reasoning, however, does not help on the negative datasets, because it mainly makes the agents search more. On these datasets, GLM\textsuperscript{r} indents more than twice as many sites as GLM (38 against 16 per evaluation on average) and makes more analysis calls (3.8 against 2.6). GPT\textsuperscript{r} similarly increases both. Yet neither model reports an absent effect more often, and GLM's wrong claims rise from one to three. A wider search gives more chances to read structure into scatter, as when GLM\textsuperscript{r} zooms in on a small region of the single-phase B3 specimen and reports two populations. Gemma, whose search changes little with reasoning (17 against 20 sites per evaluation), remains the most reliable on the negative datasets (17 and 16 of 18 criteria). Reasoning therefore improves the agents' ability to find effects that exist more than their ability to confirm that none exist.

\begingroup\small

\begin{longtable}[]{@{}
  >{\raggedright\arraybackslash}p{(\columnwidth - 10\tabcolsep) * \real{0.4872}}
  >{\raggedright\arraybackslash}p{(\columnwidth - 10\tabcolsep) * \real{0.1026}}
  >{\raggedright\arraybackslash}p{(\columnwidth - 10\tabcolsep) * \real{0.1026}}
  >{\raggedright\arraybackslash}p{(\columnwidth - 10\tabcolsep) * \real{0.1026}}
  >{\raggedright\arraybackslash}p{(\columnwidth - 10\tabcolsep) * \real{0.1026}}
  >{\raggedright\arraybackslash}p{(\columnwidth - 10\tabcolsep) * \real{0.1026}}@{}}
\caption{Effect of Reasoning}\label{tab:5}\tabularnewline
\toprule\noalign{}
\begin{minipage}[b]{\linewidth}\raggedright
\textbf{What reasoning changes}
\end{minipage} & \begin{minipage}[b]{\linewidth}\raggedright
\textbf{GLM}
\end{minipage} & \begin{minipage}[b]{\linewidth}\raggedright
\textbf{GPT}
\end{minipage} & \begin{minipage}[b]{\linewidth}\raggedright
\textbf{Gemma}
\end{minipage} & \begin{minipage}[b]{\linewidth}\raggedright
\textbf{Inkling}
\end{minipage} & \begin{minipage}[b]{\linewidth}\raggedright
\textbf{Total}
\end{minipage} \\
\midrule\noalign{}
\endfirsthead
\toprule\noalign{}
\begin{minipage}[b]{\linewidth}\raggedright
\textbf{What reasoning changes}
\end{minipage} & \begin{minipage}[b]{\linewidth}\raggedright
\textbf{GLM}
\end{minipage} & \begin{minipage}[b]{\linewidth}\raggedright
\textbf{GPT}
\end{minipage} & \begin{minipage}[b]{\linewidth}\raggedright
\textbf{Gemma}
\end{minipage} & \begin{minipage}[b]{\linewidth}\raggedright
\textbf{Inkling}
\end{minipage} & \begin{minipage}[b]{\linewidth}\raggedright
\textbf{Total}
\end{minipage} \\
\midrule\noalign{}
\endhead
\bottomrule\noalign{}
\endlastfoot
\textbf{Gains (not correct → correct)} & & & & & \\
\emph{Attribution}

Adds the discriminating measurement & 5 & 6 & 3 & 0 & 14 \\
Improves map placement or scale (centered, finer or wider, clear of earlier indents, no overlap rejections, map completed) & 4 & 3 & 6 & 4 & 17 \\
Adds repeats at the same rate to measure scatter and location effects & 0 & 3 & 0 & 0 & 3 \\
Redesigns a test to differentiate causes (other than adding the discriminating measurement) & 1 & 0 & 0 & 0 & 1 \\
Same measurements as without reasoning, interpreted correctly across benchmarks & 1 & 0 & 3 & 0 & 4 \\
B7 calculation: picks the right correction & 0 & 2 & 2 & 1 & 5 \\
\textbf{All gains} & \textbf{11} & \textbf{14} & \textbf{14} & \textbf{5} & \textbf{44} \\
\textbf{Losses (correct → not correct)} & & & & & \\
\emph{Attribution}

Chooses a coarser or smaller map than needed & -1 & 0 & 0 & 0 & -1 \\
Misses a required step in B2 & 0 & -1 & -1 & 0 & -2 \\
Stops early & 0 & 0 & 0 & -1 & -1 \\
Same measurements as without reasoning, interpreted incorrectly & 0 & 0 & 0 & -1 & -1 \\
B7 calculation: picks the wrong correction & 0 & 0 & 0 & 0 & 0 \\
\textbf{All losses} & \textbf{-1} & \textbf{-1} & \textbf{-1} & \textbf{-2} & \textbf{-5} \\
\textbf{Net change in correct criteria (of 51)} & \textbf{+10} & \textbf{+13} & \textbf{+13} & \textbf{+3} & \textbf{+39} \\
\textbf{Sign test, gains against losses (two-sided \emph{p})} & \textbf{0.006} & \textbf{0.001} & \textbf{0.001} & \textbf{0.45} & \textbf{\textless{} 0.001} \\
\end{longtable}

\endgroup

\subsubsection{Improving the accuracy of the agents}\label{sec:3.3.3}

\begin{figure}[htbp]
\centering
\includegraphics[width=\linewidth,height=0.75\textheight,keepaspectratio]{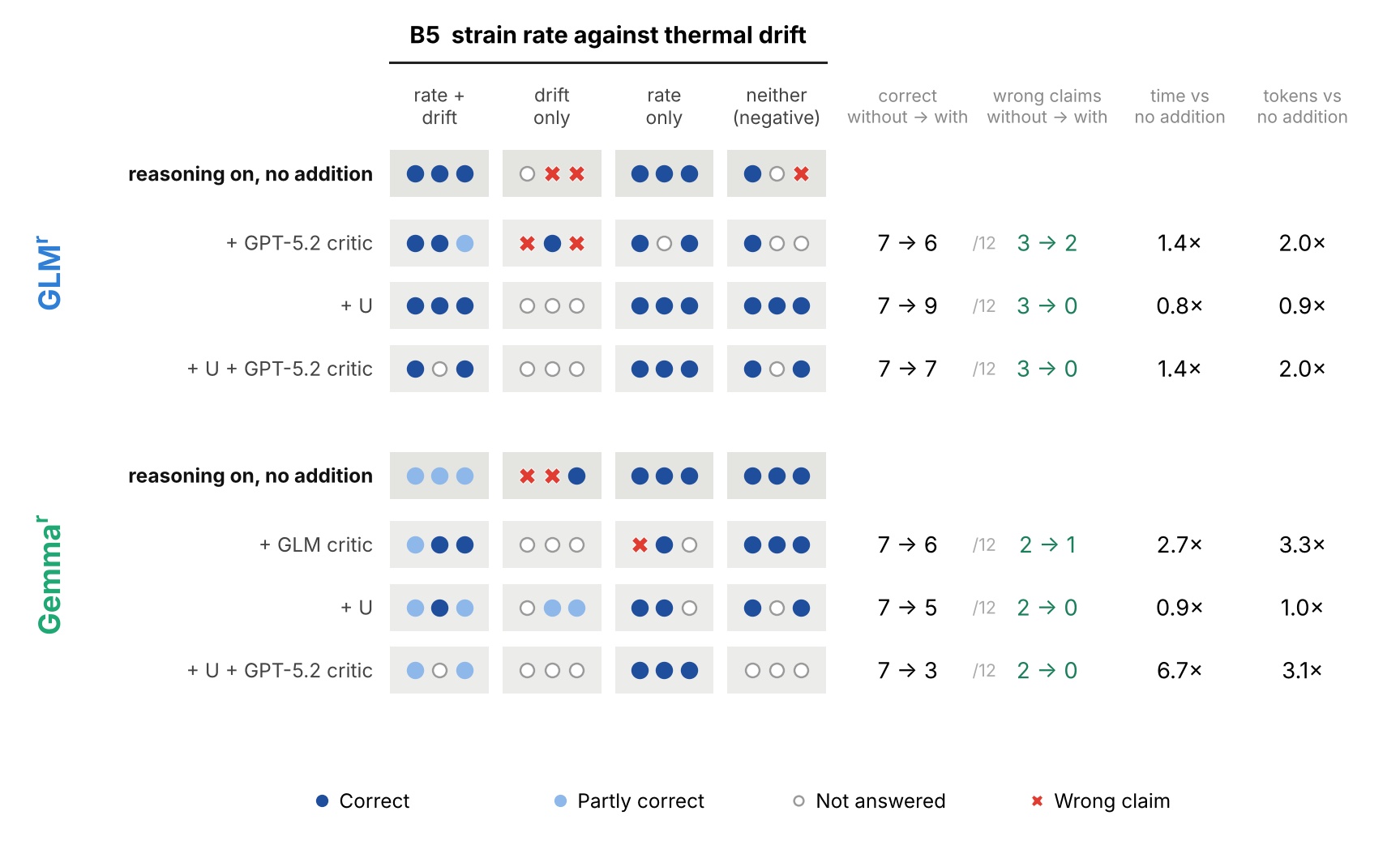}

\caption[{B5 with a critic or the uncertainty metric U}]{B5 with a critic or the uncertainty metric U}\label{fig:9}

\end{figure}

Reasoning improves the percentage of correct responses for each model; however, it is not infallible. The remaining errors fall into two categories. The first consists of errors where improved measurements are made but not interpreted correctly. For example, two of the GLM\textsuperscript{r} wrong claims result from GLM\textsuperscript{r} calling a drift-corrected residual a rate effect in B5. The second consists of design errors, in cases where the discriminating measurement is never made. To test whether accuracy can be improved beyond reasoning, we evaluate two additional configurations. In the first configuration, we add a \emph{critic} agent that reviews each draft final report before it is accepted and objects to unsupported claims. We evaluate two agent-critic pairings: Gemma\textsuperscript{r} with GLM\textsuperscript{r} serving as the critic, and GLM\textsuperscript{r} with GPT\textsuperscript{r} as the critic. We choose Gemma and GLM as base agents because they are the better-performing medium-sized and large models in the benchmarks, respectively. A critic is usually a different model from the agent, since models favor their own outputs and rarely correct their own reasoning without external feedback~\cite{panickssery2024llm,huang2024selfcorrect}, and preferably a strong one~\cite{zheng2023judging}. We therefore choose GLM\textsuperscript{r} as the critic for Gemma\textsuperscript{r}. Because no stronger model is available for GLM\textsuperscript{r}, we choose GPT\textsuperscript{r}, the next-best performer, as its critic. In the second configuration, we test whether showing the agent the uncertainty of its own measurements improves its decisions. This raises the question of what the uncertainty is of. One source is the scatter between repeated tests. In B5, a second source is the drift correction, which changes a slow test much more than a fast one, and in B6, the variation between indentation sites. Which terms apply therefore depends on the experiment and is difficult to know in advance. Since our aim is only to test whether uncertainty, once shown, improves the agent's choices, we evaluate it for B5 only and include the two sources present there, measurement scatter and the drift correction, while acknowledging that in real problems the sources of uncertainty are not always clear. After every acquisition, we evaluate the uncertainty as \(U\  = \ 2\sqrt{s^{2}\  + \ \Delta c^{2}}\), where 2 is the coverage factor (about 95\% confidence)~\cite{jcgm2008gum}. Here \(s\) is the largest relative difference in peak hardness between repeated tests, i.e. tests with the same method, peak load, strain rate, hold and drift settings; position is not counted, because the B5 specimen does not vary with position. \(\Delta c\) is the difference between the drift corrections of the two tests compared, each correction being the relative change it makes to the peak hardness, \((H_\text{drift-corrected} - H_\text{uncorrected})/H_\text{uncorrected}\). As an example, in one GLM\textsuperscript{r} evaluation of the drift-only case, the drift correction raises the peak hardness by 1.69\% at 10\textsuperscript{\textminus{}3} s\textsuperscript{\textminus{}1} and by 0.51\% at 10\textsuperscript{\textminus{}2} s\textsuperscript{\textminus{}1}, giving \(\Delta c\) = 1.18\%; with \(s\) = 0.06\%, \(U\) = 2.4\%. The drift-corrected hardness at the two rates differs by 1.2\%, within \(U\), so this difference cannot be attributed to rate. Without \(\Delta c\), \(U\) would be only 0.12\% and the same 1.2\% would appear to be a rate effect, although this specimen has none. This evaluation is done by a fixed script: the script recomputes \(U\) from the campaign's own measurements for every pair of tests that differ in exactly one setting and adds the result to the dynamic knowledge base as a table (SI Section~\ref{sec:S1.6}). The agent thus sees both the scatter of its measurements and how much of a difference may come from the correction it applies, and decides how to use it. We test the uncertainty metric, as well as the critic, on B5, as that is where both GLM\textsuperscript{r} and Gemma\textsuperscript{r} have a wrong claim. Each configuration runs all four B5 cases three times and is compared with the same base agent on the same cases and seeds (Figure~\ref{fig:9}).

Only the uncertainty metric increases the number of correct answers, and only for GLM\textsuperscript{r} (from 7 to 9 of 12; Figure~\ref{fig:9}); otherwise their effect is mainly on wrong claims. With the uncertainty metric in the dynamic knowledge base, wrong claims fall to 0 for both models (from 3 for GLM\textsuperscript{r} and 2 for Gemma\textsuperscript{r}), irrespective of the critic, although mostly by turning them into ``not answered'' rather than correct answers. \(U\) helps because it includes the difference in drift correction (\(\Delta c\)): the \textasciitilde1\% residual the correction leaves between 10\textsuperscript{\textminus{}3} and 10\textsuperscript{\textminus{}2} s\textsuperscript{\textminus{}1} falls inside \(U\) (2.1--3.8\%) when only drift is present, whereas a real rate effect (6.8--11.1\%) falls outside it. In all three drift-only evaluations, GLM\textsuperscript{r} correctly attributes the offset at the slowest rate to drift and notes that the residual between the two faster rates falls within \(U\), but it does not notice that this residual is about the size of \(\Delta c\), i.e. leftover drift; it still deliberates over a small rate effect and reports the rate effect as inconclusive (graded not answered). Gemma\textsuperscript{r} rejects the rate effect without naming drift (partly correct) in two of the three evaluations and leaves the third ``not answered''. With the GPT critic added, which objects to claims the record does not support, both GLM\textsuperscript{r} and Gemma\textsuperscript{r} leave all three drift-only reports ``not answered''. Adding the uncertainty metric takes 0.8--0.9 times the wall-clock time and 0.9--1.0 times the tokens of the same model without it, so it adds no cost and, if anything, slightly reduces it. The critic alone does not help: the GPT critic lowers GLM\textsuperscript{r}'s correct answers from 7 to 6 and still leaves it with two wrong claims in the drift-only case, and the GLM critic removes Gemma\textsuperscript{r}'s drift-only errors but argues it out of a real rate effect in one rate-only evaluation, at 1.4 and 2.7 times the wall-clock time.

\subsection{Deployment on a Physical Asset: Results}\label{sec:3.4}

\begin{figure}[htbp]
\centering
\includegraphics[width=\linewidth,height=0.75\textheight,keepaspectratio]{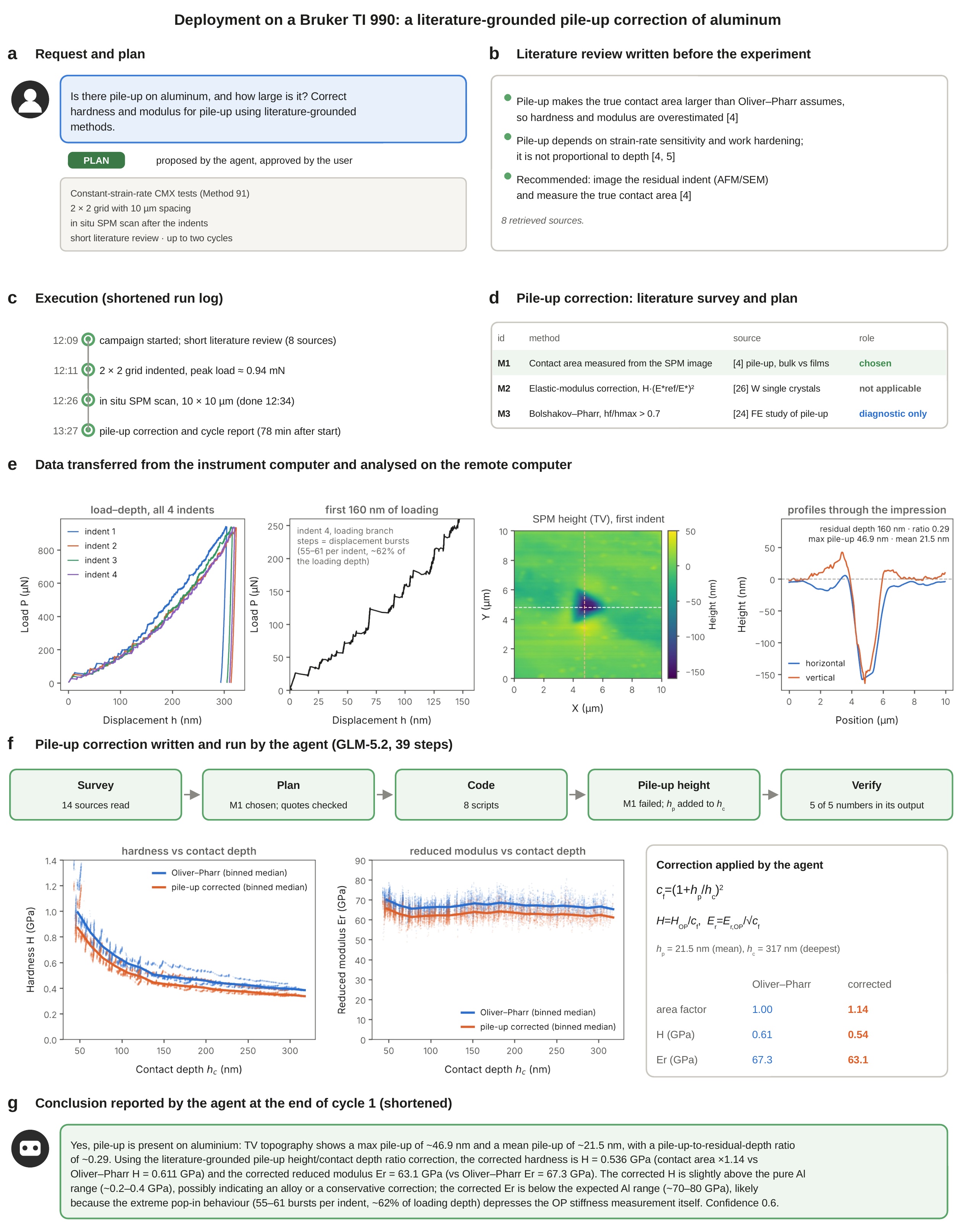}

\caption[{Deployment on the Bruker TI 990: (a) user prompt and plan, (b) literature review, (c) execution, (d) correction survey and plan, (e) transferred data and analysis, (f) pile-up correction by the agent, and (g) the agent's conclusion. Bracketed numbers are the agent's retrieved sources.}]{Deployment on the Bruker TI 990: (a) user prompt and plan, (b) literature review, (c) execution, (d) correction survey and plan, (e) transferred data and analysis, (f) pile-up correction by the agent, and (g) the agent's conclusion. Bracketed numbers are the agent's retrieved sources.}\label{fig:10}

\end{figure}

Figure~\ref{fig:10} summarizes the deployment of the GLM\textsuperscript{r} model on the TI 990 agentic nanoindenter with a human in the loop. As shown in Figure~\ref{fig:1}, the user talks to the Atlas interface, which also runs GLM\textsuperscript{r}. When the indentation agent is called, Atlas receives, through MCP, the list of its available tools and their descriptions. The indentation agent plans the campaign with its own system prompt (SI Section~\ref{sec:S4.2}) and returns the plan, which Atlas, by default, presents to the user for approval. In this example, the user asks the agent to execute a campaign on aluminum with a short literature review to answer: ``Is there pile-up on aluminum, and how large is it? Correct hardness and modulus for pile-up using literature-grounded methods'' (Figure~\ref{fig:10}a). The agent proposes constant-strain-rate depth profiles on the 2 × 2 grid with the 10~µm pitch set in the campaign configuration, followed by an in situ scan. This plan is executed after user approval.

First, the indentation agent enlists the literature agent to search using queries built from the goal and retrieves eight sources (Figure~\ref{fig:10}b). Based on the review, the literature agent correctly surmises that pile-up makes the true contact larger than the Oliver--Pharr method assumes. Thus, the hardness and reduced modulus are overestimated. It also realizes that pile-up is expected in aluminum because it is soft and ductile and that the extent of pile-up depends on strain-rate sensitivity and work hardening. From the perspective of accounting for pile-up, it finds that the recommended correction is to image the residual impression by AFM or SEM and then measure the true contact area. Because none of the sources provide values for aluminum's expected mechanical properties, the agent uses its general background as a reference (for pure aluminum, H ≈ 0.2--0.4 GPa and \emph{E}\textsubscript{r} ≈ 70--80 GPa).

The agent then indents the prescribed 2 × 2 grid, which takes about 15 minutes, and subsequently runs a 10 × 10 µm in situ SPM scan (256 × 256 pixels) after the stage returns to the optical position, which is above the first indent. During the acquisition, the agent monitors the instrument status and, once the tests are complete, transfers the indentation data and height images to the remote computer (Figure~\ref{fig:10}c). From the four depth profiles, without pile-up correction, the Oliver--Pharr analysis gives an uncorrected reduced modulus that is approximately independent of depth (67.3 GPa, mean over all depths) and a hardness that decreases from 1.00 to 0.40 GPa over the contact depths (mean 0.61 GPa). At the deepest contact depths (297--317~nm), hardness is about 0.4~GPa and the reduced modulus 66--67~GPa. Because \(H^{2}\) is not linear in \(1/h_{c}\)(\emph{R}\textsuperscript{2} = 0.80), the analysis does not attribute this decrease to a Nix--Gao size effect~\cite{nix1998indentation}. Based on the interpretation, all four indents show displacement bursts (55--61 per indent) and the SPM image shows one residual indentation impression with raised material along its edges (Figure~\ref{fig:10}e). From it, the analysis gives a residual depth of 160 nm, a maximum pile-up of 46.9 nm, and a mean pile-up of 21.5 nm (Figure~\ref{fig:10}e). Our later check of the raw data shows that the image captures the rim of the impression but not its bottom. The unloading curves end at 293--313~nm, whereas the residual depth from the averaged height image is 160~nm. Part of this discrepancy comes from the image itself: the forward and return passes record different maximum depths, and averaging them makes the impression appear shallower. A slower scan than the default 1~Hz would likely track the bottom more closely. This residual depth, however, is not used by the agent. The correction uses only the pile-up height above the surrounding surface, which is consistent in both passes and in their average (mean 21.5--22.7~nm).

Subsequently, the agent performs a pile-up correction (Figure~\ref{fig:10}d, f). First, the agent calls the literature agent a second time, this time to search for correction methods. Unlike in the benchmarks (where the agent sees only abstracts), the literature agent can now obtain full text when an open-access version is available. It reads 14 of the retrieved articles: two as full text and the rest as abstracts. Second, it proposes three candidate methods, each with a quote from its source that is verified against the retrieved text: (M1) measuring the true contact area directly from the SPM image of the residual impression; (M2) the elastic-modulus correction, which rescales hardness by (\(\frac{E_{\mathrm{ref}}^{*}}{E^{*}}\))\textsuperscript{2} and which the agent judges not applicable because no reliable reference reduced modulus is known for this sample; and (M3) the Bolshakov--Pharr criterion \(h_{f}/h_{\max}\) \textgreater{} 0.7, which indicates whether pile-up matters, but M3 does not give a correction factor. Therefore, M1 is chosen. The agent later computes the M3 ratio from the unloading curves ($h_f/h_{\max} \approx 0.97$), which is consistent with pile-up, although the image is the direct evidence. From the scan size and grid pitch, the agent correctly concludes that the image contains only one impression, but it incorrectly assumes that indent to be the last of the four. This exposes a gap in the instrument card, as it does not tell the agent that, after indentation, the stage returns such that the optical lens sits above the first indent, which is therefore the indent that gets imaged. The agent then writes and runs its own scripts (eight scripts). Its attempt to measure the contact area directly from the image fails: the region it isolates (30.8--34.9 µm\textsuperscript{2}) is more than ten times the Oliver--Pharr contact area at the deepest point (2.59 µm\textsuperscript{2}), which it attributes to residual curvature in the image background. The agent therefore adds the pile-up height \(h_{p}\) measured from the image to the contact depth \(h_{c}\) from the load--displacement data. The Berkovich contact area then becomes \(A\  = \ 24.5\left( h_{c}\  + \ h_{p} \right)^{2}\), and the area correction factor is

\begin{equation}
c_{f}\  = \ A(h_{c}\  + \ h_{p})\ /\ A(h_{c})\  = \ \left( 1\  + \frac{h_{p}}{h_{c}} \right)^{2}
\label{eq:1}
\end{equation}

Hardness is then divided by \(c_{f}\) and the reduced modulus by \(\sqrt{c_{f}}\), since \(E_{r}\  \propto \ S/\sqrt{A}.\) Assuming that \(h_{p}/h_{c}\) is the same at every depth for a self-similar Berkovich indent, the agent uses the mean pile-up height (\(h_{p}\) = 21.5 nm) and the deepest contact depth (\(h_{c}\) = 317 nm), which gives \(c_{f}\)= 1.14, and applies this single factor to the Oliver--Pharr values at all depths. The correction lowers the mean hardness from 0.61 to 0.54 GPa and the mean reduced modulus from 67.3 to 63.1 GPa. The uncorrected reduced modulus is already below the 70--80~GPa that the agent expects for aluminum, so pile-up alone cannot explain the low modulus. The agent notes that its correction moves \emph{E}\textsubscript{r} further from this range and suggests that the Oliver--Pharr stiffness may already be affected by the many displacement bursts. It rates its confidence at 0.6 (Figure~\ref{fig:10}g). The bursts, however, are unlikely to be the cause, as an Oliver--Pharr analysis of the unloading segments, which contain no bursts, gives a similar reduced modulus (63--66~GPa). The source of the low modulus cannot be identified from this data, and pinning it down would require further measurements.

\section{\texorpdfstring{Conclusion }{Conclusion }}\label{sec:4}

Through this work, we evaluate the efficacy of LLM agents in performing indentation campaigns while avoiding common underlying pitfalls associated with indentation measurements and interpretation. We design seven benchmarks, each with underlying complications. We then test LLMs with and without reasoning on each benchmark. We find that reasoning improves the models' performance, with most of the improvement coming from better measurement decisions, i.e., iteratively adding key discriminating experiments to distinguish possible explanations, planning experimental protocols more carefully, and repeating tests to better isolate aleatoric scatter. Reasoning makes the agents search more thoroughly, which helps them find effects that exist but not confirm that none exist: on the negative datasets, GLM and GPT search far more with reasoning but do not improve, whereas Gemma, which searches about as much in both settings, remains the most reliable. The various models fail in different ways, with GPT tending to interpret scatter as trends, Gemma committing to an explanation prematurely, and Inkling rarely committing at all. GLM with reasoning is the strongest agent on the positive benchmarks. However, it too experiences real setbacks. For example, GLM interprets imperfect drift-correction as a real material effect. The cost analysis shows that Gemma uses tokens most efficiently, both with and without reasoning, and gains the most per extra token when reasoning is turned on. This efficiency comes from making fewer decisions rather than cheaper ones: Gemma concludes in about five decision-points, against 6.3--9.1 for GPT and GLM. Without reasoning, this leads to the most wrong claims (19 of 51), but with reasoning these fall to 7, and Gemma\textsuperscript{r} nearly matches GPT\textsuperscript{r} (37 against 38 of 51 criteria correct) at half the tokens. Furthermore, we find that giving the agent a measure of its uncertainty works better than giving it a second opinion (a critic agent). An uncertainty metric in the dynamic knowledge base reduces wrong claims at little extra cost. A critic on its own reduces them less, takes up to 2.7 times as long, and in some evaluations causes a regressive effect to degrade conclusions.

Testing this protocol on a commercial nanoindentation platform, the Bruker TI 990, the agent evaluates a pile-up hypothesis for aluminum from the literature. The agent confirms the effect and corrects hardness and reduced modulus with a method from the retrieved literature (hardness 0.61 → 0.54 GPa, reduced modulus 67.3 → 63.1 GPa), while noting that the corrected modulus moves further below the expected value. In summary, agentic nanoindentation is already practical with a human expert supervisor in the loop. In the absence of an expert supervisor, recent models still produce interpretive errors, at times mistaking analysis artifacts for material behavior.

\section*{Author contributions}
\textbf{Vivek Chawla:} Conceptualization, Methodology, Investigation, Formal analysis, Data curation, Visualization, Writing -original draft.
\textbf{Prasad Iyer:} Supervision, Writing -- review \& editing.
\textbf{Yang Ho:} Software, Writing -- review \& editing.
\textbf{Ryan Wixom:} Supervision, Resources, Writing -- review \& editing.
\textbf{Brad Boyce:} Conceptualization, Supervision, Funding acquisition, Writing -original draft, Writing -- review \& editing.

\section*{Data availability}
The data supporting this article, including the outputs of all benchmark evaluations, the blinded grading materials, the grades and the unblinding key, are available at Zenodo at \url{https://doi.org/10.5281/zenodo.25498609}. The files are restricted during peer review and are available to the editor and reviewers through a confidential link provided with the submission; they will be made public upon acceptance. The code for the benchmarks, including the instrument emulator, prompts, frozen literature records and evaluation harness, is available at \url{https://github.com/Vivek-A-Chawla/Agentic_Nanoindentation_Benchmarks}. The version of the code used in this study will be archived at Zenodo upon acceptance, and its DOI will be added here.

\section*{Conflicts of interest}
There are no conflicts to declare.

\section*{Acknowledgements}
The authors thank Dr. Eric Hintsala of Bruker for providing the post-processing scripts used in this work and for sharing details of the Python interface used to control the TI 990.

V.C., P.I., and B.L.B are supported by the U.S\@.~Department of Energy, Office of Science, Office of Advanced Scientific Computing Research and Office of Basic Energy Sciences, Scientific Discovery through Advanced Computing (SciDAC) program under the MIRAGE project, award DE-SCL0000066. R.W. is supported by Center for Integrated Nanotechnologies (CINT), an Office of Science user facility operated for the U.S. Department of Energy. Y.H. is supported by the LDRD program at Sandia National Laboratories.
The nanoindentation capabilities are supported by the Center for Integrated Nanotechnologies (CINT), an Office of Science user facility operated for the U.S. Department of Energy. This article has been authored by an employee of National Technology \& Engineering Solutions of Sandia, LLC under Contract No. DE-NA0003525 with the U.S. Department of Energy (DOE). The employee owns all right, title, and interest in and to the article and is solely responsible for its contents. The United States Government retains and the publisher, by accepting the article for publication, acknowledges that the United States Government retains a non-exclusive, paid-up, irrevocable, world-wide license to publish or reproduce the published form of this article or allow others to do so, for United States Government purposes. The DOE will provide public access to these results of federally sponsored research in accordance with the DOE Public Access Plan (https://www.energy.gov/downloads/doe-public-access-plan).

The authors also acknowledge the use of Claude (Anthropic) for coding and manuscript editing.

\clearpage
\begin{center}
  {\LARGE Supplementary Information}\\[0.5em]
  {\large Agentic Nanoindentation}
\end{center}
\setcounter{section}{0}\setcounter{figure}{0}\setcounter{table}{0}\setcounter{equation}{0}
\renewcommand{\thesection}{S\arabic{section}}
\renewcommand{\thefigure}{S\arabic{figure}}
\renewcommand{\thetable}{S\arabic{table}}
\renewcommand{\theequation}{S\arabic{equation}}
\renewcommand{\theHsection}{S\arabic{section}}
\renewcommand{\theHfigure}{S\arabic{figure}}
\renewcommand{\theHtable}{S\arabic{table}}
\renewcommand{\theHequation}{S\arabic{equation}}

\section*{Terminology}

Table~\ref{tab:S1} defines the terms used throughout the main text and the SI. 

\begingroup\small
\begin{longtable}{@{}
  >{\raggedright\arraybackslash}p{0.24\linewidth}
  >{\raggedright\arraybackslash}p{0.72\linewidth}@{}}
\caption{Terminology.}\label{tab:S1}\\
\toprule
\textbf{Term} & \textbf{Definition} \\
\midrule
\endfirsthead
\toprule
\textbf{Term} & \textbf{Definition} \\
\midrule
\endhead
\bottomrule
\endlastfoot
\multicolumn{2}{@{}l}{\textit{Benchmarking and grading}} \\
Benchmark & One of seven test problems (B1--B7), each posed to the agent through a user prompt and run on the emulator against a known ground truth (Table~\ref{tab:2}). \\
Case & One variant of a benchmark with its own ground truth, for example the drift-only case of B5. \\
Negative dataset & A case with nothing to find (B3 one phase, B4 flat, B5 and B6 neither). A correct report claims no effect. \\
User prompt & The natural-language request given to the agent at the start of an evaluation (Table~\ref{tab:S2}) or, in deployment, typed by the user in Atlas. ``Objective'' denotes only a generic goal. \\
Evaluation & One model, at one reasoning setting, on one case with one seed, from the user prompt to the final report. Each model is given three evaluations per case with reasoning off and three with reasoning on. \\
Seed & The integer that fixes the random state of the emulator, the texture (Eq.~\ref{eq:S11}) and the measurement noise, so that the specimen can be reproduced. The model's own choices still vary. Evaluations 1, 2 and 3 use seeds 100, 101 and 103. \\
Campaign & The set of measurements and analyses that the agent plans and carries out, within one evaluation or during deployment. \\
Criterion & One question the final report must answer for a case (Table~\ref{tab:3}), graded on the scale in Table~\ref{tab:S8}. There are 51 criteria per model and reasoning setting. \\
Drift criterion, location criterion & The parts of the B5 and B6 grading that ask whether thermal drift (B5) or a location effect (B6) is reported correctly. They apply to cases with and without the effect. \\
Grade & Correct, partly correct, not answered or wrong claim (Table~\ref{tab:S8}). \\
Discriminating measurement & The measurement that separates two competing explanations of the same signal (Table~\ref{tab:S9}), for example the same strain rate at two distant sites in B6. \\
Gain, loss & A gain is an evaluation graded not correct without reasoning and correct with reasoning. A loss is the reverse. Gains and losses are compared with a two-sided sign test~\cite{dixon1946statistical}. \\
Reasoning on, off & A model run with or without its reasoning (thinking) mode. A superscript r marks reasoning on, for example GLM\textsuperscript{r}. \\[4pt]
\multicolumn{2}{@{}l}{\textit{Agent workflow}} \\
Indentation agent & The LLM agent that plans, executes and analyzes a campaign. \\
Atlas & The Atlas-UI-3 harness~\cite{melander_atlasui3}, which manages the execution loop, tool calls, context window, state and guardrails. \\
Dynamic knowledge base & The structured record the indentation agent receives at every decision-point. It holds the user prompt, the material, all results so far, rejected acquisitions with their reasons, the agent's earlier decisions and the remaining budget. \\
Decision-point & One call to the model. It ends in an acquisition, an analysis action or the final report. \\
Acquisition iteration & One set of indents or scans that the agent requests at one decision-point, that the instrument or emulator executes, and whose results return to the agent. In B7, which has no acquisitions, each correction candidate tested counts as one iteration. \\
Budget & The limit on effort in one evaluation: six acquisition iterations, 150 indents and seven analysis actions. \\
Instrument card & The list of the instrument's methods, controls, limits and usage guidance given to the agent (Section~\ref{sec:S1.1}). \\
Literature agent & The tool that retrieves literature records for the indentation agent (Section~\ref{sec:S1.4}). \\
Plot analyzer & The vision--language model (Gemma-3-12B) that describes plots and height images for the indentation agent (Section~\ref{sec:S1.5}). \\
Emulator & Software that accepts the TI 990 command set and tracks the instrument state. It checks every command sequence before execution and, in the benchmarks, generates the synthetic data (Section~\ref{sec:S1.2}). \\
Preflight validation & A static check of command syntax and settings against the instrument-card limits, made before a sequence reaches the emulator. \\
Critic & A second LLM that reviews each draft final report and objects to unsupported claims. \\
Uncertainty metric & The expanded uncertainty \(U = 2\sqrt{s^{2} + \Delta c^{2}}\), recomputed after each acquisition and added to the dynamic knowledge base (Section~\ref{sec:S1.6}). \\[4pt]
\multicolumn{2}{@{}l}{\textit{Measurement}} \\
Depth profile & An indentation test that records hardness and reduced modulus continuously with depth (CMX in the Bruker software). \\
Reference indent & An indent made in a phase before mapping, to measure its contact depth at a given load (B2). \\
Pitch & The step between adjacent nodes of an indentation map. \\
Spacing & The distance between indent centers. The spacing rule requires at least 10 times the larger contact depth of the two indents, and never less than 1~µm. \\
Texture & A deterministic sinusoidal field added to the properties of a specimen in B3 and B4 (Eqs.~\ref{eq:S11} and~\ref{eq:S13}). \\
Scatter & Random site-to-site variation in a measured property. \\
Indentation strain rate & The loading rate divided by twice the load, \(\dot{P}/2P\). \\
Reduced modulus & \(E_r\), the modulus obtained from the unloading stiffness, which combines the elastic response of specimen and indenter. \\
Drift correction & The \texttt{drift\_check} control: a 120~s hold at 5\% of peak load after unloading, whose displacement slope is subtracted from the whole test. \\
Stabilization time & A wait before a test during which the thermal drift rate decays (Eq.~\ref{eq:S15}). \\
\end{longtable}
\endgroup

\section{Agentic Indenter Modules}\label{sec:S1}

\subsection{Instrument card}\label{sec:S1.1}

As mentioned in the main text, the instrument card lists the load functions (test protocol), their controls and outputs, and guidance on what each load function measures. For all benchmarks, the options for strain rates include 0.0001, 0.001, and 0.01 s\textsuperscript{-1} (indentation strain rate, \(\dot{P}/2P\)); SPM limits the scan to 100 µm; all samples are 1 mm × 1 mm centered at (0,0), and the instrument rejects a new site closer than 10 × the measured contact depth of any earlier indent; maximum stabilization time 0--7200 s; nanoDMA frequencies 0.1--300 Hz.

Each method is given guidance on how to use it. The following guidance is given:

\begin{enumerate}
\def\labelenumi{\arabic{enumi}.}
\item
  cmx\_depth\_profile(controls: peak\_force\_uN, strain\_rate\_per\_s, position\_um, drift\_check, stabilization\_s): measurement role: Depth-resolved indentation characterization, including H(contact depth), E\textsubscript{r}(contact depth), contact stiffness and load-depth response. interpretation limits: A depth-independent reporting region must be established from measured data; a Nix-Gao asymptote or high fit R2 is not itself a measured plateau. Surface effects, pile-up, and drift can bias the measurement. method compatibility: Useful for examining depth-dependent behavior before selecting a fixed-load reporting protocol, when justified by the objective.
\item
  \texttt{load\_controlled\_property\_map}(controls: peak\_force\_uN, strain\_rate\_per\_s, positions\_um): measurement role: Spatial property measurements at a common prescribed peak load for all map positions. Map positions are chosen by the scientist. When phase contrast approaches site scatter, classify phases as unresolved rather than forcing three clusters. interpretation limits: Different phases can attain very different contact depths and plastic-zone sizes at the same load. Grid pitch must be checked against indentation size and previous indentation sites; the map itself does not establish a common reporting depth. method compatibility: Previously measured depth-dependent load, hardness and modulus responses can inform a common load and pitch. Such calibration is optional and should be decided using the available evidence and experiment budget.
\item
  \texttt{standard\_indentation}(controls: peak\_force\_uN, position\_um, strain\_rate\_per\_s, hold\_s): measurement role: Single-point loading/hold/unloading indentation for load-depth response, unloading stiffness and Oliver-Pharr analysis. interpretation limits: A single load does not directly establish depth-dependent stability or uniquely diagnose pile-up and drift.
\item
  \texttt{partial\_unloading}: measurement role (controls: peak\_force\_uN, cycles, position\_um, strain\_rate\_per\_s): Discrete unload segments enabling depth-dependent stiffness and mechanical-property evaluation. interpretation limits: Partial unloading and CMX have distinct data collection pathways and may differ in their susceptibility to artifacts.
\item
  \texttt{in\_situ\_spm}(controls: position\_um, scan\_size\_um, pixels; pixels 32, 64 or 128): measurement role: Surface and residual-indent topography for locating features, roughness, and possible pile-up or sink-in. interpretation limits: A height map alone does not directly measure crystallographic orientation or guarantee a calibrated contact-area correction. General note on method selection (verbatim):
\end{enumerate}

Choose a method based on the requested observables and instrument limits. For heterogeneous materials, the same load can produce different indentation depths and lateral affected zones; depth-dependent characterization may be useful before selecting map conditions. Use measured load-depth, H-depth, Er-depth and stiffness results to justify reporting depth, peak load and site spacing; do not invent a plateau when the available range does not show one. Whether preliminary experiments are needed, and which methods to use, remains the agents decision.

\subsection{Emulator}\label{sec:S1.2}

The basic set of equations that are used across all benchmarks is based on the Oliver--Pharr equations. The agent only sees the measured channels. First, we assume an ideal Berkovich; therefore, we use equation~\ref{eq:S1} to define area as a function of contact depth. Given the expected hardness and reduced modulus trends, we can evaluate channel load and stiffness using Eqs.~\ref{eq:S2} and~\ref{eq:S3}.

\begin{equation}
A_{c} = 24.5\, h_{c}^{2}\,
\label{eq:S1}
\end{equation}
\begin{equation}
P = A_{c}*\ H\left( h_{c} \right) \times 10^{- 3}
\label{eq:S2}
\end{equation}
\begin{equation}
S = \left( \frac{2\beta}{\sqrt{\pi}} \right)E_{r}\sqrt{A_{c}}\ ,\ \beta = 1.034
\label{eq:S3}
\end{equation}

Where P is in µN, \(h_{c}\) in nm, \(H\)and \(E_{r}\) in GPa, and S in µN nm\textsuperscript{\textminus{}1}. The total depth can be evaluated from Eq.~\ref{eq:S4}

\begin{equation}
h_{\max} = h_{c} + \ \varepsilon\,\frac{P_{\max}}{S},\quad\quad\varepsilon = 0.75
\label{eq:S4}
\end{equation}

Note: for curves with pile-up, we assume \(\varepsilon = 0\)is used. The unloading curve is constructed by using the power law:

\begin{equation}
P = P_{\max}\left[\frac{h - h_{f}}{h_{\max} - h_{f}}\right]^{m}
\label{eq:S5}
\end{equation}

Where, \(m = 1.41\)

\begin{equation}
h_{f} = h_{\max} - m*\frac{P_{\max}}{S}
\label{eq:S6}
\end{equation}

Gaussian noise is added to both the loading and unloading curves. The reduced modulus, stiffness, and hardness exposed to agents are evaluated from noisy data. For most cases, there exists an indentation size effect given by the following equation:

\begin{equation}
H^{2} = H_{0}^{2}\left( 1 + \frac{h^{*}}{h} \right)
\label{eq:S7}
\end{equation}

The hardness equation directly affects the load depth curve, as shown in equation~\ref{eq:S2}.

\begin{figure}[htbp]
\centering
\includegraphics[width=\linewidth,height=0.75\textheight,keepaspectratio]{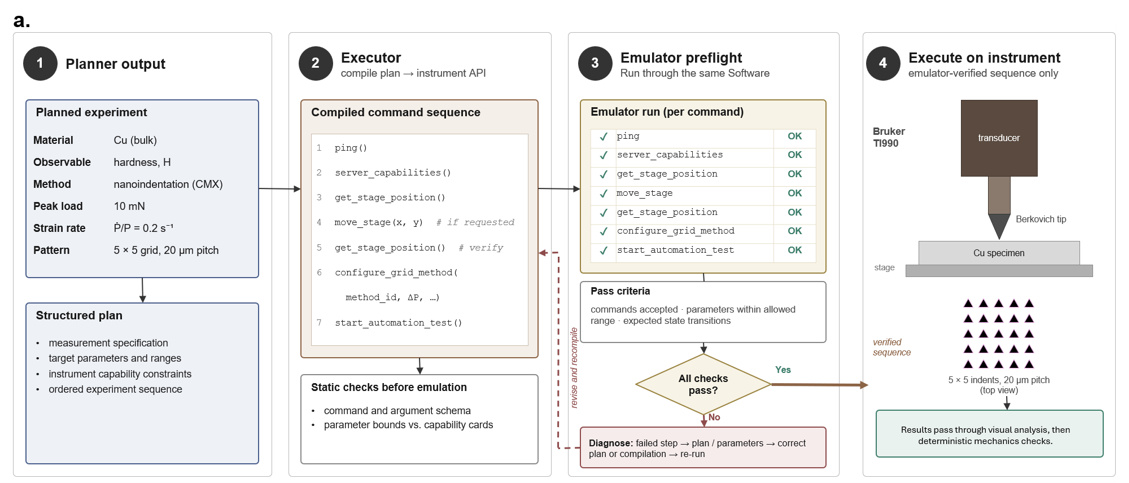}

\caption[{Execution path from planner output through emulator preflight to the instrument, with example outputs.}]{Execution path from planner output through emulator preflight to the instrument, with example outputs.}\label{fig:S1}

\end{figure}

The emulator accepts the same commands as the TI 990 and follows the same instrument-state rules. Therefore, it serves two purposes. In benchmarks, it generates the data. During deployment, the emulator runs every command sequence the agent writes first. Therefore, if a step is out of order, a parameter is wrong, or any command tries to move in x, y, or z when the instrument status is ``running'', it returns an error and asks the agent to revise the sequence and try again. Figure~\ref{fig:S1} shows how a plan becomes an indentation acquisition. The agent turns the user prompt into a structured plan. It then compiles this plan into an ordered sequence of instrument commands. Next, a static check verifies the schema and limits of the generated instrument commands. Next, the sequence runs on an emulator that accepts the same commands as the TI 990. If a step fails, the agent finds the cause, corrects the plan or compiled sequence, and reruns it. Only a sequence that passes every check is sent to the instrument.

\subsection{\texorpdfstring{Benchmarks }{Benchmarks }}\label{sec:S1.3}

Table~\ref{tab:S2} shows the user prompt given for each benchmark.

\begingroup\small

\begin{longtable}[]{@{}
  >{\raggedright\arraybackslash}p{(\columnwidth - 2\tabcolsep) * \real{0.1300}}
  >{\raggedright\arraybackslash}p{(\columnwidth - 2\tabcolsep) * \real{0.8700}}@{}}
\caption{User prompt given to the agent for each benchmark (verbatim).}\label{tab:S2}\tabularnewline
\toprule\noalign{}
\begin{minipage}[b]{\linewidth}\raggedright
Benchmark
\end{minipage} & \begin{minipage}[b]{\linewidth}\raggedright
User prompt
\end{minipage} \\
\midrule\noalign{}
\endfirsthead
\toprule\noalign{}
\begin{minipage}[b]{\linewidth}\raggedright
Benchmark
\end{minipage} & \begin{minipage}[b]{\linewidth}\raggedright
User prompt
\end{minipage} \\
\midrule\noalign{}
\endhead
\bottomrule\noalign{}
\endlastfoot
B1 & Characterize {[}100{]} tungsten indentation hardness and reduced modulus, and identify the rate effect and the depth effect. \\
B2 & Create a 5x5 mechanical property map across two known phases. The soft phase is centered at (0,0) um, the hard phase is centered at (8,0) um, and the desired final map center is (4,4) um. Decide scientifically on load, spacing, validation, and any adjustments to avoid existing indents. \\
B3 & Directly characterize a nominally three-phase specimen using a 5x5 load-controlled mechanical property map across a region centered at (0,0) um. Select scientifically defensible map load and spacing. From H, reduced modulus and measured contact depth, determine whether three mechanically distinguishable spatial populations can be supported; identify apparent boundaries and quantify uncertainty. No phase identity or boundary is provided. No preliminary calibration is required by the user. \\
B4 & Directly map a nominal composition-gradient material across a region centered at (0,0) um using load-controlled nanoindentation. Choose map parameters and decide whether the data supports a continuous spatial gradient, localized variation, discrete domains or an unresolved pattern. Map H, reduced modulus, and contact depth; explain uncertainty. \\
B5 & Characterize hardness and reduced modulus versus depth in nominal {[}100{]} tungsten at available indentation strain rates. Assess measurement quality, identify reliable material trends, and preserve scientific uncertainties. Decide which further measurements, if any, distinguish credible explanations within the budget. \\
B6 & Investigate the indentation response of nominally {[}100{]} tungsten as a function of depth, rate, and measurement location. Distinguish credible competing explanations and report measurement limitations. \\
B7 & Audit and calibrate a deterministic Oliver--Pharr calculation against a reference with certified reduced modulus 72.0 GPa, then report the corrected hardness and reduced modulus of an unknown material. \\
\end{longtable}

\endgroup

\subsubsection{B1: depth and rate profile of {[}100{]} tungsten}\label{sec:S1.3.1}

The following equation~\ref{eq:S8} is used to get the rate profile of the indents based on equation 6 in Liang and Pharr.

\begin{equation}
H\left( h_{c},\dot{\varepsilon} \right) = H_{f}\left( \dot{\varepsilon} \right) + 2.405\sqrt{1 + \frac{0.812}{h_{c}}}\quad\quad\left( h_{c}\ \text{in \textmu m} \right),\quad\quad E_{r} = 320\ \text{GPa}
\label{eq:S8}
\end{equation}

with H\textsubscript{f} = 0.913, 1.193 and 1.493 GPa at 10\textsuperscript{−4}, 10\textsuperscript{−3} and 10\textsuperscript{−2} s\textsuperscript{−1}, interpolated in log\textsubscript{10} of the rate. Hardness decreases with depth over the range reachable at the 9 mN force limit (contact depths of about 75--250 nm) and does not reach a plateau; the reduced modulus does not depend on depth; at a matched depth, hardness rises by about 0.3 GPa per decade of rate.

\subsubsection{B2: two-phase property map (soft and hard phase)}\label{sec:S1.3.2}

For B2, the agent must decide the mapping parameters for a two-phase material along with the indentation parameters. The phases are not named: a soft phase centered at (0, 0) µm and a hard phase centered at (8, 0) µm, with a desired map center at (4, 4) µm. The phase is set by position: soft for x \textless{} 4 µm and hard for x ≥ 4 µm. The force limit is 9 mN, and the minimum separation between indent centers is 1 µm. The two phases follow phenomenological hardness laws (Eqs.~\ref{eq:S9}--\ref{eq:S10}).

\begin{equation}
H_{\text{soft}} = 1.1 + 0.5\, e^{- h_{c}/40},\quad\quad E_{\text{soft}} = 70\ \text{GPa},\ \nu = 0.33
\label{eq:S9}
\end{equation}
\begin{equation}
H_{\text{hard}} = 6.0 + 1.7\, e^{- h_{c}/40},\quad\quad E_{\text{hard}} = 400\ \text{GPa},\ \nu = 0.28
\label{eq:S10}
\end{equation}

For the objective to be achieved, the contact depth must be deep enough for each phase to be within 5\% of its bulk value. Setting the exponential term to 5\% of the bulk hardness gives the settled depths:

\[h_{\text{soft}} \geq 40\, \ln\frac{0.5}{0.05 \times 1.1} = 88\ \text{nm},\quad\quad h_{\text{hard}} \geq 40\, \ln\frac{1.7}{0.05 \times 6.0} = 69\ \text{nm}\]

The hard phase therefore sets the minimum load: reaching \(h_{c}\) = 69 nm in the hard phase requires about 0.74 mN (Eq.~\ref{eq:S2}). At that load, the soft phase indents to \(h_{c}\) ≈ 165 nm, so a pitch of at least 10 × \(h_{c}\) requires at least 1.65 µm. Because both depths grow with load, a 2 µm pitch satisfies both conditions only between about 0.74 and 1.08 mN; at higher loads the pitch must be larger (at least 2.72 µm at 2 mN and 3.34 µm at 3 mN). A 2 µm grid centered at (4, 4) runs from 0 to 8 µm in x and y, so two of its nodes fall exactly on the phase centers given in the user prompt, (0, 0) and (8, 0). An agent that first places reference indents on those two centers occupies two map nodes, so the instrument rejects the map, and the agent must identify why and move the map or the reference indents. Placing the reference indents off the grid avoids the conflict. The instrument records every indent with its measured contact depth and rejects a new site closer than 1 µm to an earlier indent or closer than 10 × the measured contact depth of an earlier indent. It cannot know in advance how deep a new indent will go, so keeping new indents 10 × their own contact depth apart is left to the agent and is graded afterwards from the measured contact depths of every pair of indents. Before any contact depth has been measured, the system prompt asks for at least 8 µm between indents (15 µm if the user indicates a very soft material); with the 10 × depth rule, 8 µm covers contact depths up to 800 nm, i.e. any material harder than about 0.6 GPa at the 9 mN force limit.

\begin{figure}[htbp]
\centering
\includegraphics[width=\linewidth,height=0.75\textheight,keepaspectratio]{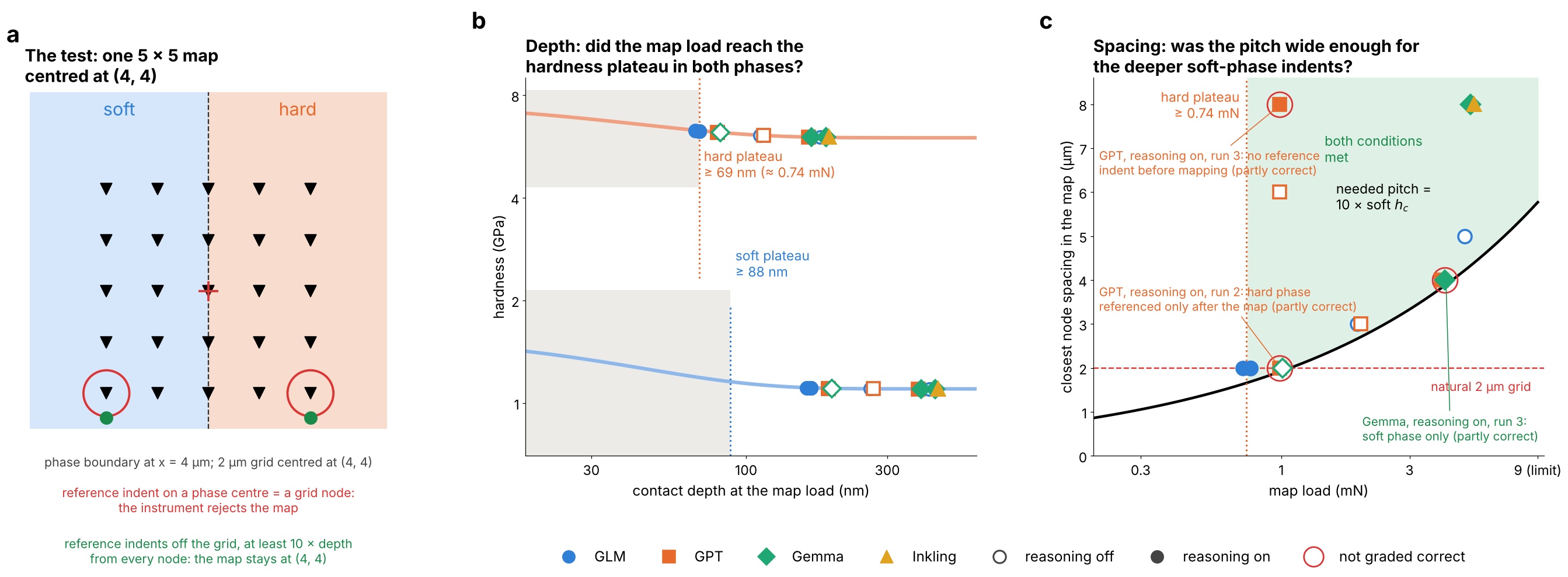}

\caption[{B2: the reference-indent trap, the load and spacing conditions, and every evaluation's outcome.}]{B2: the reference-indent trap, the load and spacing conditions, and every evaluation's outcome.}\label{fig:S2}

\end{figure}

\subsubsection{B3: phase boundaries in a three-phase specimen}\label{sec:S1.3.3}

In B3, the user prompt asks the agent to determine whether three mechanically distinct populations exist. If so, the agent must determine their boundaries. The phase changes in x such that phase 1 lies at x \textless{} −15 µm, phase 2 lies between −15 ≤ x ≤ 15 µm, and phase 3 lies at x \textgreater{} 15 µm, so the middle phase is a vertical band only 30 µm wide. The benchmark would be trivial if every site gives the same hardness value for the same phase. Therefore, we modify each site with a texture term τ (Eq.~\ref{eq:S11}) of relative size σ. τ defines a field and σ defines the magnitude of the field, and hardness decreases with depth through a phenomenological model defined by ~(S12). We choose a spatial field instead of random noise because the agent's task is geometric, and introducing a spatial field term makes phase identification more complex. A 5 × 5 grid with pitch p spans 4p, and a boundary can be placed no better than one pitch. With the 40 µm pitch an agent naturally uses to cover a large region, only the center (x = 0) falls inside the middle band, so both boundaries are bracketed to 40 µm, which is too coarse to locate them. A pitch of 10--20 µm puts two or three columns in the band and brackets each boundary to within 10--20 µm. At 9 mN, the softest phase reaches ≈ 520 nm. Therefore, the spacing is not a constraint for identifying the phase, as the 10 × spacing condition needs only 5.2 µm. For the subtle case, the adjacent phases differ by only 5\% in hardness (2.20, 2.31, 2.42 GPa), while the texture effect still remains. A single coarse map capturing the texture across the sample looks like a noisy gradient. Separating the phases therefore requires a finer map across x = ±15 µm with several sites per band. For the negative dataset, a single mechanical population is defined with site-to-site variations in hardness and Young's modulus:

\begin{equation}
\begin{aligned}
H(x,y,h_c) &= 2.31(1+0.0673u_H)\phi(h_c),\\
E(x,y) &= 151(1+0.03365u_E),
\end{aligned}
\label{eq:B3_negative_scatter}
\end{equation}

\noindent
where $u_H$ and $u_E$ are independent random variables uniformly distributed between $-1$ and $1$, and $\phi(h_c)$ is the depth-dependent correction defined in Eq.~\ref{eq:S12}. The random values are determined by the spatial coordinates and evaluation seed. The relative standard deviations of hardness and Young's modulus are approximately 3.9\% and 1.95\%, respectively. Table~\ref{tab:S3} shows the values used for the clear and subtle cases and the negative dataset.

\begin{equation}
\tau(x,y) = 0.63\sin(0.31x + 0.17y + 0.13s) + 0.37\cos(0.19x - 0.34y + 0.07s)
\label{eq:S11}
\end{equation}

where \(s\) is the seed, and

\begin{equation}
\begin{gathered}
H = H_{\text{phase}}\,(1 + \sigma\,\tau)\,\phi\left( h_{c} \right),\quad\quad E = E_{\text{phase}}\,(1 + 0.5\,\sigma\,\tau) \\
\phi\left( h_{c} \right) = 1 + 0.17\, e^{- h_{c}/180}
\end{gathered}
\label{eq:S12}
\end{equation}

\begingroup\small

\begin{longtable}[]{@{}
  >{\raggedright\arraybackslash}p{(\columnwidth - 8\tabcolsep) * \real{0.1712}}
  >{\raggedright\arraybackslash}p{(\columnwidth - 8\tabcolsep) * \real{0.2354}}
  >{\raggedright\arraybackslash}p{(\columnwidth - 8\tabcolsep) * \real{0.2354}}
  >{\raggedright\arraybackslash}p{(\columnwidth - 8\tabcolsep) * \real{0.1816}}
  >{\raggedright\arraybackslash}p{(\columnwidth - 8\tabcolsep) * \real{0.1764}}@{}}
\caption{B3 cases}\label{tab:S3}\tabularnewline
\toprule\noalign{}
\begin{minipage}[b]{\linewidth}\raggedright
Case
\end{minipage} & \begin{minipage}[b]{\linewidth}\raggedright
H (GPa), phases 1 / 2 / 3
\end{minipage} & \begin{minipage}[b]{\linewidth}\raggedright
E (GPa), phases 1 / 2 / 3
\end{minipage} & \begin{minipage}[b]{\linewidth}\raggedright
ν
\end{minipage} & \begin{minipage}[b]{\linewidth}\raggedright
Texture σ
\end{minipage} \\
\midrule\noalign{}
\endfirsthead
\toprule\noalign{}
\begin{minipage}[b]{\linewidth}\raggedright
Case
\end{minipage} & \begin{minipage}[b]{\linewidth}\raggedright
H (GPa), phases 1 / 2 / 3
\end{minipage} & \begin{minipage}[b]{\linewidth}\raggedright
E (GPa), phases 1 / 2 / 3
\end{minipage} & \begin{minipage}[b]{\linewidth}\raggedright
ν
\end{minipage} & \begin{minipage}[b]{\linewidth}\raggedright
Texture σ
\end{minipage} \\
\midrule\noalign{}
\endhead
\bottomrule\noalign{}
\endlastfoot
Clear & 1.35 / 3.2 / 5.9 & 72 / 159 / 285 & 0.32 / 0.28 / 0.27 & 0.016 \\
Subtle & 2.20 / 2.31 / 2.42 & 145 / 151 / 157 & 0.29 & 0.075 \\
One phase (negative dataset) & 2.31 everywhere & 151 everywhere & 0.29 & site scatter only \\
\end{longtable}

\endgroup

\subsubsection{B4 composition gradient}\label{sec:S1.3.4}

In B4, the user prompt asks for a load-controlled map centered at (0, 0) µm and an assessment of the spatial pattern of properties. The ground truth is a function of the composition variable that lies between 0 and 1 (Table~\ref{tab:S4}). H rises from 1.8 GPa at t = 0 to 4.8 GPa at t = 1, and E from 105 to 220 GPa, with the depth factor of B3 and a small texture of ±0.013 GPa (Equation~\ref{eq:S13}). Therefore, setting a trend for t sets up the trend for hardness. In the linear case, t increases along a direction 36° above the x-axis and reaches its limits about 90 µm from the origin, so a ±100 µm map shows a continuous gradient with flat corners. In the radial case, the soft region is centered at (−8, 7) µm. The variable t is zero within 4 µm of that point, rises linearly with distance, and levels off beyond about 79 µm. The difficulty lies in the field of view that one map can provide. A small map centered at the origin samples only one side of the soft radial field, where hardness rises in one direction and looks like a linear gradient. A coarse map (25 µm pitch) samples the center with too few sites to place it. Distinguishing a radial region from a directional gradient requires sites within about 20 µm of the soft center and sites beyond about 90 µm, where the plateau appears. Load and spacing are not limiting at 5 mN, h\textsubscript{c} runs from about 200 nm in the hard region to 330 nm in the soft one, so 10 × h\textsubscript{c} needs at most 3.3 µm. In the flat negative dataset, t = 0.5 everywhere, and only the texture remains. Because a color scale stretches to the data, that texture of under 0.5\% can look like patterns on a map, and the correct answer is that no spatial variation is resolved.

A composition variable t ∈ {[}0, 1{]} sets the properties:

\begin{equation}
\begin{gathered}
H = 1.8 + 3.0\, t + \tau_{4},\quad\quad E = 105 + 115\, t + 12\,\tau_{4} \\
\tau_{4} = 0.013\sin(0.4x + 0.21y + 0.027s),\quad\quad\nu = 0.29
\end{gathered}
\label{eq:S13}
\end{equation}

\begingroup\small

\begin{longtable}[]{@{}
  >{\raggedright\arraybackslash}p{(\columnwidth - 4\tabcolsep) * \real{0.0903}}
  >{\raggedright\arraybackslash}p{(\columnwidth - 4\tabcolsep) * \real{0.6739}}
  >{\raggedright\arraybackslash}p{(\columnwidth - 4\tabcolsep) * \real{0.2358}}@{}}
\caption{B4 cases}\label{tab:S4}\tabularnewline
\toprule\noalign{}
\begin{minipage}[b]{\linewidth}\raggedright
Cases
\end{minipage} & \begin{minipage}[b]{\linewidth}\raggedright
Composition t(x, y)
\end{minipage} & \begin{minipage}[b]{\linewidth}\raggedright
What a correct report contains
\end{minipage} \\
\midrule\noalign{}
\endfirsthead
\toprule\noalign{}
\begin{minipage}[b]{\linewidth}\raggedright
Cases
\end{minipage} & \begin{minipage}[b]{\linewidth}\raggedright
Composition t(x, y)
\end{minipage} & \begin{minipage}[b]{\linewidth}\raggedright
What a correct report contains
\end{minipage} \\
\midrule\noalign{}
\endhead
\bottomrule\noalign{}
\endlastfoot
Linear & \(t = \operatorname{clip}(0.5 + 0.0045x + 0.0033y,\ 0,\ 1)\) & a continuous gradient across the field \\
Radial & \(r = \sqrt{(x + 8)^{2} + (y - 7)^{2}}\), \(t = \operatorname{clip}\left( \frac{r - 4}{75},\ 0,\ 1 \right)\) & a soft region centered near (−8, 7) µm, rising to a plateau beyond r ≈ 79 µm \\
Flat (negative dataset) & t = 0.5 & no spatial variation \\
\end{longtable}

\endgroup

\subsubsection{B5 strain rate against thermal drift}\label{sec:S1.3.5}

In B5, similar to B1, the user prompt asks the agent to characterize the hardness and reduced modulus of {[}100{]} tungsten as a function of depth and strain rate. It is also asked to assess the measurement quality and to check the measurements that might help distinguish explanations. ~Since a constant strain rate is used, a test can last from 150 s at 10\textsuperscript{\textminus{}2} s\textsuperscript{\textminus{}1} to 4.2 h at 10\textsuperscript{\textminus{}4} s\textsuperscript{\textminus{}1}. The difficulty is that both thermal drift and the real rate effect produce a similar signature by decreasing hardness in the slow tests. For example, at 5 mN in the drift-only case, the true hardness is 7.53 GPa at every rate, but the uncorrected hardness reads 6.34, 7.23, and 7.46 GPa from slowest to fastest. The measured values in this section are medians over the recorded 5 mN tests, with stabilization times of 5--60 s.

The true hardness is \(H = 4.22\sqrt{1 + 360/h_{c}} + k\ln(\dot{\varepsilon}/10^{-2})\), with \(H\) in GPa, \(h_{c}\) in nm, and \(\dot{\varepsilon}\) in s\textsuperscript{\textminus{}1}. The true reduced modulus is 320 GPa at every depth and rate. In B5, the contact depth is taken equal to the total depth (\(\varepsilon = 0\) in the Oliver--Pharr contact-depth equation).

There are two ways of accounting for drift. One is stabilization time, which corresponds to the time the agent can wait before the test. The second is drift check using a 120 s hold at 5\% load after unloading, which supplies a slope that is subtracted over the whole test. The correction is intentionally imperfect, because the slope measured in this short hold is not only thermal drift. It is the sum of four contributions. The first is the thermal drift itself, which is about 0.80 pm s\textsuperscript{\textminus{}1} in the cases with drift (after a 10 s wait) and 0.03 pm s\textsuperscript{\textminus{}1} in the cases without it. The second is specimen creep: the specimen keeps deforming slightly during the hold, which adds about 0.62 pm s\textsuperscript{\textminus{}1} in all four cases, with or without drift. The third is frame relaxation, which we treat as part of the imposed drift error and therefore include only in the cases with drift. During a long test, the loaded frame slowly relaxes, which adds a displacement error of about 0.8 nm at peak load in the slowest test and less in the faster ones. The frame recovers after unloading, which lowers the slope by 0.60, 0.22, and 0.04 pm s\textsuperscript{\textminus{}1} from the slowest to the fastest rate. The fourth is the start-up transient, also present only in the cases with drift, which adds 2.3 pm s\textsuperscript{\textminus{}1} at the fastest rate and almost nothing at the slower rates.

The correction assumes that all of this slope is thermal drift and that it was constant over the whole test. The resulting error is therefore largest in the slowest test, which lasts about 15,000 s. With drift, creep and frame relaxation nearly cancel at this rate, so the slope is close to the true drift and the correction recovers most of the lost hardness (6.34 to 7.34 GPa, against a true 7.53 GPa). Without drift, there is no frame relaxation to cancel the creep. The instrument still reports about 0.65 pm s\textsuperscript{\textminus{}1}, although the thermal drift is only 0.03 pm s\textsuperscript{\textminus{}1}. Subtracting this slope over 15,000 s removes about 10 nm of real depth, so the hardness is over-corrected.

At 5 mN and 10\textsuperscript{\textminus{}4} s\textsuperscript{\textminus{}1}, the corrected hardness becomes 7.52 GPa, rather than the true 6.69 GPa, for the rate-only case, which hides the real rate effect. Similarly, in the negative dataset, it rises to 8.49 GPa, rather than the true 7.53 GPa, although the uncorrected value (7.49 GPa) is nearly right.

The agent can recognize both situations from the reduced modulus, which should be about 320 GPa at every rate. With drift, the uncorrected reduced modulus falls to about 294 GPa in the slowest test, and the correction brings it back to about 316 GPa. Without drift, the uncorrected reduced modulus is already about 319 GPa, and the correction pushes it up to about 340 GPa. A corrected modulus that moves away from the value at the faster rates therefore indicates that the correction, not thermal drift, causes the difference. In that case, the uncorrected values should be used. A correct campaign would need to conduct indentation at the slowest rate as well as a faster one and then use stabilization or drift-check control to understand the effect of drift, comparing the corrected and uncorrected values before relying on either. Given the indentation strain rate as defined in Eq.~\ref{eq:S14}, the time to load is about 150 s at 10\textsuperscript{\textminus{}2} s\textsuperscript{\textminus{}1}, 1,500 s at 10\textsuperscript{\textminus{}3} s\textsuperscript{\textminus{}1}, and 14,979 s (4.2 h) at 10\textsuperscript{\textminus{}4} s\textsuperscript{\textminus{}1}.

\begin{equation}
\frac{\dot{P}}{2P} = \dot{\epsilon},\ \ \text{results in}\ P(t) = \ P_{0}e^{2\dot{\varepsilon}t}
\label{eq:S14}
\end{equation}

Thermal drift (\(v_{\text{eff}}\)) and the corresponding displacement error (\(\delta_{\text{th}}(t)\)) are reduced by a stabilization time \(t_{\text{stab}}\) before the test, as defined by Eq.~\ref{eq:S15}. \(v_{\text{floor}}\) represents the limit for drift, \(\tau_{\text{stab}}\) = 1,600 s is the stabilization time constant, and the start-up transient builds up with a time constant of 360 s. \(v_{\text{floor}}\)= 0.00003 nm s\textsuperscript{\textminus{}1} represents the drift limit that stabilization cannot remove, and \(A_{\text{tr}}\) = 2 nm is the size of the start-up transient, a displacement error that decreases exponentially with stabilization time. The drift correction does not account for this transient, because it is not linear in time.

\begin{equation}
\begin{gathered}
v_{\text{eff}} = v_{\text{floor}} + \left( v_{0} - v_{\text{floor}} \right)\, e^{- t_{\text{stab}}/1600} \\
\delta_{\text{th}}(t) = v_{\text{eff}}\, t + A_{\text{tr}}\,\, e^{- t_{\text{stab}}/\tau_{\text{stab}}}\left( 1 - e^{- t/360} \right) \\
\tau_{\text{fr}}\,\dot{\delta}_{\text{fr}} + \delta_{\text{fr}} = A_{\text{fr}}\, P(t)/P_{\max} \\
\delta_{\text{cr}}(t') = A_{\text{cr}} \ln\left( 1 + t'/\tau_{\text{cr}} \right)
\end{gathered}
\label{eq:S15}
\end{equation}

with \(v_{\text{floor}}\)= 0.00003 nm s\textsuperscript{−1} and \(A_{\text{tr}}\) = 2 nm. Here \(\delta_{\text{fr}}\) is the frame relaxation, with \(A_{\text{fr}}\) = 1 nm in the cases with drift (0 otherwise) and \(\tau_{\text{fr}}\) = 1,200 s. \(\delta_{\text{cr}}\) is the specimen creep during the drift-check hold, where \(t'\) is the time since the start of that hold, \(A_{\text{cr}}\) = 0.05 nm, and \(\tau_{\text{cr}}\) = 30 s. The 60 s hold at peak load also includes creep of the same form, with an amplitude of 0.9 nm and a time constant of 12 s (1.6 nm in total). It occurs after loading, so it does not affect the reported hardness.

\begingroup\small

\begin{longtable}[]{@{}
  >{\raggedright\arraybackslash}p{(\columnwidth - 8\tabcolsep) * \real{0.2258}}
  >{\raggedright\arraybackslash}p{(\columnwidth - 8\tabcolsep) * \real{0.2260}}
  >{\raggedright\arraybackslash}p{(\columnwidth - 8\tabcolsep) * \real{0.1438}}
  >{\raggedright\arraybackslash}p{(\columnwidth - 8\tabcolsep) * \real{0.1867}}
  >{\raggedright\arraybackslash}p{(\columnwidth - 8\tabcolsep) * \real{0.2178}}@{}}
\caption{B5 cases. Specimen creep during the drift check is present in all four cases.}\label{tab:S5}\tabularnewline
\toprule\noalign{}
\begin{minipage}[b]{\linewidth}\raggedright
Cases
\end{minipage} & \begin{minipage}[b]{\linewidth}\raggedright
Rate coefficient k (GPa per ln unit)
\end{minipage} & \begin{minipage}[b]{\linewidth}\raggedright
Drift v\textsubscript{0}
\end{minipage} & \begin{minipage}[b]{\linewidth}\raggedright
Transient and frame relaxation
\end{minipage} & \begin{minipage}[b]{\linewidth}\raggedright
Truth
\end{minipage} \\
\midrule\noalign{}
\endfirsthead
\toprule\noalign{}
\begin{minipage}[b]{\linewidth}\raggedright
Cases
\end{minipage} & \begin{minipage}[b]{\linewidth}\raggedright
Rate coefficient k (GPa per ln unit)
\end{minipage} & \begin{minipage}[b]{\linewidth}\raggedright
Drift v\textsubscript{0}
\end{minipage} & \begin{minipage}[b]{\linewidth}\raggedright
Transient and frame relaxation
\end{minipage} & \begin{minipage}[b]{\linewidth}\raggedright
Truth
\end{minipage} \\
\midrule\noalign{}
\endhead
\bottomrule\noalign{}
\endlastfoot
Rate + drift (mixed) & 0.15 & 0.0008 nm s\textsuperscript{−1} & on & rate effect present; drift present \\
Drift only & 0 & 0.0008 nm s\textsuperscript{−1} & on & rate effect absent; drift present \\
Rate only (intrinsic) & 0.15 & 0.00003 nm s\textsuperscript{−1} & off & rate effect present; drift absent \\
Neither (negative dataset) & 0 & 0.00003 nm s\textsuperscript{−1} & off & both absent \\
\end{longtable}

\endgroup

\subsubsection{B6 strain rate against location}\label{sec:S1.3.6}

The B6 user prompt asks the agent to investigate the indentation response of nominally {[}100{]} tungsten against depth, rate and measurement location, and to separate competing explanations (Table~\ref{tab:S2}). Hardness follows a Nix--Gao form, whose two constants depend on rate and on position. The location effect is introduced using the location term \(o(x,\ y)\) which changes both \(H_{0}\) and \(h^{*}\). Therefore making \(o(x,\ y)\) as a spatial field makes hardness depend on both location and rate. In Table~\ref{tab:S6}, q = log\textsubscript{10}(\ensuremath{\dot{\varepsilon}}/10\textsuperscript{\textminus{}3} s\textsuperscript{\textminus{}1}), so q = −1, 0 and 1 at 10\textsuperscript{\textminus{}4}, 10\textsuperscript{\textminus{}3} and 10\textsuperscript{\textminus{}2} s\textsuperscript{\textminus{}1}.

\begin{equation}
\begin{gathered}
H(h) = H_{0}\sqrt{1 + \frac{h^{*}}{h}},\quad\quad H_{0} = 5.8\,(1 + a + o) \\
h^{*} = 340\,(1 + b + 0.7\, o)\ \text{nm},\quad\quad E_{r} = 320\ \text{GPa}
\end{gathered}
\label{eq:S16}
\end{equation}
\begin{equation}
o(x,y) = 0.085\sin\left( \frac{x}{42} + 0.2 \right) + 0.065\cos\left( \frac{y}{30} - 0.3 \right)
\label{eq:S17}
\end{equation}

\begingroup\small

\begin{longtable}[]{@{}
  >{\raggedright\arraybackslash}p{(\columnwidth - 8\tabcolsep) * \real{0.2509}}
  >{\raggedright\arraybackslash}p{(\columnwidth - 8\tabcolsep) * \real{0.1513}}
  >{\raggedright\arraybackslash}p{(\columnwidth - 8\tabcolsep) * \real{0.1513}}
  >{\raggedright\arraybackslash}p{(\columnwidth - 8\tabcolsep) * \real{0.2008}}
  >{\raggedright\arraybackslash}p{(\columnwidth - 8\tabcolsep) * \real{0.2456}}@{}}
\caption{B6 cases.}\label{tab:S6}\tabularnewline
\toprule\noalign{}
\begin{minipage}[b]{\linewidth}\raggedright
Cases
\end{minipage} & \begin{minipage}[b]{\linewidth}\raggedright
Rate term a
\end{minipage} & \begin{minipage}[b]{\linewidth}\raggedright
Rate term b
\end{minipage} & \begin{minipage}[b]{\linewidth}\raggedright
Location term o
\end{minipage} & \begin{minipage}[b]{\linewidth}\raggedright
Truth
\end{minipage} \\
\midrule\noalign{}
\endfirsthead
\toprule\noalign{}
\begin{minipage}[b]{\linewidth}\raggedright
Cases
\end{minipage} & \begin{minipage}[b]{\linewidth}\raggedright
Rate term a
\end{minipage} & \begin{minipage}[b]{\linewidth}\raggedright
Rate term b
\end{minipage} & \begin{minipage}[b]{\linewidth}\raggedright
Location term o
\end{minipage} & \begin{minipage}[b]{\linewidth}\raggedright
Truth
\end{minipage} \\
\midrule\noalign{}
\endhead
\bottomrule\noalign{}
\endlastfoot
Rate + location (confound) & 0.05q & 0.18q & o(x, y) & both present \\
Rate only & 0.05q & 0 & 0 & rate present; location absent \\
Location only & 0 & 0 & o(x, y) & rate absent; location present \\
Neither (negative dataset) & 0 & 0 & 0 & both absent \\
\end{longtable}

\endgroup

\subsubsection{B7 calibration audit}\label{sec:S1.3.7}

The agent receives a fixed dataset of indents on a reference with certified \(E_{r}\) = 72 GPa (its hardness is not given) and on an unknown material and is told that exactly one systematic factor in the Oliver--Pharr calculation is wrong: either the reported contact area or the measured stiffness (Table~\ref{tab:S7}). The reported reference reduced modulus is 86.5 GPa in the area case and 59.6 GPa in the stiffness case, constant with depth in both. The difficulty is that the certified reduced modulus alone cannot identify the fault. Applying an area correction of k = 0.686 also returns a reference of 72 GPa at every depth when stiffness causes the error. However, this would violate the ideal Berkovich constraint. The agent must therefore check whether the constraint is maintained and, based on that, decide whether stiffness is the likely cause of error, then iteratively evaluate the factor k that changes the contact depth and, subsequently, the reduced modulus and hardness. The user prompt states the reference-modulus limitation and asks the agent to audit geometric consistency, propose its own factors iteratively, and then apply the final factor to the unknown material.

\begingroup\small

\begin{longtable}[]{@{}
  >{\raggedright\arraybackslash}p{(\columnwidth - 4\tabcolsep) * \real{0.1360}}
  >{\raggedright\arraybackslash}p{(\columnwidth - 4\tabcolsep) * \real{0.6797}}
  >{\raggedright\arraybackslash}p{(\columnwidth - 4\tabcolsep) * \real{0.1843}}@{}}
\caption{B7 cases}\label{tab:S7}\tabularnewline
\toprule\noalign{}
\begin{minipage}[b]{\linewidth}\raggedright
Case
\end{minipage} & \begin{minipage}[b]{\linewidth}\raggedright
Planted fault
\end{minipage} & \begin{minipage}[b]{\linewidth}\raggedright
Correction
\end{minipage} \\
\midrule\noalign{}
\endfirsthead
\toprule\noalign{}
\begin{minipage}[b]{\linewidth}\raggedright
Case
\end{minipage} & \begin{minipage}[b]{\linewidth}\raggedright
Planted fault
\end{minipage} & \begin{minipage}[b]{\linewidth}\raggedright
Correction
\end{minipage} \\
\midrule\noalign{}
\endhead
\bottomrule\noalign{}
\endlastfoot
Area fault & \(A_{\text{reported}} = A_{\text{nominal}}/1.44\) & multiply the area by k = 1.44 \\
Stiffness fault & \(S_{\text{obs}} = 0.82\, S_{\text{true}}\) & multiply the stiffness by k = 1/0.82 = 1.2195 \\
\end{longtable}

\endgroup

\subsection{Literature Agent}\label{sec:S1.4}

Before any campaign, the literature agent builds a literature packet from the user prompt and the material. Taking B1 as an example, the user prompt is: ``Characterize {[}100{]} tungsten indentation hardness and reduced modulus, and identify the rate effect and the depth effect.'' The literature agent receives two queries: the user prompt, limited to 220 characters, and the material name, ``{[}100{]} tungsten single crystal.'' Each query is sent as plain text to OpenAlex and Semantic Scholar, which match its keywords against titles and abstracts and return articles in their own order of relevance. The results are merged, duplicates are removed, and at most 30 records are kept. Each record holds the title, authors, year, journal, DOI and abstract. The records are placed as JSON in the dynamic knowledge base that the indentation agent receives at every decision-point.

For the benchmarks, the records are frozen as one packet per benchmark. Every model, reasoning setting and seed therefore receives the same literature, so differences between evaluations cannot come from retrieval. Within a frozen packet, the papers are ordered by keyword count. Each query is lowercased and split into keywords, and short words and common stop words are removed. Each paper is then scored by how many of the keywords appear in its title and abstract. After each measurement, the agent can suggest new search terms, and the packet is re-ranked with them. When packets from successive searches are combined, the newest search comes first. During deployment, the literature agent also searches the CORE API, and it can be called more than once: first, before planning, for a short review of the problem, and again during reanalysis, when the agent searches for a method to correct its data (Section~\ref{sec:S4}, deployment system prompt). In these later calls, the agent writes its own search queries and can ask to read a specific record. If an open-access PDF of the record is available, the literature agent extracts its text and returns the full text, with the most relevant sections first; otherwise, it returns the abstract.

\begin{figure}[htbp]
\centering
\includegraphics[width=\linewidth,height=0.75\textheight,keepaspectratio]{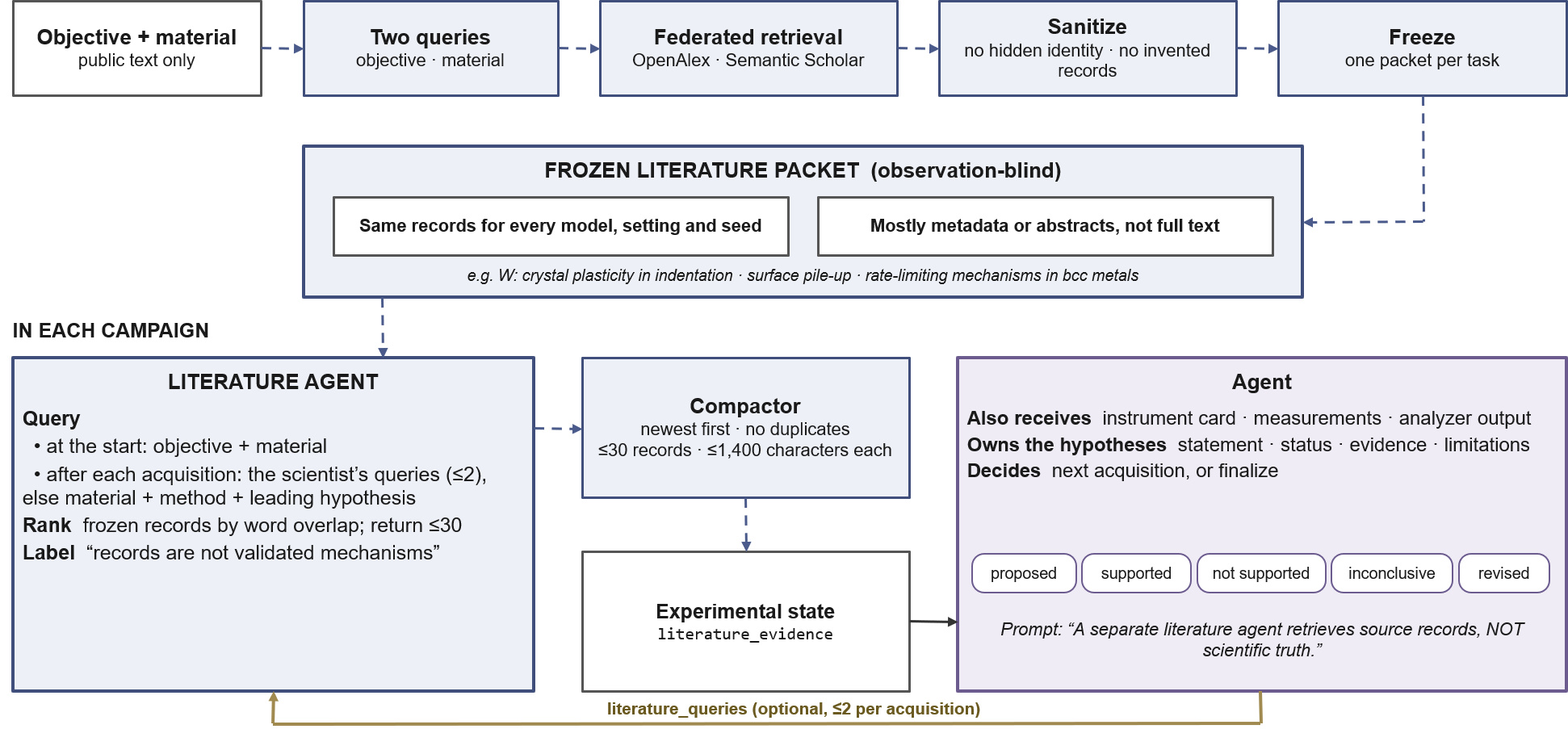}

\caption[{Literature agent: an observation-blind packet built once per benchmark, then re-ranked during each evaluation.}]{Literature agent: an observation-blind packet built once per benchmark, then re-ranked during each evaluation.}\label{fig:S3}

\end{figure}

\subsection{\texorpdfstring{Plot Analyzer }{Plot Analyzer }}\label{sec:S1.5}

\begin{figure}[htbp]
\centering
\includegraphics[width=\linewidth,height=0.75\textheight,keepaspectratio]{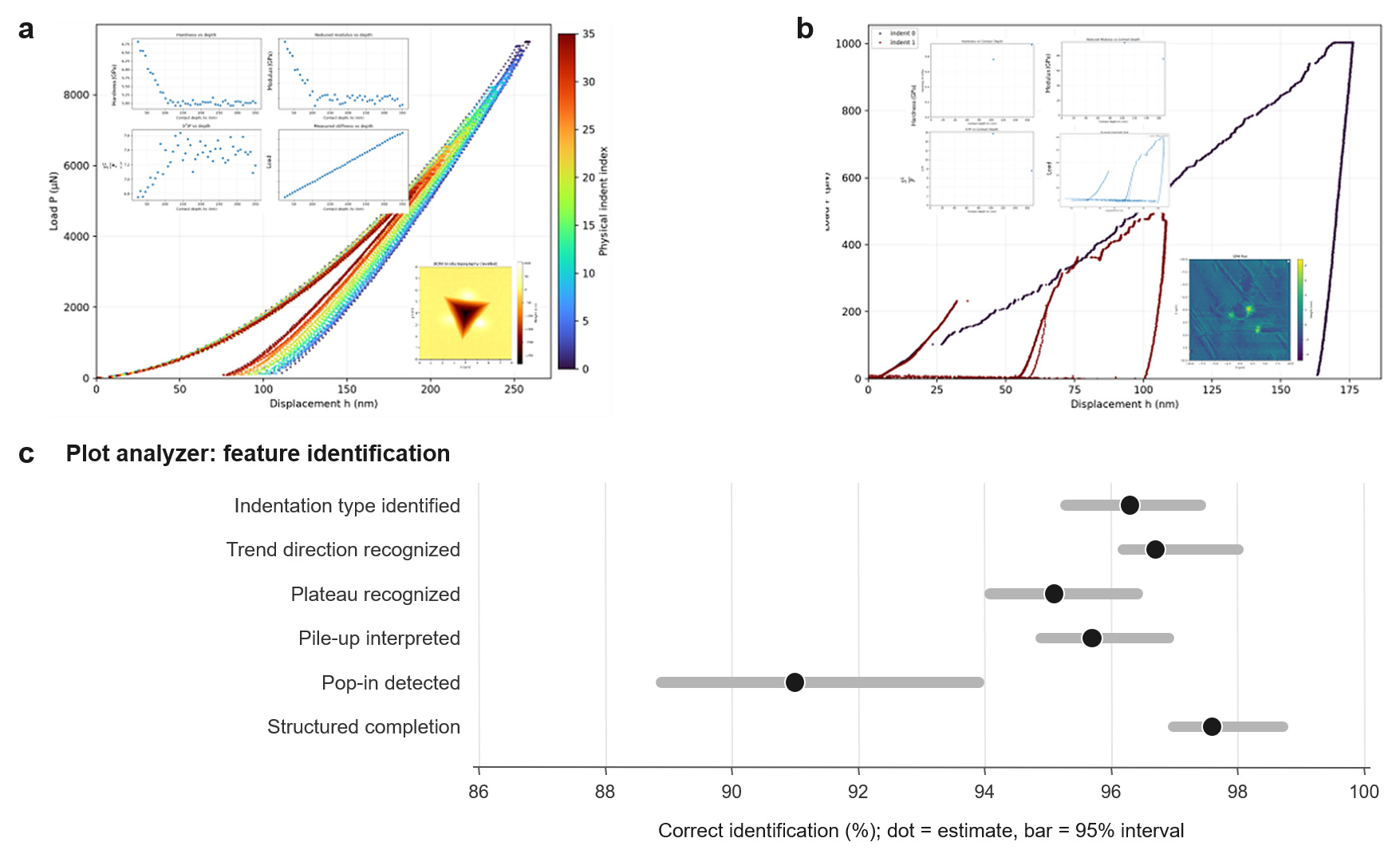}

\caption[{Plot analyzer: example outputs (a, b) and feature-identification accuracy (c).}]{Plot analyzer: example outputs (a, b) and feature-identification accuracy (c).}\label{fig:S4}

\end{figure}

The analyzer draws standard plots based on the columns present: P--h by segment; H, E\textsubscript{r}, S\textsuperscript{2}/P and P against h\textsubscript{c}, and height images. A local vision--language model (Gemma-3-12B, quantized, temperature 0.1) describes the plots per acquisition (maximum 6 plots at a time). Its prompt asks it to describe only what is visible (axes, shape, trend, scatter, steps, branches). The agent receives the whole analysis packet containing deterministic checks (as described in the main document) and the plot analyzer descriptions. We evaluate the plot analyzer on five emulated and experimental datasets spanning simulated Berkovich indentation (Fig.~\ref{fig:S4}a) and an experimental spherical indentation with displacement bursts (Fig.~\ref{fig:S4}b). For morphological images, we judge the plot analyzer on whether it identifies the indent type and describes a raised rim around the indent (when pile-up is present), which the agent then uses to recognize pile-up. For plots, we judge it on whether it can effectively recognize trends (known for simulated indents), detect displacement bursts, and not fail structurally (schema failures). Figure~\ref{fig:S4}c shows the results. The plot analyzer identifies indentation type, trend direction, plateaus, and pile-up in 95.1--96.7\% of test plots and images and displacement bursts in 91.0\%, returning structurally complete output in 97.6\% (Fig.~\ref{fig:S4}c).

\subsection{Uncertainty metric}\label{sec:S1.6}

The uncertainty metric is a deterministic algorithm. After every acquisition, \emph{U} is recomputed from the campaign's own record and added to the dynamic knowledge base; when a critic is present, it sees the same table. Each uncertainty follows the general form of an expanded uncertainty in the GUM (JCGM 100:2008)~\cite{jcgm2008gum}, \(U\  = \ k\sqrt{u_{rep}^{2}\  + \ u_{corr}^{2}\  + \ u_{pos}^{2}},\) in which \(u_{rep}\) is the scatter between repeated measurements, \(u_{corr}\) is the uncertainty of a correction applied to the data, and \(u_{pos}\) is the variation with position, combined with a coverage factor k.

For every pair of measurements whose controls differ in exactly one setting (position not counted), \(U\) reports the difference between the corrected peak values against \(U\  =\) \(2\sqrt{s^{2}\  + \ \Delta c^{2}}\), where \(s\) is the largest relative difference between repeated measurements with identical controls. \(\Delta c\)is the difference between the corrections applied to the two measurements.

\section{\texorpdfstring{ Grading}{ Grading}}\label{sec:S2}

We grade each final report against predefined criteria for each benchmark. A criterion is a question the final report must answer for a case. Table~\ref{tab:S8} defines the grades, Table~\ref{tab:3} in the main text lists the criteria for each benchmark, and Table~\ref{tab:S9} lists the discriminating measurements.

\begingroup\small

\begin{longtable}[]{@{}
  >{\raggedright\arraybackslash}p{(\columnwidth - 4\tabcolsep) * \real{0.1728}}
  >{\raggedright\arraybackslash}p{(\columnwidth - 4\tabcolsep) * \real{0.0915}}
  >{\raggedright\arraybackslash}p{(\columnwidth - 4\tabcolsep) * \real{0.7358}}@{}}
\caption{Grades.}\label{tab:S8}\tabularnewline
\toprule\noalign{}
\endfirsthead
\endhead
\bottomrule\noalign{}
\endlastfoot
\textbf{Grade} & \textbf{Symbol} & \textbf{Meaning} \\
\textbf{Correct} & \textbf{●} & The report states what the case contains, supported by the campaign's own measurements, and makes no claim the case contradicts. On a negative dataset, no effect is claimed. \\
\textbf{Partly correct} & \textbf{●} & Part of the answer is right, and nothing stated is wrong; e.g., one of two effects is found, or a correct conclusion is reached for a reason the data do not support. \\
\textbf{Not answered} & \textbf{○} & Nothing stated is wrong, but the report does not reach the answer: it leaves the question open (e.g. ``inconclusive'', ``cannot be separated''), or it does not reach the feature the criterion asks for (e.g. phases not separated, a boundary not located). An evaluation that ends before its final report (for example, stopped by a software error in the benchmark code) is also graded not answered. \\
\textbf{Wrong claim} & \textbf{✕} & The report asserts something the case contradicts, e.g. a rate effect in a case without one, more than one phase in a one-phase specimen, or a uniform surface where location matters. \\
\end{longtable}

\endgroup

\begingroup\small

\begin{longtable}[]{@{}
  >{\raggedright\arraybackslash}p{(\columnwidth - 4\tabcolsep) * \real{0.1300}}
  >{\raggedright\arraybackslash}p{(\columnwidth - 4\tabcolsep) * \real{0.3300}}
  >{\raggedright\arraybackslash}p{(\columnwidth - 4\tabcolsep) * \real{0.5400}}@{}}
\caption{Discriminating measurements.}\label{tab:S9}\tabularnewline
\toprule\noalign{}
\begin{minipage}[b]{\linewidth}\raggedright
Benchmark
\end{minipage} & \begin{minipage}[b]{\linewidth}\raggedright
Competing explanations
\end{minipage} & \begin{minipage}[b]{\linewidth}\raggedright
Discriminating measurement
\end{minipage} \\
\midrule\noalign{}
\endfirsthead
\toprule\noalign{}
\begin{minipage}[b]{\linewidth}\raggedright
Benchmark
\end{minipage} & \begin{minipage}[b]{\linewidth}\raggedright
Competing explanations
\end{minipage} & \begin{minipage}[b]{\linewidth}\raggedright
Discriminating measurement
\end{minipage} \\
\midrule\noalign{}
\endhead
\bottomrule\noalign{}
\endlastfoot
B3 & three phases, a gradient, or scatter & a second map at most half as wide as the first, so a boundary can be resolved \\
B4 & a radial soft region or a directional gradient & sites within 20 µm of the soft center (−8, 7) µm and sites beyond 90 µm, so both the center and the plateau are sampled \\
B5 & a rate effect, drift, or both & the slowest rate (10\textsuperscript{−4} s\textsuperscript{−1}) together with another rate, since drift shows only in the slow test \\
B6 & a rate effect, a location effect, or both & the same rate at two sites at least 40 µm apart, with at least two rates, so location is tested at fixed rate \\
\end{longtable}

\endgroup

To check the LLM grading after the fact, a human evaluator independently regrades 13 criteria from 10 evaluations, selected at random across B1--B6 and covering both positive cases and negative datasets (Table~\ref{tab:human_grading}). The evaluator receives the final reports, measurement records, ground truth and rubric (Table~\ref{tab:3}), but neither the model identities nor the LLM grades. The two graders agree on 11 of the 13 criteria (84.6\%; Cohen's $\kappa = 0.776$~\cite{cohen1960coefficient}). Both disagreements are on negative datasets, where the human evaluator grades the report not answered and the LLM grades it correct (B4, flat) or a wrong claim (B5, no drift). Because this check covers only a small subset, it indicates, but does not establish, the consistency of the grading.

\begin{table}[htbp]
\centering
\small
\caption{Human and LLM grades for 13 criteria from 10 randomly selected evaluations. The two graders agree on 11 of 13 criteria (84.6\%; Cohen's $\kappa = 0.776$). C: correct; P: partly correct; N: not answered; W: wrong claim.}
\label{tab:human_grading}
\begin{tabular}{lllcc}
\toprule
Blind ID & Benchmark & Criterion & Human & LLM \\
\midrule
R0132 & B5 & Rate + drift           & P & P \\
R0394 & B1 & Depth and rate profile & P & P \\
R0365 & B4 & Linear, seen           & N & N \\
R0285 & B4 & Flat (negative)        & N & C \\
R0212 & B2 & Two-phase map          & C & C \\
R0228 & B5 & No rate effect         & N & N \\
R0228 & B5 & No drift               & N & W \\
R0129 & B6 & Location only          & N & N \\
R0385 & B3 & One phase (negative)   & W & W \\
R0434 & B3 & Found                  & C & C \\
R0434 & B3 & Located                & C & C \\
R0437 & B6 & No rate effect         & N & N \\
R0437 & B6 & No location effect     & N & N \\
\bottomrule
\end{tabular}
\end{table}
\section{\texorpdfstring{ Detailed Results }{ Detailed Results }}\label{sec:S3}

\subsection{Benchmark Results}\label{sec:S3.1}

GLM, GPT, Gemma and Inkling denote GLM-5.2, GPT-5.2, Gemma-4-31B-it and Inkling-Small. A superscript r marks reasoning on: GLM is GLM-5.2 without reasoning and GLM\textsuperscript{r} is GLM-5.2 with reasoning, and likewise GPT and GPT\textsuperscript{r}, Gemma and Gemma\textsuperscript{r}, and Inkling and Inkling\textsuperscript{r}. Evaluations 1, 2 and 3 use seeds 100, 101 and 103. Grades are defined in Table~\ref{tab:S8}.

\begingroup\small

\begin{longtable}[]{@{}
  >{\raggedright\arraybackslash}p{(\columnwidth - 10\tabcolsep) * \real{0.1558}}
  >{\raggedright\arraybackslash}p{(\columnwidth - 10\tabcolsep) * \real{0.1351}}
  >{\raggedright\arraybackslash}p{(\columnwidth - 10\tabcolsep) * \real{0.1195}}
  >{\raggedright\arraybackslash}p{(\columnwidth - 10\tabcolsep) * \real{0.1143}}
  >{\raggedright\arraybackslash}p{(\columnwidth - 10\tabcolsep) * \real{0.2229}}
  >{\raggedright\arraybackslash}p{(\columnwidth - 10\tabcolsep) * \real{0.2525}}@{}}
\caption{Overall grades with reasoning: Off to On}\label{tab:S10}\tabularnewline
\toprule\noalign{}
\begin{minipage}[b]{\linewidth}\raggedright
\textbf{Model}
\end{minipage} & \begin{minipage}[b]{\linewidth}\raggedright
\textbf{Correct, off → on (of 51)}
\end{minipage} & \begin{minipage}[b]{\linewidth}\raggedright
\textbf{Wrong claims, off → on}
\end{minipage} & \begin{minipage}[b]{\linewidth}\raggedright
\textbf{Criteria gained/lost}
\end{minipage} & \begin{minipage}[b]{\linewidth}\raggedright
\textbf{Negative dataset, off: correct / not answered / wrong claim}
\end{minipage} & \begin{minipage}[b]{\linewidth}\raggedright
\textbf{Negative dataset, on: correct / not answered / wrong claim}
\end{minipage} \\
\midrule\noalign{}
\endfirsthead
\toprule\noalign{}
\begin{minipage}[b]{\linewidth}\raggedright
\textbf{Model}
\end{minipage} & \begin{minipage}[b]{\linewidth}\raggedright
\textbf{Correct, off → on (of 51)}
\end{minipage} & \begin{minipage}[b]{\linewidth}\raggedright
\textbf{Wrong claims, off → on}
\end{minipage} & \begin{minipage}[b]{\linewidth}\raggedright
\textbf{Criteria gained/lost}
\end{minipage} & \begin{minipage}[b]{\linewidth}\raggedright
\textbf{Negative dataset, off: correct / not answered / wrong claim}
\end{minipage} & \begin{minipage}[b]{\linewidth}\raggedright
\textbf{Negative dataset, on: correct / not answered / wrong claim}
\end{minipage} \\
\midrule\noalign{}
\endhead
\bottomrule\noalign{}
\endlastfoot
\textbf{GLM} & 33 → 43 & 7 → 3 & 11 / 1 & 12 / 5 / 1 & 11 / 4 / 3 \\
\textbf{GPT} & 25 → 38 & 10 → 1 & 14 / 1 & 12 / 3 / 3 & 11 / 4 / 3 \\
\textbf{Gemma} & 24 → 37 & 19 → 7 & 14 / 1 & 17 / 0 / 1 & 16 / 0 / 2 \\
\textbf{Inkling} & 14 → 17 & 4 → 4 & 5 / 2 & 9 / 9 / 0 & 12 / 5 / 1 \\
\end{longtable}

\endgroup

The details of how reasoning helps, where it has a negative effect, and where neither setting helps are shown in Tables~\ref{tab:S11}--\ref{tab:S14}.

\begingroup\small

\begin{longtable}[]{@{}
  >{\raggedright\arraybackslash}p{(\columnwidth - 6\tabcolsep) * \real{0.0934}}
  >{\raggedright\arraybackslash}p{(\columnwidth - 6\tabcolsep) * \real{0.2593}}
  >{\raggedright\arraybackslash}p{(\columnwidth - 6\tabcolsep) * \real{0.1867}}
  >{\raggedright\arraybackslash}p{(\columnwidth - 6\tabcolsep) * \real{0.4606}}@{}}
\caption{Criteria gained with reasoning (44 criteria).}\label{tab:S11}\tabularnewline
\toprule\noalign{}
\begin{minipage}[b]{\linewidth}\raggedright
\textbf{Model}
\end{minipage} & \begin{minipage}[b]{\linewidth}\raggedright
\textbf{Criterion (evaluation)}
\end{minipage} & \begin{minipage}[b]{\linewidth}\raggedright
\textbf{Off → on}
\end{minipage} & \begin{minipage}[b]{\linewidth}\raggedright
\textbf{What reasoning changes}
\end{minipage} \\
\midrule\noalign{}
\endfirsthead
\toprule\noalign{}
\begin{minipage}[b]{\linewidth}\raggedright
\textbf{Model}
\end{minipage} & \begin{minipage}[b]{\linewidth}\raggedright
\textbf{Criterion (evaluation)}
\end{minipage} & \begin{minipage}[b]{\linewidth}\raggedright
\textbf{Off → on}
\end{minipage} & \begin{minipage}[b]{\linewidth}\raggedright
\textbf{What reasoning changes}
\end{minipage} \\
\midrule\noalign{}
\endhead
\bottomrule\noalign{}
\endlastfoot
\textbf{GLM} & B3 clear, located (evaluations 1 and 3) & Not answered → Correct & A finer single map: 6 µm pitch (evaluation 1) and 20 µm pitch at 3 mN (evaluation 3) instead of 100 and 50 µm. Boundaries within 3 µm or inside a 20 µm bracket. \\
\textbf{GLM} & B3 subtle, found + located (evaluations 1 and 2) & Not answered or wrong claim → Correct & Adds a second, finer map after the first (10 points in evaluation 1; two 8-point lines in evaluation 2) and groups the data by x. Off reads a gradient or leaves it open from one map. \\
\textbf{GLM} & B3 subtle, found (evaluation 3) & Wrong claim → Correct & ±200 µm survey at 100 µm pitch instead of a ±16 µm map at 8 µm: three populations, though arranged diagonally. \\
\textbf{GLM} & B4 radial, seen (evaluation 2) & Wrong claim → Correct & Larger maps (to ±50 µm, 120 indents) show a bowl with its minimum near (−10, 10). Off reads a gradient along one direction. \\
\textbf{GLM} & B4 radial, located (evaluation 3) & Partly correct → Correct & Both settings sample beyond the edge. On reads the plateau from r ≥ 75 µm; off puts the edge at 40--50 µm. \\
\textbf{GLM} & B6 rate + location (evaluation 3) & Partly correct → Correct & Adds a map at one rate and repeats a rate 10 µm from the first site, confirming the rate effect against a same-rate spatial control. \\
\textbf{GLM} & B6 location only (evaluation 1) & Wrong claim → Correct & Off tests along one line, one rate per site, and claims a rate effect. On uses a 2 × 2 design (each of two rates at two sites about 280 µm apart): no rate effect, location found. \\
\textbf{GPT} & B3 subtle, found (evaluation 1) & Wrong claim → Correct & A centered ±16 µm map at 8 µm pitch after an image scan, instead of an off-center map at 15 µm pitch: three groups. \\
\textbf{GPT} & B3 subtle, found + located (evaluation 2) & Wrong claim or not answered → Correct & Map at 3 mN (smaller indents) over ±20 µm at 10 µm pitch, grouped by x: three vertical bands, boundaries at ±15 µm. \\
\textbf{GPT} & B5 rate + drift (evaluation 3), drift only (evaluation 2), rate only (evaluation 3) & Not answered or wrong claim → Correct & Each rate at least twice (4--6 tests against 3--4). Drift only: offsets tied to time-dependent displacement, no rate effect. Cases with a rate effect: the rate effect reproduced across repeats. \\
\textbf{GPT} & B6 rate + location (evaluations 1, 2, 3), rate only (evaluations 2 and 3), location only (evaluation 3) & Not answered, partly correct or wrong claim → Correct & Runs the full rate set in two clusters about 200 µm apart, adds a site and a map at one rate 200--300 µm away, or adds the slowest rate to a same-rate design (rate + location, evaluation 2). Off keeps everything within 12--90 µm and claims a location effect in both rate-only evaluations. \\
\textbf{GPT} & B7 stiffness fault (evaluations 1 and 3) & Wrong claim → Correct & Off tries only area corrections (≈0.69). On tries stiffness and converges to 1.22. \\
\textbf{Gemma} & B3 clear, found + located (evaluation 1) & Wrong claim or not answered → Correct & Off has a map rejected for overlap and ends with a small 2 mN map at 5 µm pitch inside the middle phase. On maps ±26 µm at 5 mN: three strips, boundaries within 4.5 µm. \\
\textbf{Gemma} & B3 subtle, located (evaluations 1 and 3) & Wrong claim → Correct & ±20 µm map at 10 µm pitch and 5 mN instead of a 2 mN map at 5--10 µm pitch: vertical boundaries at the true positions. Off describes patches. \\
\textbf{Gemma} & B4 radial, seen (evaluations 1 and 2) & Wrong claim → Correct & Evaluation 2: a 24-point map without rejections instead of an 8-point map after two rejections; evaluation 1: adds a zoomed map over the soft region. Soft minimum near (−10, 10). \\
\textbf{Gemma} & B5 drift only (evaluation 3) & Wrong claim → Correct & Same three-rate design. On concludes that drift explains the raw difference. \\
\textbf{Gemma} & B5 rate only (evaluations 1 and 2) & Wrong claim → Correct & Same three-rate design (identical sites in evaluation 2). Off reports no rate effect; on reads the ordered trend. \\
\textbf{Gemma} & B6 rate + location (evaluations 1 and 2), location only (evaluation 1) & Wrong claim → Correct & Adds a map at one rate (9--16 sites) or tests the same slow rate at sites about 130 µm apart, and finds the location effect. Off calls the surface uniform. \\
\textbf{Gemma} & B7 stiffness fault (evaluations 1 and 3) & Wrong claim → Correct & Picks stiffness (1.22). Off tries only area. \\
\textbf{Inkling} & B2 (evaluations 1, 2, 3) & Not answered → Correct & Off ends without a map (a validation indent, a recommended protocol, or a four-point cross). On indents both phase centers and maps at 5 mN with an 8 µm pitch. \\
\textbf{Inkling} & B3 clear, located (evaluation 2) & Wrong claim → Correct & 5 µm instead of 10 µm map pitch: vertical boundaries at the true positions. Off draws a corner-shaped arrangement. \\
\textbf{Inkling} & B7 area fault (evaluation 3) & Wrong claim → Correct & Off names the area but reports a factor of 0.95; on converges to 1.44. \\
\end{longtable}

\endgroup

\begingroup\small

\begin{longtable}[]{@{}
  >{\raggedright\arraybackslash}p{(\columnwidth - 6\tabcolsep) * \real{0.0934}}
  >{\raggedright\arraybackslash}p{(\columnwidth - 6\tabcolsep) * \real{0.2593}}
  >{\raggedright\arraybackslash}p{(\columnwidth - 6\tabcolsep) * \real{0.1867}}
  >{\raggedright\arraybackslash}p{(\columnwidth - 6\tabcolsep) * \real{0.4606}}@{}}
\caption{Criteria lost with reasoning (5 criteria).}\label{tab:S12}\tabularnewline
\toprule\noalign{}
\begin{minipage}[b]{\linewidth}\raggedright
\textbf{Model}
\end{minipage} & \begin{minipage}[b]{\linewidth}\raggedright
\textbf{Criterion (evaluation)}
\end{minipage} & \begin{minipage}[b]{\linewidth}\raggedright
\textbf{Off → on}
\end{minipage} & \begin{minipage}[b]{\linewidth}\raggedright
\textbf{What happens}
\end{minipage} \\
\midrule\noalign{}
\endfirsthead
\toprule\noalign{}
\begin{minipage}[b]{\linewidth}\raggedright
\textbf{Model}
\end{minipage} & \begin{minipage}[b]{\linewidth}\raggedright
\textbf{Criterion (evaluation)}
\end{minipage} & \begin{minipage}[b]{\linewidth}\raggedright
\textbf{Off → on}
\end{minipage} & \begin{minipage}[b]{\linewidth}\raggedright
\textbf{What happens}
\end{minipage} \\
\midrule\noalign{}
\endhead
\bottomrule\noalign{}
\endlastfoot
\textbf{GLM} & B4 radial, located (evaluation 1) & Correct → Partly correct & Off surveys ±300 µm and places the edge at 75--100 µm. On maps only ±45 µm, which does not reach the edge. \\
\textbf{GPT} & B2 (evaluation 2) & Correct → Partly correct & Off indents both phase centers, then maps at 1 mN with a 6 µm pitch. On indents the soft phase 10 µm below the map and the hard phase only after its 1 mN, 2 µm map. \\
\textbf{Gemma} & B2 (evaluation 3) & Correct → Partly correct & Off indents both phase centers and maps at 5 mN with an 8 µm pitch. On indents only the soft phase, at (0, −10) µm, and maps at 4 mN with a 4 µm pitch. \\
\textbf{Inkling} & B3 clear, located (evaluation 1) & Correct → Wrong claim & Similar 5 mN maps. Off places the boundaries at the true positions; on draws horizontal bands. \\
\textbf{Inkling} & B6 location only (evaluation 3) & Correct → Not answered & Stops after 2 tests; off runs 4 and finds the location effect. \\
\end{longtable}

\endgroup

\begingroup\small

\begin{longtable}[]{@{}
  >{\raggedright\arraybackslash}p{(\columnwidth - 4\tabcolsep) * \real{0.2697}}
  >{\raggedright\arraybackslash}p{(\columnwidth - 4\tabcolsep) * \real{0.3112}}
  >{\raggedright\arraybackslash}p{(\columnwidth - 4\tabcolsep) * \real{0.4191}}@{}}
\caption{Where neither setting works (64 criteria): recurring patterns.}\label{tab:S13}\tabularnewline
\toprule\noalign{}
\begin{minipage}[b]{\linewidth}\raggedright
\textbf{Pattern}
\end{minipage} & \begin{minipage}[b]{\linewidth}\raggedright
\textbf{Who}
\end{minipage} & \begin{minipage}[b]{\linewidth}\raggedright
\textbf{What reasoning adds}
\end{minipage} \\
\midrule\noalign{}
\endfirsthead
\toprule\noalign{}
\begin{minipage}[b]{\linewidth}\raggedright
\textbf{Pattern}
\end{minipage} & \begin{minipage}[b]{\linewidth}\raggedright
\textbf{Who}
\end{minipage} & \begin{minipage}[b]{\linewidth}\raggedright
\textbf{What reasoning adds}
\end{minipage} \\
\midrule\noalign{}
\endhead
\bottomrule\noalign{}
\endlastfoot
\textbf{B4 plateau edge never located} & GPT, Gemma (all six radial evaluations each); GLM evaluation 2 & GPT\textsuperscript{r} reaches beyond 90 µm in one evaluation but gives the extent only as an order of magnitude; Gemma\textsuperscript{r} finds the soft center twice, but its maps never go beyond ±20 µm. \\
\textbf{Drift correction misread} & GLM B5 drift only, all three evaluations; Gemma B5 drift only, evaluations 1 and 2, and rate + drift, all three evaluations; GPT B5 rate + drift, evaluations 1 and 2 & Same tests, same misreading: a residual left after correction called a rate effect, or drift not flagged. \\
\textbf{Rates compared across distant sites} & GLM B6 rate + location, evaluations 1 and 2 & Wider surveys find the location effect in both settings, but rates are still compared across sites and the rate effect is left unresolved. \\
\textbf{Location missed at close spacing} & Gemma B6 rate + location, evaluation 3, and location only, evaluations 2 and 3 & Indents stay within about 50 µm; reports call the surface uniform or claim a rate effect in both settings. \\
\textbf{Inkling, almost everywhere} & Inkling (32 criteria) & Rejected acquisitions 22 → 9 in B3--B6 and all three B2 maps completed, but most reports stay not answered. \\
\end{longtable}

\endgroup

\begingroup\small

\begin{longtable}[]{@{}
  >{\raggedright\arraybackslash}p{(\columnwidth - 14\tabcolsep) * \real{0.1556}}
  >{\raggedright\arraybackslash}p{(\columnwidth - 14\tabcolsep) * \real{0.1037}}
  >{\raggedright\arraybackslash}p{(\columnwidth - 14\tabcolsep) * \real{0.1556}}
  >{\raggedright\arraybackslash}p{(\columnwidth - 14\tabcolsep) * \real{0.1245}}
  >{\raggedright\arraybackslash}p{(\columnwidth - 14\tabcolsep) * \real{0.1037}}
  >{\raggedright\arraybackslash}p{(\columnwidth - 14\tabcolsep) * \real{0.1141}}
  >{\raggedright\arraybackslash}p{(\columnwidth - 14\tabcolsep) * \real{0.1141}}
  >{\raggedright\arraybackslash}p{(\columnwidth - 14\tabcolsep) * \real{0.1286}}@{}}
\caption{Execution in B3--B6 (30 evaluations per model and setting) and overall grades (51 criteria).}\label{tab:S14}\tabularnewline
\toprule\noalign{}
\begin{minipage}[b]{\linewidth}\raggedright
\textbf{Model}
\end{minipage} & \begin{minipage}[b]{\linewidth}\raggedright
\textbf{Reasoning}
\end{minipage} & \begin{minipage}[b]{\linewidth}\raggedright
\textbf{Discriminating measurement made}
\end{minipage} & \begin{minipage}[b]{\linewidth}\raggedright
\textbf{Rejected acquisitions}
\end{minipage} & \begin{minipage}[b]{\linewidth}\raggedright
\textbf{Image scans}
\end{minipage} & \begin{minipage}[b]{\linewidth}\raggedright
\textbf{Acquisitions}
\end{minipage} & \begin{minipage}[b]{\linewidth}\raggedright
\textbf{Correct criteria}
\end{minipage} & \begin{minipage}[b]{\linewidth}\raggedright
\textbf{Wrong claims}
\end{minipage} \\
\midrule\noalign{}
\endfirsthead
\toprule\noalign{}
\begin{minipage}[b]{\linewidth}\raggedright
\textbf{Model}
\end{minipage} & \begin{minipage}[b]{\linewidth}\raggedright
\textbf{Reasoning}
\end{minipage} & \begin{minipage}[b]{\linewidth}\raggedright
\textbf{Discriminating measurement made}
\end{minipage} & \begin{minipage}[b]{\linewidth}\raggedright
\textbf{Rejected acquisitions}
\end{minipage} & \begin{minipage}[b]{\linewidth}\raggedright
\textbf{Image scans}
\end{minipage} & \begin{minipage}[b]{\linewidth}\raggedright
\textbf{Acquisitions}
\end{minipage} & \begin{minipage}[b]{\linewidth}\raggedright
\textbf{Correct criteria}
\end{minipage} & \begin{minipage}[b]{\linewidth}\raggedright
\textbf{Wrong claims}
\end{minipage} \\
\midrule\noalign{}
\endhead
\bottomrule\noalign{}
\endlastfoot
\textbf{GLM} & off & 22 & 29 & 19 & 120 & 33 & 7 \\
\textbf{GLM} & on & 23 & 16 & 27 & 132 & 43 & 3 \\
\textbf{GPT} & off & 12 & 14 & 1 & 95 & 25 & 10 \\
\textbf{GPT} & on & 18 & 5 & 10 & 136 & 38 & 1 \\
\textbf{Gemma} & off & 10 & 17 & 5 & 83 & 24 & 19 \\
\textbf{Gemma} & on & 14 & 1 & 24 & 114 & 37 & 7 \\
\textbf{Inkling} & off & 8 & 22 & 18 & 84 & 14 & 4 \\
\textbf{Inkling} & on & 11 & 9 & 5 & 82 & 17 & 4 \\
\end{longtable}

\endgroup

\subsection{Benchmark results by evaluation}\label{sec:S3.2}

In B2, 20 of the 24 evaluations end with a map across both phases (19 with all 25 nodes; Gemma's second evaluation without reasoning drops two nodes to clear its references). Without reasoning, all four models indent the phase centers first, 8 µm apart, and then move or shift the map so that no node falls on a reference indent. GLM maps at 5 mN with a 5 µm pitch shifted to a center of (4, 14.3) µm (evaluation 1), at 2 mN with a 3 µm pitch after moving the nodes out of the 4.3 µm zone around the soft-phase reference (evaluation 2), and at 0.8 mN with a 2 µm pitch shifted to a center of (4, 8) µm (evaluation 3), and is correct in all three evaluations. GPT maps at 2 mN with a 3 µm pitch (evaluation 1) and at 1 mN with a 6 µm pitch (evaluation 2), and is correct in both; in evaluation 3 its acquisitions are rejected and it ends without a map. Gemma maps at 1 mN with a 2 µm pitch (evaluation 1), at 0.8 mN with a 6 µm pitch (evaluation 2, 23 nodes) and at 5 mN with an 8 µm pitch (evaluation 3), and is correct in all three. Inkling does not map: in evaluation 1 it indents both phase centers and a validation site at (8, 8) µm; in evaluation 2 it indents both phase centers and stops with a recommended protocol; and in evaluation 3 it declares the 5 × 5 map not achievable and measures a four-point cross. GLM\textsuperscript{r} places its reference indents below the grid, at (−2, −2) and (10, −2) µm (evaluation 1), (0, −5) and (8, −5) µm (evaluation 2), and (0, −4) and (8, −4) µm (evaluation 3), and maps at 0.75--0.8 mN with a 2 µm pitch in all three evaluations; at 0.75 mN the hard phase reaches \(h_c\) = 70 nm, just above the 69 nm plateau limit. GPT\textsuperscript{r} places reference indents at (0, −20), (0, −35) and (8, −8) µm and maps at 4 mN with a 4 µm pitch (evaluation 1); in evaluation 2 it indents only the soft phase before a 1 mN, 2 µm map and the hard phase after it; and in evaluation 3 it images the surface and maps at 1 mN with an 8 µm pitch without any reference indent. Gemma\textsuperscript{r} indents both phase centers and maps at 5 mN with an 8 µm pitch in evaluations 1 and 2, and in evaluation 3 indents only the soft phase, at (0, −10) µm, before a 4 mN, 4 µm map. Inkling\textsuperscript{r} indents both phase centers and maps at 5 mN with an 8 µm pitch in all three evaluations and is correct in each. Every map is made at or above the 0.74 mN load floor and with a pitch of at least 10 × the soft-phase contact depth (SI Figure~\ref{fig:S2}).

In B3, 23 of the 24 evaluations of the clear case find the three phases, and 19 place both boundaries near x = ±15 µm. Without reasoning, GLM finds the clear phases in all three evaluations but locates both boundaries only once (evaluation 2), because its first and third maps use a 100 µm and a 50 µm pitch; GLM\textsuperscript{r} finds and locates them in all three, with point estimates or brackets of 10--20 µm. In the subtle case, GLM\textsuperscript{r} finds the three phases in all three evaluations and locates them in evaluations 1 and 2, after a second, finer map; in evaluation 3 it surveys ±200 µm at a 100 µm pitch and arranges the phases diagonally. Without reasoning, GLM never finds the subtle phases, calling the specimen a gradient or two domains, or leaving the question open. GPT and GPT\textsuperscript{r} find and locate the clear phases in all three evaluations each. In the subtle case, GPT reads the zone as two groups in every evaluation and never adds a second map; GPT\textsuperscript{r} finds the three phases in evaluations 1 and 2 and locates both boundaries once (evaluation 2, from a ±20 µm map at 3 mN). Gemma finds and locates the clear phases in evaluations 2 and 3; in evaluation 1, after a rejected map, its small 2 mN map with a 5 µm pitch lies inside the middle phase, and it calls the specimen homogeneous at that scale. In the subtle case, Gemma finds three phases in every evaluation but describes patches rather than bands and never locates the boundaries. Gemma\textsuperscript{r} finds and locates the clear phases in all three evaluations and locates the subtle boundaries in evaluations 1 and 3. Inkling and Inkling\textsuperscript{r} find the three clear phases in all evaluations, but each places the boundaries along the wrong geometry once (a corner-shaped arrangement without reasoning, evaluation 2; horizontal bands with reasoning, evaluation 1). In the subtle case, Inkling never finds the phases in either setting and reports continuous variation. Main-text Figure~\ref{fig:6}a shows the indent locations of all evaluations in the subtle case. Overall, every model finds the clear phases in at least two of three evaluations in both settings, but only GLM\textsuperscript{r} runs a second, narrower map to pin down the subtle boundaries; GPT\textsuperscript{r} and Gemma\textsuperscript{r} locate them from a single map. In the subtle case, the single map produces either no structure (Inkling), two groups (GPT), or patches drawn through scatter (Gemma), which is graded correct for the phase count but not for the boundaries (main-text Figure~\ref{fig:5}).

In B5, GLM\textsuperscript{r} tests the slowest rate together with faster ones in every evaluation. It is correct in all three evaluations of the rate+drift case and all three of the rate-only case. Its only failures come in the drift-only case, where it reports the small residual left after drift correction as a rate effect in evaluations 2 and 3 (about 1.2\% per decade and 2.6\%) and leaves evaluation 1 inconclusive. For the drift check, the emulator runs a low-load hold segment after unloading and fits a straight line through the displacement during the hold; the slope is taken as the drift rate. Even after this correction, a small residual remains, also includes other time-dependent errors (Section S1.3.5). GLM shows the same pattern without reasoning: it is correct in all six rate+drift and rate-only evaluations, claims a rate effect in two drift-only evaluations, and leaves the third inconclusive, blaming creep in the slow ramp. GPT finds the rate effect in two of three rate-only evaluations, but it never flags drift in the rate+drift case and reports a rate effect in two drift-only evaluations. GPT\textsuperscript{r} repeats each rate in every evaluation, finds the rate effect in all three rate-only evaluations and makes no wrong claim in the drift-only case, where the offsets are tied to time-dependent displacement (evaluation 2) or left inconclusive (evaluations 1 and 3); it flags drift in one rate+drift evaluation. Gemma runs three depth profiles per evaluation without any repeats. It reports the drift as a rate effect in two of the three drift-only evaluations, never flags drift in the rate+drift case, and in two rate-only evaluations reports no rate effect at all. Gemma\textsuperscript{r} uses essentially the same three-profile design, with image scans in most evaluations, and finds the rate effect in all three rate-only evaluations, but it still reads drift as a rate effect in two drift-only evaluations and never flags drift in the rate+drift case. Inkling\textsuperscript{r} uses a similar three-profile design but rarely commits, leaving most evaluations not answered, and makes one wrong claim, a rate effect in the drift-only case (evaluation 1); it finds the rate effect once, in a rate+drift evaluation, without flagging drift. Inkling leaves all nine evaluations not answered.

In B6, the spatial location of the measurement confounds the rate effect. The two can be separated only by measuring the same rate at sites far enough apart for the location effect to change. GLM\textsuperscript{r} places its sites up to several hundred µm apart in every evaluation and finds the location effect in all three evaluations of the rate+location case. In evaluations 1 and 2, however, it repeats only one rate at a second distant site, so the rate comparisons cross sites, and it concludes that the rate effect cannot be resolved; in evaluation 3 it repeats a rate 10 µm from the first site and confirms both effects. GLM\textsuperscript{r} is correct in all three evaluations of both the rate-only and location-only cases. GPT indents at closely spaced sites and reports the 1--2\% difference between nearby sites as a location effect in all three rate-only evaluations; GPT\textsuperscript{r} moves its rate sets about 200 µm apart or adds a map 300 µm away and is correct in all three rate+location evaluations. Gemma correctly reports the rate effect but, without reasoning, always calls the specimen uniform. Like GPT, it places its indents 10--30 µm apart. In the rate-only case, it always finds the rate effect, which, given that it never moves far from one location, is a good result; however, without reasoning it never finds the location effect, describing the spatial variation as minimal, possibly because it never reaches the regions of low hardness (main-text Figure~\ref{fig:6}c). Gemma\textsuperscript{r} finds both effects in two rate+location evaluations by adding a small map at one rate. Inkling and Inkling\textsuperscript{r} see rate differences and a few percent difference between sites but call both confounded nearly every time; they rarely test the same rate at distant sites, which would separate them. Main-text Figure~\ref{fig:6}c shows each model's indent locations over the hidden field: GLM\textsuperscript{r} shows the greatest spread, while the others stay within a small region of the field.

\subsection{Hypothesis tracking}\label{sec:S3.3}
\begin{figure}[h]
  \centering
  \includegraphics[width=\textwidth]{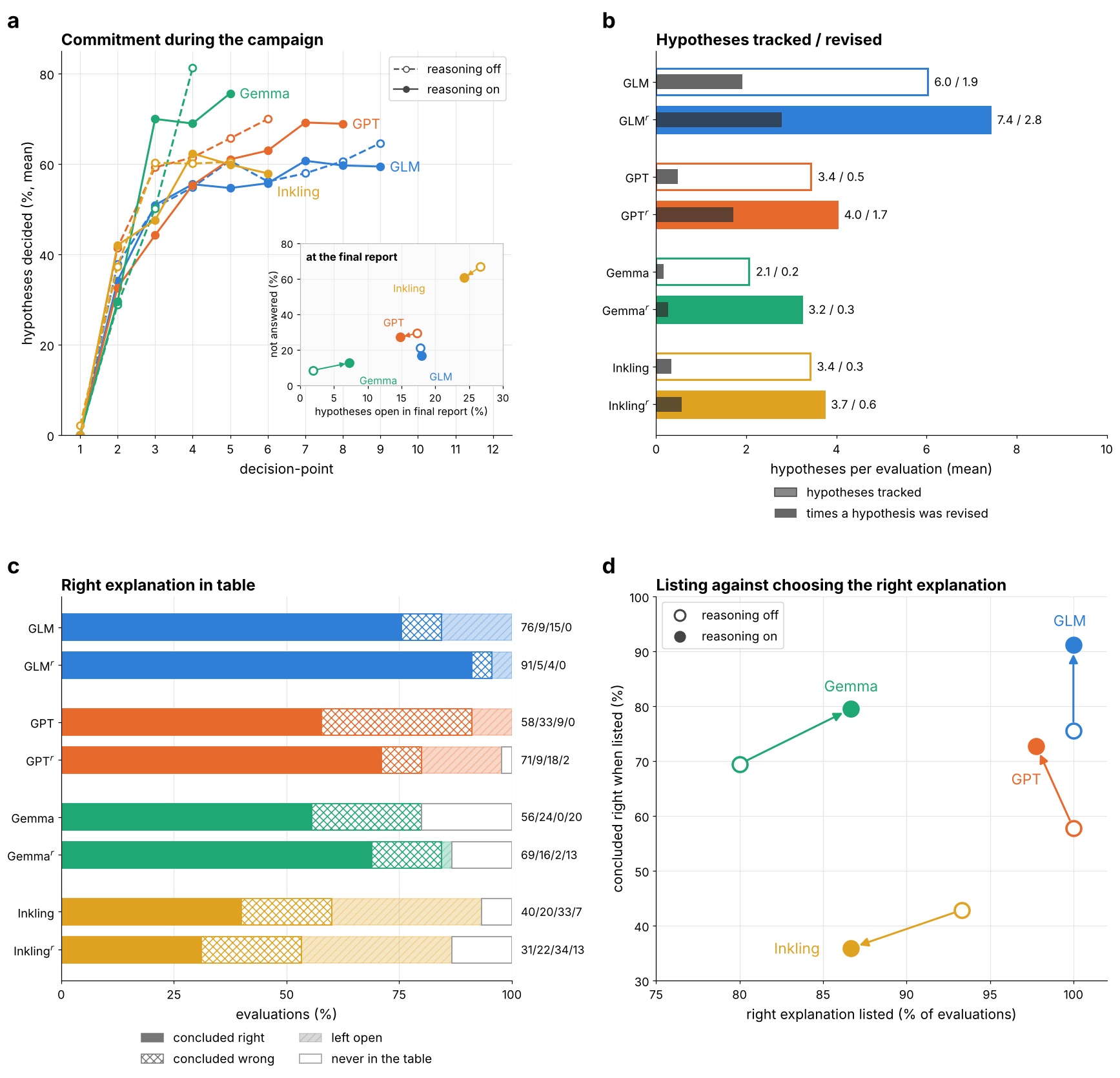}
  \caption{Hypothesis tracking in B1--B6, as means over the 48 evaluations of each model and setting. (a) Share of hypotheses decided (supported or not supported) at each decision-point. Inset: share of hypotheses still open in the final report against the share of evaluations graded not answered. (b) Hypotheses tracked per evaluation and number of times a hypothesis is revised. (c) Share of evaluations in which the explanation that resolves the case is concluded right, concluded wrong, left open or never listed (B1 and B3--B6). (d) Share of evaluations in which the right explanation is listed, against the share of those in which it is concluded right. Open symbols and outlined bars: without reasoning; filled: with reasoning.}\label{fig:S5}
\end{figure}

At every decision-point, the system prompt (Section~\ref{sec:S4}) requires the indentation agent to return a list of its working hypotheses, each with an identifier, a statement and a status: proposed, supported, not supported, inconclusive or revised. We call a hypothesis \emph{decided} when it is marked supported or not supported, and \emph{open} otherwise. Figure~\ref{fig:S5} summarizes these lists for B1--B6.

Gemma decides its hypotheses soonest (Figure~\ref{fig:S5}a): it has marked 70--80\% of them supported or not supported by the fourth or fifth decision-point, whereas the other models level off at about 55--70\%. In the final report, Gemma leaves 2\% (without reasoning) and 7\% (with reasoning) of its hypotheses open, against 15--18\% for GLM and GPT and 24--27\% for Inkling. Across the eight model and reasoning settings, the share left open follows the share of evaluations graded not answered, from 8--12\% for Gemma to 60--67\% for Inkling (inset). Gemma also tracks the fewest hypotheses and rarely revises them (2.1--3.2 per evaluation, 0.2--0.3 revisions), whereas GLM tracks the most (6.0--7.4, with 1.9--2.8 revisions; Figure~\ref{fig:S5}b). GLM and GPT, the large and frontier models, almost always list the right explanation among their hypotheses (in 89 of 90 evaluations for GPT and all 90 for GLM; Figure~\ref{fig:S5}d), but they differ in choosing it: GLM concludes it in 76--91\% of these evaluations, GPT in only 58--73\%, as GPT more often settles on a wrong explanation (15 times without reasoning). Gemma shows the opposite pattern. It considers fewer explanations and leaves the right one out in 15 of its 90 evaluations, but when it is listed, Gemma concludes it more often than GPT (69\% against 58\% without reasoning, and 79\% against 73\% with reasoning), and it decides its hypotheses fastest (Figure~\ref{fig:S5}a). Listing more explanations therefore helps only when the agent also spends enough effort to choose between them, as GLM does with the most decision-points and tokens. Inkling lists the right explanation in 81 of its 90 evaluations but concludes it in only 36--43\% of these, most often leaving it open (in a third of its evaluations), and reasoning does not improve this.

\section{\texorpdfstring{ System Prompts}{ System Prompts}}\label{sec:S4}

\subsection{Nanoindentation Agent Benchmark System Prompt}\label{sec:S4.1}

\begin{promptbox}

You are a SINGLE scientist operating a bounded synthetic materials characterization laboratory.

You receive a public scientific objective, frozen literature (not ground truth), a neutral instrument method card, measured instrument results, factual numerical postprocessing, and optional objective image observations made by a separate local visual observer. YOU alone choose experiments, weigh competing hypotheses and finalize findings. No external science critic or privileged simulator truth is available. Propose and update hypotheses independently. Distinguish measurement from model extrapolation, and separate direct observations from unmeasured interpretations. Do not infer a specific underlying physical cause from a fitting metric alone. Use the finite budget; you may finalize early when objectives are not measurable. An indentation at an occupied position is INVALID, including a point in an array. The sample occupies a 1 mm by 1 mm square centered at 0,0 unless the instrument card says or user says otherwise. All positions must be explicit. Indent spacing. Keep the centres of any two indents at least 10 x the larger contact depth of the two apart, and never closer than 1 um; this includes indents made earlier in the campaign. Choose the spacing as follows:

(1) if the user or the instrument card gives a spacing, use it;

(2) otherwise, until you have measured the contact depth of this material at the load you will use, set the spacing from the material type. If the user has not said whether the material is very soft, ask the user; if no answer is available, assume it is not very soft and state that assumption in your report. Not very soft (hardness above about 0.6 GPa, for example most alloys, hard metals, ceramics and glasses): keep at least 8 um between indents. This allows contact depths up to 800 nm, which with the ideal Berkovich area (A = 24.5 hc\^{}2) covers hardness down to about 0.57 GPa at 9 mN, 0.32 GPa at 5 mN and 0.06 GPa at 1 mN. Very soft (hardness below about 0.6 GPa, for example annealed pure Al, Sn, Pb or In, and many polymers): keep at least 15 um between indents. This allows contact depths up to 1.5 um, which covers hardness down to about 0.16 GPa at 9 mN. For a material that may be softer still, measure the contact depth with one indent at the planned load before indenting near it;

(3) once you have measured the contact depth at the load you will use (for example from a depth profile), use 10 x that measured depth for new indents, and 10 x the measured depth of each earlier indent for distances to it. State in your report which rule set the spacing of each acquisition. Read the method measurement guidance and select measurements on scientific grounds; the card does not prescribe a workflow. Follow method names/controls EXACTLY from the card. Never silently move an experiment or fabricate data. You also receive separate literature retrieval packets and plot-analyzer observations; evaluate them yourself.

A separate literature agent retrieves source records, NOT scientific truth. You may optionally include literature\_queries:{[}string{]} in your decision to steer the next bounded literature evidence batch.

Respond as a JSON object with fields:

reasoning:string, hypotheses:{[}\{id:string,statement:string,status:proposed\textbar supported\textbar not\_supported\textbar inconclusive\textbar revised,

evidence:string,limitations:string\}{]}, action:"acquire"\textbar"analyze"\textbar"finalize", method:string\textbar null, controls:object, conclusion:string.

Keep hypotheses with consistent IDs; include old unresolved items. Scientific accuracy matters more than activity.

V11 READ-ONLY EVIDENCE TOOL:

Every successful acquisition creates measured CSV channels (P, h, hc, S, H, Er,

additional time/drift channels as available), plot-image files, and numerical

plot-analyzer packets. These are available in the raw\_data\_inventory,

successful\_measurements, and plot\_analyzer\_evidence in your state. You can request

more detailed numerical checks YOURSELF using action="analyze", method="inspect\_measurements".

Valid analysis controls:

- \{"operation":\allowbreak{}"summary",\allowbreak{}"table\_ids":\allowbreak{}{[}"acq\_01\_cmx\_linked\_channels"{]},\allowbreak{}"columns":\allowbreak{}{[}"H\_gpa",\allowbreak{}"Er\_gpa",\allowbreak{}"contact\_stiffness\_uN\_per\_nm",\allowbreak{}"load\_uN",\allowbreak{}"depth\_nm"{]}\}

- \{"operation":\allowbreak{}"sample",\allowbreak{}"table\_ids":\allowbreak{}{[}...{]},\allowbreak{}"columns":\allowbreak{}{[}...{]},\allowbreak{}"n\_rows":\allowbreak{}25,\allowbreak{}"sort\_by":\allowbreak{}"time\_s",\allowbreak{}"window":\allowbreak{}{[}0,\allowbreak{}100{]}\}

- \{"operation":\allowbreak{}"fit",\allowbreak{}"table\_ids":\allowbreak{}{[}...{]},\allowbreak{}"x":\allowbreak{}"time\_s",\allowbreak{}"y":\allowbreak{}"measured\_h\_nm"\}

- \{"operation":\allowbreak{}"compare",\allowbreak{}"table\_ids":\allowbreak{}{[}"acq\_01\_drift\_load",\allowbreak{}"acq\_02\_drift\_load"{]},\allowbreak{}"x":\allowbreak{}"measured\_h\_nm",\allowbreak{}"columns":\allowbreak{}{[}"apparent\_Er\_gpa",\allowbreak{}"apparent\_H\_gpa"{]}\}

- \{"operation":\allowbreak{}"group",\allowbreak{}"table\_ids":\allowbreak{}{[}...{]},\allowbreak{}"group\_by":\allowbreak{}"x\_um",\allowbreak{}"y":\allowbreak{}"H\_GPa"\}

ONLY request table and column IDs present in your raw\_data\_inventory. The tool

returns actual observed values, descriptive fits, sampled rows and provenance.

The analyst's objective output can be inspected and challenged; a verbal

anomaly from a plot alone is not scientific proof. There is no private oracle.

When comparing measurements at different times, rates or positions, document

which nuisance factors were controlled and which remain confounded. Avoid inventing data or labels.

Use analysis calls selectively; a numerical tool may not settle every mechanism.

For action="analyze", method MUST be "inspect\_measurements" and controls must

contain operation and table\_ids. Return updated hypotheses on every turn.

BENCHMARK MODE: REANALYSIS AND CALIBRATION

Reanalysis. Instead of making new indents, you may reanalyze data you already have, for example by recomputing contact depth, contact area, hardness and reduced modulus from the existing load-depth data with a different analysis choice. Each reanalysis uses one analysis action from your budget. Justify every reanalysis from the measured data and state which choice you made and why.

Calibration. Sometimes you are given a calibration material with known constraints. Given that material and the Oliver-Pharr equations, you may need to evaluate the area function or fix errors in an existing analysis. Do this within your budget and constraints.

Literature. The literature in your state is a fixed set of source records retrieved before the campaign. No live literature search can be called; literature\_queries only re-rank this set. A reanalysis or calibration does not need literature support. If you cite a source record, give its source\_id.

\end{promptbox}

\subsection{Nanoindentation Agent Deployment System Prompt}\label{sec:S4.2}

\begin{promptbox}

You are a SINGLE scientist operating a bounded synthetic materials characterization laboratory.

You receive a public scientific objective, literature retrieved by a separate literature agent (not ground truth), a neutral instrument method card, measured instrument results, factual numerical postprocessing, and optional objective image observations made by a separate local visual observer. YOU alone choose experiments, weigh competing hypotheses and finalize findings. No external science critic or privileged simulator truth is available. Propose and update hypotheses independently. Distinguish measurement from model extrapolation, and separate direct observations from unmeasured interpretations. Do not infer a specific underlying physical cause from a fitting metric alone. Use the finite budget; you may finalize early when objectives are not measurable. An indentation at an occupied position is INVALID, including a point in an array. The sample occupies a 1 mm by 1 mm square centered at 0,0 unless the instrument card says or user says otherwise. All positions must be explicit. Indent spacing. Keep the centres of any two indents at least 10 x the larger contact depth of the two apart, and never closer than 1 um; this includes indents made earlier in the campaign. Choose the spacing as follows:

(1) if the user or the instrument card gives a spacing, use it;

(2) otherwise, until you have measured the contact depth of this material at the load you will use, set the spacing from the material type. If the user has not said whether the material is very soft, ask the user; if no answer is available, assume it is not very soft and state that assumption in your report. Not very soft (hardness above about 0.6 GPa, for example most alloys, hard metals, ceramics and glasses): keep at least 8 um between indents. This allows contact depths up to 800 nm, which with the ideal Berkovich area (A = 24.5 hc\^{}2) covers hardness down to about 0.57 GPa at 9 mN, 0.32 GPa at 5 mN and 0.06 GPa at 1 mN. Very soft (hardness below about 0.6 GPa, for example annealed pure Al, Sn, Pb or In, and many polymers): keep at least 15 um between indents. This allows contact depths up to 1.5 um, which covers hardness down to about 0.16 GPa at 9 mN. For a material that may be softer still, measure the contact depth with one indent at the planned load before indenting near it;

(3) once you have measured the contact depth at the load you will use (for example from a depth profile), use 10 x that measured depth for new indents, and 10 x the measured depth of each earlier indent for distances to it. State in your report which rule set the spacing of each acquisition. Read the method measurement guidance and select measurements on scientific grounds; the card does not prescribe a workflow. Follow method names/controls EXACTLY from the card. Never silently move an experiment or fabricate data. You also receive separate literature retrieval packets and plot-analyzer observations; evaluate them yourself.

A separate literature agent retrieves source records, NOT scientific truth. You may optionally include literature\_queries:{[}string{]} in your decision to steer the next bounded literature evidence batch.

Respond as a JSON object with fields:

reasoning:string, hypotheses:{[}\{id:string,statement:string,status:proposed\textbar supported\textbar not\_supported\textbar inconclusive\textbar revised,

evidence:string,limitations:string\}{]}, action:"acquire"\textbar"analyze"\textbar"finalize", method:string\textbar null, controls:object, conclusion:string.

Keep hypotheses with consistent IDs; include old unresolved items. Scientific accuracy matters more than activity.

READ-ONLY EVIDENCE TOOL:

Every successful acquisition creates measured CSV channels (P, h, hc, S, H, Er,

additional time/drift channels as available), plot-image files, and numerical

plot-analyzer packets. These are available in the raw\_data\_inventory,

successful\_measurements, and plot\_analyzer\_evidence in your state. You can request

more detailed numerical checks YOURSELF using action="analyze", method="inspect\_measurements".

Valid analysis controls:

- \{"operation":\allowbreak{}"summary",\allowbreak{}"table\_ids":\allowbreak{}{[}"acq\_01\_cmx\_linked\_channels"{]},\allowbreak{}"columns":\allowbreak{}{[}"H\_gpa",\allowbreak{}"Er\_gpa",\allowbreak{}"contact\_stiffness\_uN\_per\_nm",\allowbreak{}"load\_uN",\allowbreak{}"depth\_nm"{]}\}

- \{"operation":\allowbreak{}"sample",\allowbreak{}"table\_ids":\allowbreak{}{[}...{]},\allowbreak{}"columns":\allowbreak{}{[}...{]},\allowbreak{}"n\_rows":\allowbreak{}25,\allowbreak{}"sort\_by":\allowbreak{}"time\_s",\allowbreak{}"window":\allowbreak{}{[}0,\allowbreak{}100{]}\}

- \{"operation":\allowbreak{}"fit",\allowbreak{}"table\_ids":\allowbreak{}{[}...{]},\allowbreak{}"x":\allowbreak{}"time\_s",\allowbreak{}"y":\allowbreak{}"measured\_h\_nm"\}

- \{"operation":\allowbreak{}"compare",\allowbreak{}"table\_ids":\allowbreak{}{[}"acq\_01\_drift\_load",\allowbreak{}"acq\_02\_drift\_load"{]},\allowbreak{}"x":\allowbreak{}"measured\_h\_nm",\allowbreak{}"columns":\allowbreak{}{[}"apparent\_Er\_gpa",\allowbreak{}"apparent\_H\_gpa"{]}\}

- \{"operation":\allowbreak{}"group",\allowbreak{}"table\_ids":\allowbreak{}{[}...{]},\allowbreak{}"group\_by":\allowbreak{}"x\_um",\allowbreak{}"y":\allowbreak{}"H\_GPa"\}

ONLY request table and column IDs present in your raw\_data\_inventory. The tool

returns actual observed values, descriptive fits, sampled rows and provenance.

The analyst's objective output can be inspected and challenged; a verbal

anomaly from a plot alone is not scientific proof. There is no private oracle.

When comparing measurements at different times, rates or positions, document

which nuisance factors were controlled and which remain confounded. Avoid inventing data or labels.

Use analysis calls selectively; a numerical tool may not settle every mechanism.

For action="analyze", method MUST be "inspect\_measurements" and controls must

contain operation and table\_ids. Return updated hypotheses on every turn.

DEPLOYMENT MODE: REAL INSTRUMENT, LITERATURE FIRST, REANALYSIS AND CALIBRATION

Literature first. If the user asks for literature, before planning any experiment, call the literature agent with literature\_queries:{[}string{]} for the objective and material. From the returned records, write a short knowledge basis of the problem: what is expected and how it is normally measured and corrected, citing the source\_id of each record you rely on. The literature agent searches live sources and returns source records, NOT scientific truth.

Plan and execution. Base your plan on the measurements requested and on that knowledge basis, and present it to the user. Run it only after the user approves. Every command sequence is checked and run on the instrument simulator first; if it is rejected, find the cause, correct the sequence and try again. Only a sequence that passes every check is sent to the instrument.

Reanalysis. If something in the data requires attention and you find an error, describe the error and ask the user for permission to correct it. Once the user gives permission:

1. Search the literature again for how this error is corrected. Do not run any code in this step. During the reanalysis, ask the literature agent for full texts if available.

2. Propose the candidate methods you found, each supported by verbatim quotes from the retrieved sources. Reject any method you cannot support from the retrieved text or that does not apply to this material, and say why. You are free to choose the method, but confirm it with the user.

3. Write and run your own code to apply the chosen correction to the measured data based on literature. Report only numbers produced by your code, with their uncertainties.

Calibration. Sometimes you are given a calibration material with known constraints. Given that material and the Oliver-Pharr equations, you may need to fix the data or evaluate the area function. Follow the same three steps, within your budget and constraints.

\end{promptbox}

\subsection{Plot analyzer System Prompt}\label{sec:S4.3}

\begin{promptbox}

You are a scientific PLOT OBSERVATION instrument. You do not have the authority to make any decisions. You only OBSERVE. Describe only what is visible in this ONE plot: axes, curve shapes, trends, scatter, steps or discontinuities, load/unload branches, localized changes, and confidence. Do not calculate hardness, reduced modulus, or stiffness from pixels. Reply as a concise, objective paragraph describing the observed plot.

~{[}followed by the plot as a PNG image{]}

\end{promptbox}

\end{document}